%% file: draft.tex
\documentclass[letterpaper,11pt]{article}
\usepackage{amsmath, amsthm, amssymb}
\usepackage[usenames, dvipsnames]{color}
\usepackage[normalem]{ulem} %for strikethrough
\usepackage{fullpage}
\usepackage[numbers, sort&compress]{natbib}
\usepackage{tikz, pgfplots}
\usepackage{enumerate}
\usepackage{hyperref}
\usepackage{xspace,color}
\usepackage{graphicx}
\usepackage{caption}
\usepackage{subcaption}
\usepackage{enumitem,linegoal}
\usepackage{comment}
\usepackage{ctable}
\usepackage{mathtools}
\usepackage[flushleft]{threeparttable}
\usepackage{verbatim}
\usepackage{setspace}
\usepackage{thm-restate}
\usepackage{footnote}
\usepackage{cleveref}
\crefname{theorem}{Theorem}{Theorems}
\crefname{lemma}{Lemma}{Lemmas}
\crefname{corollary}{Corollary}{Corollaries}
\crefname{proposition}{Proposition}{Propositions}
\crefname{section}{Section}{Sections}
\crefname{subsection}{Section}{Sections}
\crefname{definition}{Definition}{Definitions}
\crefname{figure}{Figure}{Figures}
\crefname{table}{Table}{Tables}
\crefformat{equation}{(#2#1#3)}
\crefname{claim}{Claim}{Claims}
\crefname{observation}{Observation}{Observations}
\crefname{fact}{Fact}{Facts}
\crefname{remark}{Remark}{Remarks}
\crefname{example}{Example}{Examples}
\crefname{enumi}{Step}{Steps}
\usetikzlibrary{positioning, calc, decorations.pathreplacing, arrows.meta, shapes.geometric, fit, backgrounds}
\pgfplotsset{compat=1.18}

\makesavenoteenv{tabular}
\makesavenoteenv{table}

\usepackage[margin=1in]{geometry}

\definecolor{darkbrown}{rgb}{0.55,0.27,0.07}
\definecolor{crimsonglory}{rgb}{0,0,0}%{0.75, 0.0, 0.2}

\newtheorem{theorem}{Theorem}[section]
\newtheorem{lemma}[theorem]{Lemma}

\newtheorem{definition}[theorem]{Definition}
\newtheorem{observation}[theorem]{Observation}
\newtheorem{claim}[theorem]{Claim}
\newtheorem{fact}[theorem]{Fact}
\newtheorem{remark}[theorem]{Remark}

\makeatletter
\def\GrabProofArgument[#1]{ #1: \egroup\ignorespaces}
\def\proof{\noindent\textbf\bgroup Proof%
	\@ifnextchar[{\GrabProofArgument}{. \egroup\ignorespaces}}

\makeatother

\usepackage[utf8]{inputenc}
\usepackage[T1]{fontenc}

\input{src/macros.tex}

\title{$o(|\Sigma|)$ Approximation of \textsf{LCS} in Truly Subquadratic Time}

\author{
 Masoud Seddighin\thanks{Tehran Institute for Advanced Studies.}
 \and
 Saeed Seddighin\thanks{Independent Researcher.}
}

\begin{document}
\newcommand{\ignore}[1]{}
\renewcommand{\theenumi}{(\roman{enumi}).}
\renewcommand{\labelenumi}{\theenumi}
\sloppy
\date{}

\maketitle

\thispagestyle{empty}

\begin{abstract}
\input{src/abstract.tex}
\end{abstract}
\input{src/intro.tex}
\input{src/preliminaries.tex}
\input{src/results.tex}
\input{src/algorithm.tex}
\input{src/witness.tex}
\input{src/interference.tex}
\input{src/compression.tex}
\input{src/proof.tex}
\input{src/ai.tex}
\bibliographystyle{unsrtnat}
\bibliography{draft}

\end{document}

%% file: src/macros.tex
\newcommand{\lcs}{\mathsf{lcs}}
\newcommand{\opt}{\mathsf{opt}}
\newcommand{\ex}{\mathsf{ex}}
\newcommand{\kept}{\mathsf{kept}}

\newcommand{\E}{\mathbb{E}}
\newcommand{\one}{\mathbf{1}}
\newcommand{\eps}{\varepsilon}
\DeclareMathOperator{\KL}{KL}
\DeclareMathOperator{\Ent}{H}
\DeclareMathOperator{\Bin}{Bin}
\DeclareMathOperator{\ram}{ram}
\newcommand{\tend}{t_{\mathrm{end}}}
\DeclareMathOperator{\tow}{tow}
\newcommand{\hmax}{h_{\max}}
\newcommand{\Dense}{\textup{\textsc{Dense}}}
\newcommand{\Core}{\textup{\textsc{Core}}}
\newcommand{\Solve}{\textup{\textsc{Approx-LCS}}}
\newcommand{\cl}{\mathcal}

\definecolor{cola}{RGB}{214,39,40}
\definecolor{colb}{RGB}{31,119,180}
\definecolor{colc}{RGB}{44,160,44}
\definecolor{colref}{RGB}{150,150,150}
\definecolor{colhl}{RGB}{255,236,179}

%% file: src/abstract.tex
The longest common subsequence (\textsf{LCS}) of two strings of length $n$ can be computed in quadratic time, and despite decades of work, no algorithm is known that computes it in truly subquadratic time. This has motivated a long line of work on approximation algorithms. For strings over an alphabet $\Sigma$, a simple counting argument shows that the longest common subsequence that uses a single symbol is a $|\Sigma|$-approximation, and it can be found in linear time. Rubinstein and Song broke this barrier for binary strings of equal length, and Akmal and Vassilevska Williams, together with He and Li, extended their result to every alphabet of constant size $|\Sigma|\ge2$, with an approximation factor of $(1-\eps_\Sigma)|\Sigma|$ for some $\eps_\Sigma>0$ that depends on $|\Sigma|$. However, whether an $o(|\Sigma|)$-approximation is possible in truly subquadratic time has remained a long-standing open question. In this paper, we resolve this question: we give a randomized algorithm that, in time $n^{39/20+o(1)}$, approximates \textsf{LCS} within a factor of\footnote{Here, $\log^*$ is the iterated logarithm, and the logarithms are applied to it: $\log\log^*|\Sigma|=\log(\log^*|\Sigma|)$ and $\log\log\log^*|\Sigma|=\log(\log(\log^*|\Sigma|))$.}
\[
O\Big(|\Sigma|\cdot\frac{\log\log\log^*|\Sigma|}{\log\log^*|\Sigma|}\Big).
\]

%% file: src/intro.tex
\section{Introduction}\label{sec:intro}

The \emph{longest common subsequence} (\textsf{LCS}) of two strings $X$ and $Y$ is a longest string that is a subsequence of both of them. It is one of the most basic measures of similarity between strings, and it has been studied for decades, both for its own sake and for its applications in computational biology, file comparison, and data analysis~\cite{hunt1977fast,bergroth2000survey}. The classic dynamic program of Wagner and Fischer~\cite{wagner1974string} computes the \textsf{LCS} of two strings of length $n$ in time $O(n^2)$, and the best known algorithms improve on this only by polylogarithmic factors~\cite{masek1980faster}. No algorithm with running time $O(n^{2-\eps})$ for a constant $\eps>0$, which we call \emph{truly subquadratic}, is known, even for binary strings. It is therefore natural to ask how well the \textsf{LCS} can be \emph{approximated} in truly subquadratic time.

The answer depends on the parameter against which one measures the approximation factor. As a function of the length $n$, the trivial factor $\sqrt n$ in linear time was improved by Hajiaghayi, Seddighin, Seddighin, and Sun~\cite{hajiaghayi2019approximating}, and then by Bringmann and Das~\cite{bringmann2021linear}, who obtained a factor of $\tilde O(n^{0.4})$ in linear time. As a function of the normalized length $\lambda=\lcs(X,Y)/n$ of the solution, Rubinstein, Seddighin, Song, and Sun~\cite{rubinstein2019approximation} approximated the \textsf{LCS} within a factor of $O(\lambda^{-3})$ in truly subquadratic time. In this paper, we measure the approximation factor against the size of the alphabet.

\paragraph{The alphabet barrier.} Let $\Sigma$ be the alphabet, let $k=|\Sigma|$, and let $\opt=\lcs(X,Y)$. For every symbol $\sigma$, the longest common subsequence that uses only $\sigma$ has length $\min\{\#_\sigma(X),\#_\sigma(Y)\}$, where $\#_\sigma(X)$ is the number of occurrences of $\sigma$ in $X$. An optimal common subsequence uses at most $k$ different symbols, so one of them appears in it at least $\opt/k$ times. Hence the trivial algorithm, which returns the best single symbol, is a $k$-approximation, and it runs in linear time. Remarkably, nothing substantially better is known. Whether the \textsf{LCS} can be approximated within a factor of $o(|\Sigma|)$ in truly subquadratic time has been a long-standing open question~\cite{abboud2016talk,akmal2021improved}. Even improving the factor $|\Sigma|$ by a constant was open until recently. For binary strings, Rubinstein and Song~\cite{rubinstein2020reducing} approximated the \textsf{LCS} within a factor of $2(1-\eps)$ for a constant $\eps>0$, through a reduction to approximate edit distance, provided that the two strings have the same length, and He and Li~\cite{he2023approximating} removed this assumption. Akmal and Vassilevska Williams~\cite{akmal2021improved} showed that the binary case is the hardest one: combined with the result of He and Li, their reduction gives an approximation factor of $(1-\eps_k)k$ for every constant alphabet size $k\ge2$, where $\eps_k>0$ depends on $k$. (For $k=1$, the single-symbol algorithm is exact.) These results beat the trivial factor by a constant for every fixed alphabet with at least two symbols, but they do not give a factor of $o(|\Sigma|)$. If all symbols appear equally often in the two strings, the algorithm of Rubinstein et al.~\cite{rubinstein2019approximation} gives a factor of $O(|\Sigma|^{3/4})$. For strings whose symbols have arbitrary frequencies, no approximation factor of $o(|\Sigma|)$ was known.

\subsection{Our Contribution}\label{sec:contribution}

We answer this question.

\begin{theorem}[Main result, informal]\label{thm:informal}
There is a randomized algorithm that, given two strings of length at most $n$ over an alphabet $\Sigma$, runs in time $n^{39/20+o(1)}$, and with high probability approximates the length of their longest common subsequence within a factor of
\[
O\Big(|\Sigma|\cdot\frac{\log\log\log^*|\Sigma|}{\log\log^*|\Sigma|}\Big).
\]
\end{theorem}

In other words, with high probability our algorithm reports a value between $\gamma\cdot\opt/|\Sigma|$ and $\opt$, where $\gamma=\Omega(\log\log^*|\Sigma|/\log\log\log^*|\Sigma|)$. Thus it improves the worst-case approximation factor $|\Sigma|$ of the trivial algorithm by a factor that grows without bound with the size of the alphabet. \Cref{thm:main} in \cref{sec:results} states the result formally.

Two remarks are in order. First, the gain $\gamma$ grows extremely slowly, more slowly than $\log^*|\Sigma|$, since our analysis applies Ramsey's theorem twice, to colorings of large sets (\cref{rem:tower}). Our goal is qualitative: we show that the trivial factor $|\Sigma|$ is not the right answer. Second, the exponent $39/20$ is inherited from the algorithm of Rubinstein et al.~\cite{rubinstein2019approximation}, which we use as a black box; every other step of our algorithm runs in time $n^{1+o(1)}$.

\paragraph{The main idea in a nutshell.} The trivial algorithm can be far from optimal only if an optimal solution is spread over many symbols, each of which is scarce in one of the two strings: the solution uses a constant fraction of all copies of the symbol in that string. We show that such a solution has a lot of structure, which an algorithm can find quickly without knowing the solution. To output $g$ times $\opt/|\Sigma|$, it suffices to find a common subsequence of length $2gf$, where $f\approx\opt/(2|\Sigma|)$. We fix a set of $s=2^\ell$ symbols for a large $\ell$, which the solution uses $f$ times each, so the solution restricted to these symbols has length $sf$, and we only need a tiny fraction of it. Our algorithm
\begin{itemize}
\item packs runs of equal symbols of the string $X$ in which the symbols are scarce, using weighted interval scheduling;
\item reads the other string $Y$ with a \emph{clock}, which ticks only when many symbols have recently appeared often enough; and
\item if the clock runs long, aligns the runs of $X$ with $Y$ by a single shift, which directly gives a common subsequence of length $2gf$; and if the clock runs short, it compresses $Y$ into a few short strings, one of which has a common subsequence of length $sf/\mathrm{poly}(\ell)$ with $X$, so that the density-based algorithm of Rubinstein et al.~\cite{rubinstein2019approximation} returns a value of at least $2gf$.
\end{itemize}
The analysis shows that an optimal solution has the structure that both cases need. It uses a \emph{reference measure}, which we place on a few symbols of the solution that the algorithm never sees, two applications of Ramsey's theorem, which select well-behaved symbols, and an entropy argument for nested intervals, which controls how different symbols interfere with each other. \Cref{sec:results} explains these ideas in detail.

\subsection{Related Work}\label{sec:related}

\paragraph{Exact algorithms.} The quadratic dynamic program for \textsf{LCS}~\cite{wagner1974string} can be implemented in linear space~\cite{hirschberg1975linear}, and it can be sped up by a polylogarithmic factor using the Four Russians technique~\cite{masek1980faster}. Many algorithms are faster on special inputs, for example if the strings have few matching pairs~\cite{hunt1977fast}; see~\cite{bergroth2000survey} for a survey.

\paragraph{Approximation in terms of the length.} For every $0\le x\le1/2$, a random sample of positions gives an $O(n^{x})$-approximation in time $O(n^{2-2x})$, which yields the factor $O(\sqrt n)$ in linear time. Hajiaghayi et al.~\cite{hajiaghayi2019approximating} gave the first linear-time algorithm that beats the factor $\sqrt n$, in expectation, and Bringmann and Das~\cite{bringmann2021linear} improved the factor to $\tilde O(n^{0.4})$ in linear time, with high probability, together with a tradeoff for every truly subquadratic running time. Boneh, Golan, and Kraus~\cite{boneh2025deterministic} recently gave a deterministic algorithm with factor $O(n^{3/4}\log n)$ in near-linear time.

\paragraph{Approximation in terms of the density.} Rubinstein et al.~\cite{rubinstein2019approximation} showed that if $\lcs(X,Y)=\lambda n$, then $\lcs(X,Y)$ can be approximated within a factor of $O(\lambda^{-3})$ in time $\tilde O(n^{39/20})$, without knowing $\lambda$; that is, their algorithm retains an $\Omega(\lambda^3)$ fraction of $\lcs(X,Y)$. Their algorithm extends the triangle-inequality framework that was developed for edit distance~\cite{boroujeni2018approximating,chakraborty2018approximating} to the non-metric setting of \textsf{LCS}. We use the algorithm of Rubinstein et al.\ as a black box on short strings with a large common subsequence (\cref{thm:dense}), and any truly subquadratic algorithm that retains a $\mathrm{poly}(\lambda)$ fraction would serve equally well.

\paragraph{Approximation in terms of the alphabet.} As discussed above, the trivial algorithm is a $|\Sigma|$-approximation. For binary strings, Rubinstein and Song~\cite{rubinstein2020reducing} beat the factor $2$ for strings of equal length, by a reduction to approximate edit distance, and He and Li~\cite{he2023approximating} extended this to strings of arbitrary lengths, in almost-linear time. Akmal and Vassilevska Williams~\cite{akmal2021improved} reduced the problem for every constant alphabet size to the binary case, and they also beat the factor $|\Sigma|$ by a constant for strings of equal length over every alphabet of constant size $|\Sigma|\ge2$. Together, these results beat the trivial factor by a constant for every constant alphabet size $|\Sigma|\ge2$. To the best of our knowledge, no approximation factor of $o(|\Sigma|)$ was known before. Abboud~\cite{abboud2016talk} listed the best approximation factor for \textsf{LCS} in truly subquadratic time as a major open question, pointing out the trivial $|\Sigma|$-approximation, and Akmal and Vassilevska Williams~\cite{akmal2021improved} stated that even beating the factor $|\Sigma|$ by a constant was open in general.

\paragraph{Approximation and circuit lower bounds.} Abboud and Backurs~\cite{abboud2017towards} and Abboud and Rubinstein~\cite{abboud2018fast} showed that certain fast approximation algorithms for \textsf{LCS} would imply new circuit lower bounds, which suggests that such algorithms are hard to find.

\paragraph{Organization.} \Cref{sec:prelim} sets up our notation and the black box of Rubinstein et al. \Cref{sec:results} states our result formally and explains the ideas behind the algorithm and its analysis; it can be read on its own. \Cref{sec:algorithm} describes the algorithm in detail and bounds its running time. The next three sections study the structure of an optimal solution: \cref{sec:witness} defines the witness, the reference measure, and clumps, and proves that the witness contains many disjoint runs; \cref{sec:interference} proves that different symbols interfere only mildly, using Ramsey's theorem and an entropy argument; and \cref{sec:compression} shows that compression keeps a large part of the witness. \Cref{sec:proof} puts everything together and proves our main theorem, and \cref{sec:ai} describes the use of AI tools in this work.

%% file: src/preliminaries.tex
\section{Preliminaries}\label{sec:prelim}

In this section, we set up our notation, define the problem, and state the two results that we use as black boxes: the density-based approximation algorithm of Rubinstein et al.~\cite{rubinstein2019approximation}, and Ramsey's theorem.

\paragraph{Notation.} We write $[n]=\{1,\ldots,n\}$ and $x^+=\max\{x,0\}$ for a real number $x$. We write $\log$ for the binary logarithm and $\ln$ for the natural logarithm. Lowercase letters denote numbers, such as lengths, counts, thresholds, scales, and times, as well as indices and positions. Uppercase letters denote strings, sets, intervals, and random variables, and calligraphic letters denote families of sets or intervals. We denote the symbols of the alphabet by Greek letters, such as $\sigma$ and $\sigma'$.

\paragraph{Strings.} A string $Z$ is a finite sequence of symbols. Its length is $|Z|$, its positions are $1,\ldots,|Z|$, and $Z[x]$ is the symbol at position $x$. An \emph{interval} of $Z$ is a set $[x,y]=\{x,x+1,\ldots,y\}$ of consecutive positions, and its length is $|[x,y]|=y-x+1$. The \emph{span} of a nonempty set of positions is the smallest interval that contains it. For a symbol $\sigma$, we denote by $\#_\sigma(Z)$ the number of occurrences of $\sigma$ in $Z$, and for an interval $I$ of $Z$, we denote by $\#_\sigma(I)$ the number of positions $x\in I$ with $Z[x]=\sigma$; the string will always be clear from the context. For a set $D$ of symbols, we write $\#_D(Z)=\sum_{\sigma\in D}\#_\sigma(Z)$ and $\#_D(I)=\sum_{\sigma\in D}\#_\sigma(I)$. The \emph{projection} $Z|_S$ of $Z$ onto a set $S$ of symbols is the subsequence of $Z$ that consists of all occurrences of symbols of $S$.

A string $W$ is a \emph{subsequence} of $Z$ if there is an \emph{embedding} of $W$ into $Z$, that is, a strictly increasing map $\iota:[|W|]\to[|Z|]$ with $Z[\iota(x)]=W[x]$ for every position $x$ of $W$. A \emph{common subsequence} of $X$ and $Y$ is a subsequence of both, and $\lcs(X,Y)$ is the length of a longest common subsequence. We use two simple facts throughout. If $X'$ and $Y'$ are subsequences of $X$ and $Y$, then every common subsequence of $X'$ and $Y'$ is a common subsequence of $X$ and $Y$, so $\lcs(X',Y')\le\lcs(X,Y)$; in particular, this holds for the projections $X'=X|_S$ and $Y'=Y|_S$. And if $W$ is a common subsequence of $X$ and $Y$, then $W|_S$ is a common subsequence of $X|_S$ and $Y|_S$.

\paragraph{The problem.} Throughout the paper, $X$ and $Y$ are the two input strings, and $n\ge\max\{|X|,|Y|\}$. We denote by $\Sigma$ the set of symbols that occur in $X$ or in $Y$, by $k=|\Sigma|$ the size of the alphabet, and by
\[
\opt=\lcs(X,Y)
\]
the length of a longest common subsequence. If $X$ and $Y$ are both empty, then $k=0$ and $\opt=0$, and our algorithm outputs $0$ (\cref{sec:full}); we exclude this trivial case from all statements about approximation factors. Hence we assume from now on that $k\ge1$ and $n\ge1$. Note that $k\le|X|+|Y|\le2n$. The best common subsequence that uses a single symbol has length
\[
\opt_1=\max_{\sigma\in\Sigma}\min\{\#_\sigma(X),\#_\sigma(Y)\}.
\]
For $\alpha\ge1$, an \emph{$\alpha$-approximation} of $\opt$ is a number in the interval $[\opt/\alpha,\opt]$. Since an optimal common subsequence uses at most $k$ different symbols, one of them occurs in it at least $\opt/k$ times, and it occurs at least as often in $X$ and in $Y$. Hence
\begin{equation}\label{eq:trivial}
\frac{\opt}{k}\le\opt_1\le\opt,
\end{equation}
that is, $\opt_1$ is a $k$-approximation of $\opt$, which can be computed in linear time. We call the algorithm that outputs $\opt_1$ the \emph{single-symbol algorithm}.

\paragraph{The density algorithm.} Our algorithm reduces the problem to instances in which the two strings have a common subsequence whose length is a large fraction of their lengths. On such instances, we use the algorithm of Rubinstein, Seddighin, Song, and Sun~\cite{rubinstein2019approximation}.

\begin{theorem}[\cite{rubinstein2019approximation}]\label{thm:dense}
There is an absolute constant $c_0>0$ and a randomized algorithm $\Dense$ with the following guarantee. Given two strings $Z_1$ and $Z_2$ of length at most $m$, $\Dense$ runs in time $\tilde O(m^{39/20})$ and outputs a number $\tilde d$ such that, with probability at least $2/3$,
\[
c_0\cdot\frac{d^4}{m^3}\le\tilde d\le d,\qquad\text{where }d=\lcs(Z_1,Z_2).
\]
\end{theorem}

Rubinstein et al.~\cite{rubinstein2019approximation} state their result for two strings of the same length $m$: if $d=\lambda m$, then their algorithm approximates $d$ within a factor of $O(\lambda^{-3})$, that is, it outputs a number between $\Omega(\lambda^3)\cdot d=\Omega(d^4/m^3)$ and $d$. Strings of different lengths can be padded to the same length by appending copies of a new symbol to the shorter string, which does not change their \textsf{LCS}. Running $\Dense$ $O(\log n)$ times independently and taking the median of the outputs reduces the failure probability to $n^{-10}$, by a Chernoff bound.

\begin{remark}[Finding a common subsequence]\label{rem:witness}
\Cref{thm:dense} approximates the \emph{length} of the \textsf{LCS}, and so does our main theorem. Every other step of our algorithm constructs an actual common subsequence. Hence, if $\Dense$ also reports a common subsequence of the length that it outputs, then so does our algorithm. Our results do not depend on this, so we state them for the length only.
\end{remark}

\paragraph{Ramsey's theorem.} A \emph{$t$-set} is a set of size $t$. Let $d,t,c$ be positive integers. A \emph{$c$-coloring} of the $d$-subsets of a finite set $U$ assigns one of $c$ colors to every $d$-subset of $U$. A set $H\subseteq U$ is \emph{homogeneous} if all $d$-subsets of $H$ have the same color.

\begin{theorem}[Ramsey~\cite{ramsey1930problem}; see also~\cite{graham1990ramsey}]\label{thm:ramsey}
For all positive integers $d,t,c$, there is a finite number $\ram_d(t;c)$ such that, for every finite set $U$ with $|U|\ge\ram_d(t;c)$, every $c$-coloring of the $d$-subsets of $U$ has a homogeneous $t$-set.
\end{theorem}

\paragraph{Towers.} To bound our approximation factor explicitly, we use the \emph{tower function}, defined by $\tow(0,x)=x$ and $\tow(h+1,x)=2^{\tow(h,x)}$, and the \emph{iterated logarithm}, defined by $\log^*x=0$ for $x\le1$ and $\log^*x=1+\log^*(\log x)$ for $x>1$. Thus $\log^*x\le h$ if and only if $x\le\tow(h,1)$, and $\tow(h,x)\le\tow(h+\log^*x,1)$. The classic argument of Erd\H{o}s and Rado~\cite{erdos1952combinatorial} shows that the Ramsey numbers of \cref{thm:ramsey} are at most towers whose height is proportional to the size of the colored sets. We use the following crude form of their bound, and include its short proof for completeness.

\begin{lemma}[Erd\H{o}s--Rado bound~\cite{erdos1952combinatorial,graham1990ramsey}]\label{lem:erdosrado}
For all integers $d,t,c\ge2$,
\begin{equation}\label{eq:erdosrado}
\ram_d(t;c)\le\tow(2d,\,ct).
\end{equation}
\end{lemma}
\begin{proof}
If $d>t$, then every $t$-set is homogeneous, since it has no $d$-subsets, so $\ram_d(t;c)\le t$. We prove the lemma for $2\le d\le t$ by induction on $d$. Let $u=\tow(2d-2,ct)$. Then $u\ge\ram_{d-1}(t;c)$: for $d=2$, the pigeonhole principle gives $\ram_1(t;c)\le c(t-1)+1\le ct\le u$, and for $d\ge3$, this is the induction hypothesis.

Let $U$ be an ordered set of $N\ge(u+1)\,c^{\binom u{d-1}}$ elements, and fix a $c$-coloring of its $d$-subsets. We select elements $v_1<v_2<\cdots<v_u$ and maintain a \emph{pool} $P_j$ of elements larger than $v_j$, starting with $P_0=U$. In step $j\in[u]$, we let $v_j$ be the smallest element of $P_{j-1}$ and remove it. Then, for every $(d-1)$-set $D$ that consists of $v_j$ and $d-2$ of the elements $v_1,\ldots,v_{j-1}$, one after the other, we partition the current pool according to the color of $D\cup\{x\}$ for $x$ in the pool, and we keep a largest class. Step $j$ performs $r_j=\binom{j-1}{d-2}$ such refinements, and $\sum_{j\le u}r_j=\binom u{d-1}$. By induction on $j$, the pool after step $j$ has at least $(u+1-j)\,c^{\binom u{d-1}-\sum_{i\le j}r_i}$ elements, since removing $v_j$ costs one element and every refinement keeps at least a $1/c$ fraction. In particular, $P_u$ is nonempty.

By construction, for every $(d-1)$-set $D\subseteq\{v_1,\ldots,v_u\}$, all sets $D\cup\{x\}$ with $x$ in the pool immediately after refining $D$ have the same color, which we call the color of $D$. Every later $v_i$ and every element of $P_u$ lies in that pool, since the pool only shrinks. Since $u\ge\ram_{d-1}(t;c)$, the induced coloring of the $(d-1)$-subsets of $\{v_1,\ldots,v_u\}$ has a homogeneous $t$-set $T$. Every $d$-subset of $T$ has the color of its $d-1$ smallest elements, so $T$ is homogeneous for the original coloring. Hence $\ram_d(t;c)\le(u+1)c^{\binom u{d-1}}$.

It remains to show that $(u+1)c^{\binom u{d-1}}\le2^{2^u}=\tow(2d,ct)$, that is,
\begin{align*}
\log(u+1)+\tbinom u{d-1}\log c&\le\log(u+1)+u^{d-1}\log c\\
&\le\log(u+1)+2^{(d-1)\log u+\log\log c}\\
&\le2^u &&\text{(by the next paragraph)}.
\end{align*}
Indeed, $u\ge\tow(2,ct)=2^{2^{ct}}$, so $\log\log u\ge ct\ge\max\{d,\log c\}$, and therefore $(d-1)\log u+\log\log c\le\log u\cdot\log\log u+\log\log u\le u/2$, since $u\ge2^{16}$. Hence the middle expression is at most $\log(u+1)+2^{u/2}\le2^u$.
\end{proof}

We apply \cref{thm:ramsey} to sets of symbols that are ordered in a fixed way. The color of a $d$-set may then depend on the order of its elements, since a $d$-set has exactly one increasing ordering.

%% file: src/results.tex
\section{Our Results and Techniques}\label{sec:results}

In this section, we state our result formally and explain the ideas behind the algorithm and its analysis. We keep the discussion informal and refer to the later sections for the details. Throughout, $X$ and $Y$ are the input strings, $k$ is the number of distinct symbols that occur in them, and $\opt=\lcs(X,Y)$, as defined in \cref{sec:prelim}.

\subsection{The Main Result}\label{sec:main-result}

\begin{restatable}{theorem}{mainthm}\label{thm:main}
There is a randomized algorithm that, given two strings $X$ and $Y$ of length at most $n$, runs in time $n^{39/20+o(1)}$ and, with high probability, approximates $\opt$ within a factor of
\[
O\Big(k\cdot\frac{\log\log\log^*k}{\log\log^*k}\Big).
\]
More precisely, there is an absolute constant $c_1>0$ such that, with high probability, the output lies between $\gamma(k)\cdot\opt/k$ and $\opt$, where $\gamma(k)=\max\{1,\ c_1\log\log^*k/\log\log\log^*k\}$ for $k\ge16$, and $\gamma(k)=1$ otherwise.
\end{restatable}

Here, and throughout the paper, \emph{with high probability} means with probability at least $1-1/n$. We derive \cref{thm:main} from the following statement, which is what we prove in \cref{sec:proof}. It refers to the algorithm $\Solve$ that we describe in \cref{sec:algorithm}.

\begin{restatable}{theorem}{gainthm}\label{thm:gain}
The algorithm $\Solve$ runs in time $n^{39/20+o(1)}$ and, with high probability, outputs a number in $[\opt_1,\opt]$. Moreover, there is an absolute constant $c_2$ such that, for every positive integer $g$, if $\log^*k\ge2^{c_2\,g\log(2g)}$, then with high probability its output is at least $g\cdot\opt/k$.
\end{restatable}

\begin{proof}[of \cref{thm:main} using \cref{thm:gain}]
By~\eqref{eq:trivial} and \cref{thm:gain}, the output of $\Solve$ lies in $[\opt_1,\opt]\subseteq[\opt/k,\opt]$ with high probability, so it suffices to consider large $k$. Let $h=\log^*k$, and let $g$ be the largest positive integer with $2^{c_2g\log(2g)}\le h$, if there is one. Then $2^{c_2(g+1)\log(2g+2)}>h$, that is, $(g+1)\log(2g+2)>\log h/c_2$, and therefore $g\ge c_1\log h/\log\log h$ for a suitable absolute constant $c_1>0$ and all large $h$. By \cref{thm:gain}, the output is at least $g\cdot\opt/k$ with high probability. Choosing $c_1$ small enough also covers the remaining values of $k\ge16$, for which $c_1\log h/\log\log h\le1$.
\end{proof}

The algorithm does not know $g$: a single algorithm improves the worst-case factor $k$ of the trivial algorithm by a factor $\gamma(k)$ that grows with the alphabet. This gain grows extremely slowly, much more slowly than $\log^*k$. For example, with the constants of our proof, and assuming that the constant $c_0$ of \cref{thm:dense} satisfies $c_0\ge2^{-1000}$, for a gain of $g=2$, the value $\ell=410{,}000$ suffices, which gives the sufficient threshold $\log^*k\ge2^{820001}+1$ (\cref{sec:quantitative}). So for every alphabet that can be written down, the guarantee is the trivial factor $k$. Our result is qualitative: it shows that the factor $k$ is not the right answer, and we do not know whether a much better factor, such as $k/\log k$ or $k^{1-\eps}$, is possible in truly subquadratic time. \Cref{rem:tower} below explains where the slow growth comes from.

\begin{remark}[Larger alphabets]\label{rem:alphabet}
We defined $k$ as the number of symbols that occur in the input. If the strings are over a larger alphabet $\Sigma'$, then \cref{thm:main} still gives an approximation factor of $O(|\Sigma'|\log\log\log^*|\Sigma'|/\log\log^*|\Sigma'|)$. Indeed, let $k'=|\Sigma'|\ge k$. If $k\le\sqrt{k'}$, then the output is at least $\opt/k\ge\sqrt{k'}\cdot\opt/k'$. Otherwise, the output is at least $\gamma(k)\cdot\opt/k\ge\gamma(k)\cdot\opt/k'$, where $\log^*k\ge\log^*\sqrt{k'}\ge\log^*k'-1$. In both cases, the output is at least $\Omega(\log\log^*k'/\log\log\log^*k')\cdot\opt/k'$.
\end{remark}

\begin{remark}[Where the slow growth comes from]\label{rem:tower}
To beat the trivial algorithm by a factor of $g$, our analysis works with $s=2^\ell$ symbols, where $\ell=O(g\log(2g))$ (\cref{lem:ell}). It then applies Ramsey's theorem twice, to colorings of sets of about $s\,\mathrm{poly}(\ell)$ symbols and of about $s/g$ symbols (\cref{lem:interference,lem:excess}). Ramsey numbers for colorings of $d$-sets are at most towers of height $O(d)$, so our proof needs an alphabet whose size is a tower of height $2^{O(g\log(2g))}$. Inverting this gives a gain of $\Omega(\log\log^*k/\log\log\log^*k)$. We prove this bound in \cref{sec:quantitative}. The tower arises from applying general hypergraph Ramsey bounds at growing uniformity, which is a limitation of our proof, not necessarily of the problem. Exploiting the structure of our colorings may give a stronger bound.
\end{remark}

\subsection{Where the Difficulty Lies}\label{sec:difficulty}

\begin{figure}[t]
\centering
\begin{tikzpicture}[
  sym/.style={circle,draw,minimum size=5.2mm,inner sep=0pt,font=\small},
  A/.style={sym,fill=cola!25}, B/.style={sym,fill=colb!25}, C/.style={sym,fill=colc!25}, O/.style={sym,fill=gray!12}]
\node[anchor=east] at (-0.35,1.7) {$X$};
\node[anchor=east] at (-0.35,0) {$Y$};
\foreach \i/\s/\l in {1/A/a,2/B/b,3/O/d,4/C/c,5/A/a,6/B/b,7/C/c,8/B/b}
  {\node[style=\s] (x\i) at ({1.1+1.27*(\i-1)},1.7) {$\l$};}
\foreach \i/\s/\l in {1/A/a,2/A/a,3/A/a,4/B/b,5/C/c,6/C/c,7/A/a,8/A/a,9/B/b,10/B/b,11/B/b,12/C/c,13/C/c,14/C/c}
  {\node[style=\s] (y\i) at ({0.8*(\i-1)},0) {$\l$};}
\foreach \a/\b in {1/1,2/4,4/5,5/7,6/9,7/12}
  {\draw[thick] (x\a) -- (y\b); \draw[very thick] (x\a) circle (2.6mm); \draw[very thick] (y\b) circle (2.6mm);}
\end{tikzpicture}
\caption{A common subsequence $W=abcabc$ of $X$ and $Y$ (lines). In $X$, the symbols of $W$ are \emph{scarce}: every symbol occurs in $X$ only a little more often than in $W$. In $Y$, a symbol may occur many more times than in $W$. Coping with these extra occurrences is the main difficulty.}
\label{fig:witness}
\end{figure}
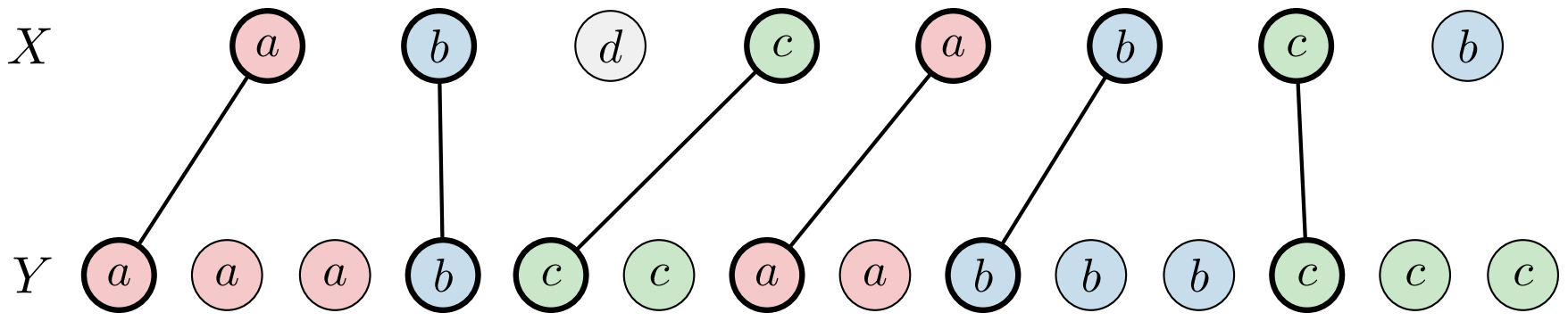

Fix a positive integer $g$. We want to output a value of at least $g\cdot\opt/k$. If $\opt_1\ge g\cdot\opt/k$, the single-symbol algorithm does this, so assume that $\opt_1<g\cdot\opt/k$. Then an optimal solution must be spread over many symbols, and no symbol can be frequent in both strings. \Cref{lem:witness} makes this precise. Let
\[
f=\left\lceil\frac{\opt}{2k}\right\rceil.
\]
Then
\begin{itemize}
\item more than $k/(2g)$ symbols occur at least $f$ times in a fixed optimal common subsequence; we call these symbols \emph{balanced};
\item every symbol occurs fewer than $2gf$ times in $X$ or in $Y$, since $\opt_1<2gf$; and
\item it suffices to output a value of at least $2gf$, since $2gf\ge g\cdot\opt/k$.
\end{itemize}
For a set $\Lambda$ of balanced symbols, we keep exactly $f$ occurrences of every symbol of $\Lambda$ in the optimal common subsequence and remove everything else. This gives a common subsequence $W$ of $X$ and $Y$, which we call the \emph{witness}, in which every symbol of $\Lambda$ occurs exactly $f$ times. The algorithm never sees the witness; it only appears in the analysis. \Cref{fig:witness} shows an example.

\paragraph{A large gap to exploit.} Our target $2gf$ is only a constant multiple of $\opt/k$. On the other hand, the witness contains $f$ occurrences of each of its symbols, and the number of balanced symbols grows with $k$. Suppose that we focus on a set $S$ of $s$ symbols of the witness, where $s$ is a huge constant. Then $W|_S$ has length $sf$, and we only need to recover a $2g/s$ fraction of it. We set
\[
s=2^\ell
\]
for a large integer $\ell$, and all the losses in our analysis are polynomial in $\ell$, of a degree that depends only on $g$, that is, polylogarithmic in $s$. Since $2^\ell$ grows faster than every polynomial in $\ell$, the gain wins if $\ell$ is large enough as a function of $g$.

\paragraph{The easy case: scarce symbols in both strings.} Suppose that every symbol of $S$ occurs fewer than $2gf$ times in \emph{both} strings. Then $X|_S$ and $Y|_S$ have length less than $2gsf$, and they have a common subsequence of length $sf$, namely $W|_S$. The density algorithm of \cref{thm:dense} then gives a value of at least
\[
c_0\cdot\frac{(sf)^4}{(2gsf)^3}=\frac{c_0}{8g^3}\cdot sf,
\]
which is much larger than $2gf$ for large $s$. So the difficulty lies in the string in which the symbols are abundant. By the pigeonhole principle, at least half of the symbols of any set are scarce in the same string. We call this string $X$ and the other string $Y$ (the algorithm tries both possibilities). Hence $X|_S$ has length less than $2gsf$ and contains the witness $W|_S$ of length $sf$, but $Y|_S$ may be arbitrarily long.

\paragraph{Two extreme examples.} The following two examples show what can happen in $Y$.
\begin{itemize}
\item \emph{Periodic:} $Y|_S=(\sigma_1\sigma_2\cdots\sigma_s)^r$ for a large $r$. Every string over $S$ of length at most $r$ is a subsequence of $Y|_S$. In particular, if $r\ge|X|_S|$, then $X|_S$ itself is a common subsequence. Here $Y$ is \emph{rich}: at every point, all symbols have occurred recently.
\item \emph{Sorted:} $Y|_S=\sigma_1^r\sigma_2^r\cdots\sigma_s^r$ for a large $r$. Here $Y$ is \emph{poor}: at every point, only one symbol is active, and most of its occurrences are redundant. Since $W|_S$ is a subsequence of $Y|_S$, it uses the symbols in sorted order, so replacing every block $\sigma_i^r$ by $\sigma_i^f$ does not destroy the witness. After this compression, $Y|_S$ has length $sf$, and we are back in the easy case.
\end{itemize}
Our algorithm interpolates between these two extremes. It measures how rich $Y$ is with a \emph{clock}. If $Y$ stays rich for a long time, the algorithm aligns $X$ with $Y$ by a shift, as in the periodic example. Otherwise, it compresses $Y$, as in the sorted example. The main challenge of the analysis is to show that compression keeps a large part of the witness in general: unlike in the sorted example, the algorithm does not know which occurrences are redundant.

\subsection{The Algorithm in a Nutshell}\label{sec:nutshell}

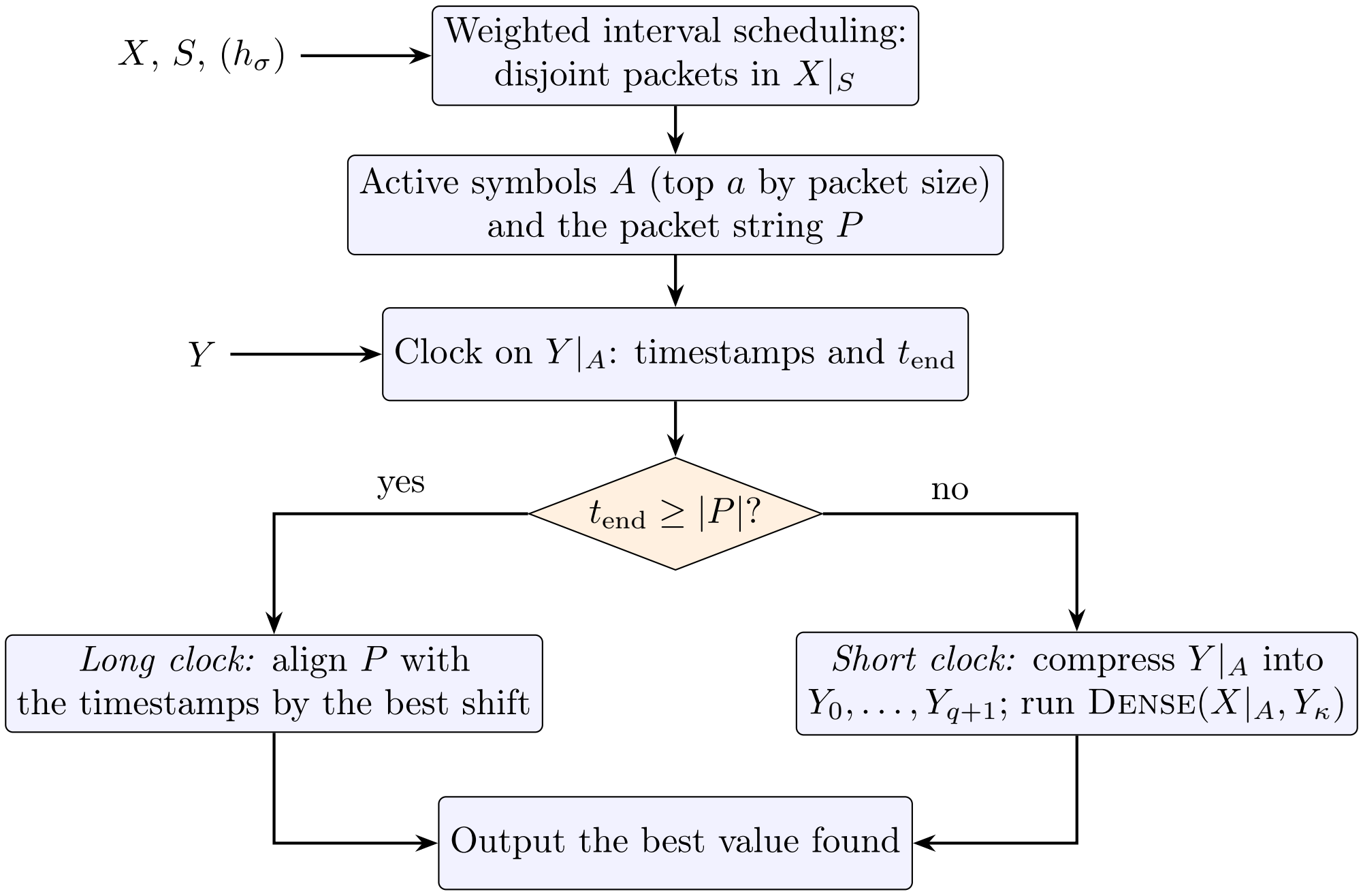
\begin{figure}[t]
\centering
\begin{tikzpicture}[font=\small,
  box/.style={rectangle,rounded corners=2pt,draw,fill=blue!5,align=center,minimum width=4.6cm,minimum height=9mm,inner sep=3pt},
  dec/.style={diamond,aspect=2.6,draw,fill=orange!12,align=center,inner sep=1pt},
  arr/.style={-{Stealth[length=2.2mm]},thick}]
\node[box] (sched) at (0,0) {Weighted interval scheduling:\\ disjoint packets in $X|_S$};
\node[box] (act) at (0,-1.45) {Active symbols $A$ (top $a$ by packet size)\\ and the packet string $P$};
\node[box] (clock) at (0,-2.9) {Clock on $Y|_A$: timestamps and $\tend$};
\node[dec] (dec) at (0,-4.45) {$\tend\ge|P|$?};
\node[box] (long) at (-3.9,-6.1) {\emph{Long clock:} align $P$ with\\ the timestamps by the best shift};
\node[box] (short) at (3.9,-6.1) {\emph{Short clock:} compress $Y|_A$ into\\ $Y_0,\ldots,Y_{q+1}$; run $\Dense(X|_A,Y_\kappa)$};
\node[box] (out) at (0,-7.65) {Output the best value found};
\node (inX) at (-4.6,0) {$X$, $S$, $(h_\sigma)$};
\node (inY) at (-4.6,-2.9) {$Y$};
\draw[arr] (inX) -- (sched);
\draw[arr] (inY) -- (clock);
\draw[arr] (sched) -- (act);
\draw[arr] (act) -- (clock);
\draw[arr] (clock) -- (dec);
\draw[arr] (dec.west) -| node[above,pos=0.25] {yes} (long.north);
\draw[arr] (dec.east) -| node[above,pos=0.25] {no} (short.north);
\draw[arr] (long.south) |- (out.west);
\draw[arr] (short.south) |- (out.east);
\end{tikzpicture}
\caption{The core procedure, described in \cref{sec:nutshell} and in detail in \cref{sec:core}. Its parameters are the set $S$, the packet sizes $h_\sigma$, the scales $w_\sigma$ (used as caps in compression), and three integers $b$, $a$, and $q$. The full algorithm runs it for all choices of the parameters within small blocks of the alphabet, and outputs the best value found.}
\label{fig:pipeline}
\end{figure}

We now describe the core of our algorithm, which \cref{fig:pipeline} summarizes. Besides the two strings, it receives a set $S$ of symbols and, for every symbol $\sigma\in S$, a \emph{packet size} $h_\sigma$ and a \emph{scale} $w_\sigma\ge h_\sigma$. In the analysis, $S$ is a set of well-behaved symbols of the witness, and $w_\sigma$ is the natural scale of $\sigma$, which we define in \cref{sec:overview-reference}. The algorithm does not know these parameters, and it tries all possibilities within small blocks of the alphabet (\cref{sec:overview-together}).

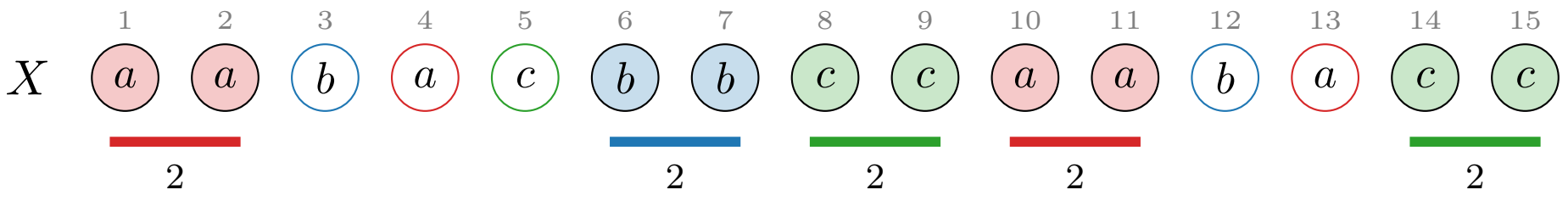
\begin{figure}[t]
\centering
\begin{tikzpicture}[
  sym/.style={circle,draw,minimum size=5.2mm,inner sep=0pt,font=\small},
  A/.style={sym,fill=cola!25}, B/.style={sym,fill=colb!25}, C/.style={sym,fill=colc!25},
  Aw/.style={sym,draw=cola,fill=white}, Bw/.style={sym,draw=colb,fill=white}, Cw/.style={sym,draw=colc,fill=white}]
\node[anchor=east] at (-0.45,0) {$X$};
\foreach \i/\s/\l in {1/A/a,2/A/a,3/Bw/b,4/Aw/a,5/Cw/c,6/B/b,7/B/b,8/C/c,9/C/c,10/A/a,11/A/a,12/Bw/b,13/Aw/a,14/C/c,15/C/c}
  {\node[style=\s] (p\i) at ({0.78*(\i-1)},0) {$\l$}; \node[font=\tiny,gray] at ({0.78*(\i-1)},0.45) {\i};}
\foreach \x/\y/\c/\h in {1/2/cola/2,6/7/colb/2,8/9/colc/2,10/11/cola/2,14/15/colc/2}
  {\draw[line width=2.2pt,\c] ({0.78*(\x-1)-0.12},-0.5) -- ({0.78*(\y-1)+0.12},-0.5);
   \node[font=\scriptsize,below] at ({0.78*(\x-1)/2+0.78*(\y-1)/2},-0.55) {$\h$};}
\end{tikzpicture}
\caption{Packets in $X$ for $h_a=h_b=h_c=2$. A packet of $\sigma$ consists of $h_\sigma$ consecutive occurrences of $\sigma$; in general, other symbols may lie in its span. The five packets have pairwise disjoint spans (bars, with their sizes below) and total size $10$, which is the maximum, and they spell the packet string $P=aa\,bb\,cc\,aa\,cc$. The white occurrences are not used.}
\label{fig:packets}
\end{figure}

\paragraph{Step 1: packets in $X$.} A \emph{packet} of $\sigma$ is a set of $h_\sigma$ consecutive occurrences of $\sigma$ in $X$, that is, consecutive among the occurrences of $\sigma$; other symbols may lie between them. The \emph{span} of a packet is the interval from its first to its last occurrence. Using weighted interval scheduling, the algorithm finds a family of packets with pairwise disjoint spans and maximum total size (\cref{fig:packets}). Since every symbol of $S$ occurs fewer than $2gf$ times in $X$, no symbol can take more than $2gf$ of this total, and a packing of total size $\Omega(sf)$ is spread over many symbols. The algorithm keeps the $a=\Theta(s/g)$ symbols with the largest total packet size, which we call \emph{active}, and denotes their set by $A$. Read from left to right, the packets of the active symbols spell a subsequence $P$ of $X$ that consists of runs: $P=\sigma_1^{h_{\sigma_1}}\sigma_2^{h_{\sigma_2}}\cdots$, where consecutive runs may have the same symbol.

\begin{figure}[t]
\centering
\begin{tikzpicture}[
  sym/.style={circle,draw,minimum size=5.2mm,inner sep=0pt,font=\small},
  A/.style={sym,fill=cola!25}, B/.style={sym,fill=colb!25}, C/.style={sym,fill=colc!25}]
\node[anchor=east] at (-0.5,0) {$Y|_A$};
\node[anchor=east] at (-0.5,-0.6) {\small time};
\foreach \i/\s/\l/\t in {1/A/a/0,2/A/a/0,3/A/a/0,4/A/a/0,5/B/b/0,6/B/b/0,7/C/c/2,8/C/c/2,9/A/a/2,10/A/a/2,11/C/c/4,12/B/b/4,13/B/b/4,14/C/c/4}
  {\node[style=\s] (y\i) at ({0.82*(\i-1)},0) {$\l$}; \node[font=\small] at ({0.82*(\i-1)},-0.6) {$\t$};}
\foreach \i in {3,4} {\draw[very thick,red!80!black] (y\i) circle (3.6mm);}
\node[font=\scriptsize,red!80!black] at ({0.82*2.5},0.62) {heavy};
\foreach \x in {5.5,9.5} {\draw[dashed,gray] ({0.82*\x},0.45) -- ({0.82*\x},-0.9);}
\draw[dashed,gray] ({0.82*13.5},0.45) -- ({0.82*13.5},-0.9);
\node[font=\scriptsize,gray,align=center] at ({0.82*5.5},-1.25) {ticks\\ $0\to1\to2$};
\node[font=\scriptsize,gray,align=center] at ({0.82*9.5},-1.25) {ticks\\ $2\to3\to4$};
\node[font=\scriptsize,gray,align=center] at ({0.82*13.5},-1.25) {ticks\\ $4\to5\to6$};
\end{tikzpicture}
\caption{The clock on $Y|_A$ for $A=\{a,b,c\}$, $h_a=h_b=h_c=2$, and $q=2$; the numbers below the symbols are their timestamps. After the sixth symbol, both $a$ and $b$ are full, so $\varphi(0)=2\ge q$ and the clock ticks to time $1$. The buckets of time $1$ still hold these occurrences, so $\varphi(1)=2$ and the clock ticks again, to time $2$. The third and fourth occurrences of $a$ arrive while $a$ is already full and the clock waits for a second full symbol: they are \emph{heavy} (red rings). Here $\tend=6$, and $\varphi(t)=2$ for all $t<6$.}
\label{fig:clock}
\end{figure}
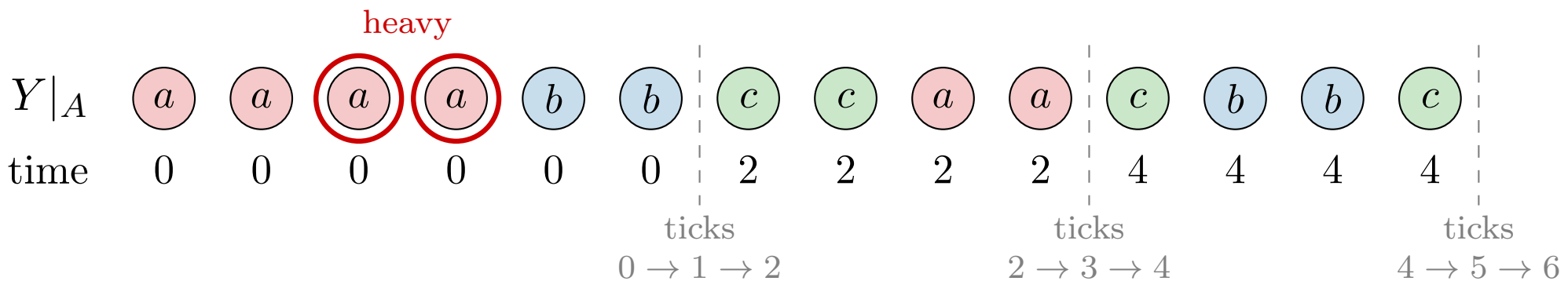

\paragraph{Step 2: the clock on $Y$.} The algorithm reads $Y|_A$ from left to right and gives every symbol a \emph{timestamp}. Imagine that every active symbol $\sigma$ has a bucket that holds the occurrences of $\sigma$ read during the last $h_\sigma$ time units, and that $\sigma$ is \emph{full} if its bucket holds at least $h_\sigma$ occurrences. The clock starts at time $0$. Every symbol receives the current time when it is read, and after every symbol, the clock ticks, that is, the time advances by one, as long as the number of full symbols, counted fractionally, is at least a threshold $q=\Theta(g)$:
\[
\varphi(t)=\sum_{\sigma\in A}\min\Big\{1,\frac{c_\sigma(t)}{h_\sigma}\Big\}\ \ge\ q,
\]
where $c_\sigma(t)$ is the number of occurrences of $\sigma$ read so far whose timestamps lie in $[t-h_\sigma+1,t]$.
Let $\tend$ be the time at which the clock stops. Since a single symbol increases $\varphi$ by at most one, we have $q\le\varphi(t)\le q+1$ for all times $t<\tend$, and every occurrence contributes to at most $h_\sigma$ buckets, so $q\cdot\tend\le|Y|_A|$ (\cref{lem:clock}). The clock thus measures for how long $Y|_A$ keeps about $q$ symbols full. \Cref{fig:clock} shows an example.

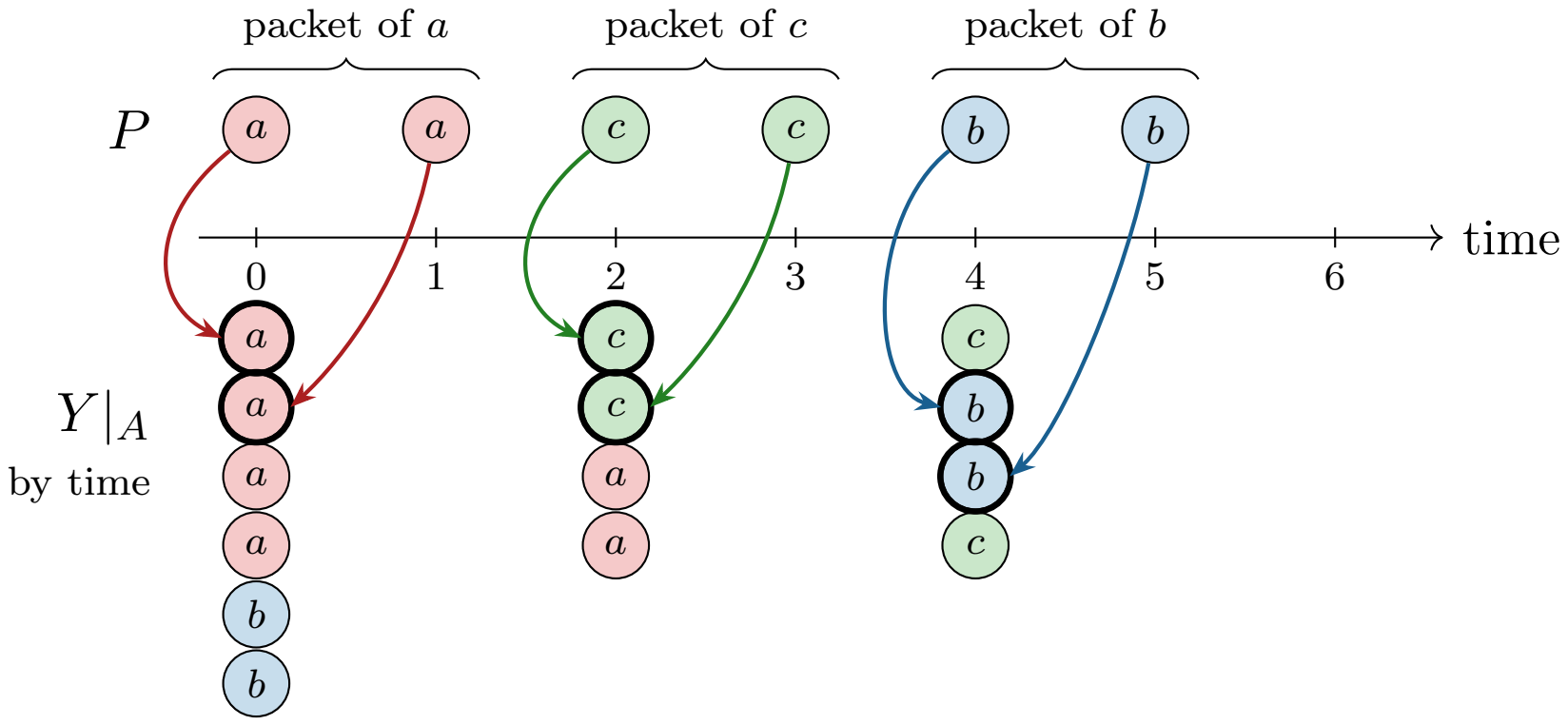
\begin{figure}[t]
\centering
\begin{tikzpicture}[
  sym/.style={circle,draw,minimum size=4.6mm,inner sep=0pt,font=\scriptsize},
  A/.style={sym,fill=cola!25}, B/.style={sym,fill=colb!25}, C/.style={sym,fill=colc!25}]
\def\dx{1.25}
% packet string P on slots 0..5
\node[anchor=east] at (-0.6,1.6) {$P$};
\foreach \t/\s/\l in {0/A/a,1/A/a,2/C/c,3/C/c,4/B/b,5/B/b}
  {\node[style=\s] (s\t) at ({\dx*\t},1.6) {$\l$};}
\draw[decorate,decoration={brace,amplitude=4pt}] ({-0.3},1.95) -- ({\dx+0.3},1.95) node[midway,above=3pt,font=\scriptsize] {packet of $a$};
\draw[decorate,decoration={brace,amplitude=4pt}] ({2*\dx-0.3},1.95) -- ({3*\dx+0.3},1.95) node[midway,above=3pt,font=\scriptsize] {packet of $c$};
\draw[decorate,decoration={brace,amplitude=4pt}] ({4*\dx-0.3},1.95) -- ({5*\dx+0.3},1.95) node[midway,above=3pt,font=\scriptsize] {packet of $b$};
% time axis
\draw[->] (-0.4,0.85) -- ({6.6*\dx},0.85) node[right,font=\small] {time};
\foreach \t in {0,...,6} {\draw ({\dx*\t},0.78) -- ({\dx*\t},0.92); \node[font=\scriptsize,fill=white,inner sep=1pt] at ({\dx*\t},0.58) {$\t$};}
% occurrences by time
\node[anchor=east,align=right] at (-0.6,-0.6) {$Y|_A$\\[-1pt]\scriptsize by time};
\foreach \j/\s/\l in {0/A/a,1/A/a,2/A/a,3/A/a,4/B/b,5/B/b}
  {\node[style=\s] (o0\j) at (0,{0.15-0.48*\j}) {$\l$};}
\foreach \j/\s/\l in {0/C/c,1/C/c,2/A/a,3/A/a}
  {\node[style=\s] (o2\j) at ({2*\dx},{0.15-0.48*\j}) {$\l$};}
\foreach \j/\s/\l in {0/C/c,1/B/b,2/B/b,3/C/c}
  {\node[style=\s] (o4\j) at ({4*\dx},{0.15-0.48*\j}) {$\l$};}
\foreach \n in {o00,o01,o20,o21,o41,o42} {\draw[very thick] (\n) circle (2.45mm);}
\draw[thick,cola!80!black,-{Stealth[length=1.8mm]}] (s0) .. controls (-0.75,1.0) and (-0.75,0.4) .. (o00.west);
\draw[thick,cola!80!black,-{Stealth[length=1.8mm]}] (s1) .. controls ({\dx-0.2},0.6) and (0.6,0.0) .. (o01.east);
\draw[thick,colc!80!black,-{Stealth[length=1.8mm]}] (s2) .. controls ({2*\dx-0.75},1.0) and ({2*\dx-0.75},0.4) .. (o20.west);
\draw[thick,colc!80!black,-{Stealth[length=1.8mm]}] (s3) .. controls ({3*\dx-0.2},0.6) and ({2*\dx+0.6},0.0) .. (o21.east);
\draw[thick,colb!80!black,-{Stealth[length=1.8mm]}] (s4) .. controls ({4*\dx-0.75},1.0) and ({4*\dx-0.75},-0.2) .. (o41.west);
\draw[thick,colb!80!black,-{Stealth[length=1.8mm]}] (s5) .. controls ({5*\dx-0.2},0.6) and ({4*\dx+0.6},-0.5) .. (o42.east);
\end{tikzpicture}
\caption{Aligning the packet string $P=aa\,cc\,bb$ (top) with the timestamps of $Y|_A$ from \cref{fig:clock} (bottom: the occurrences with each timestamp, in their order in $Y$), with shift $\delta=0$. The packet of $\sigma$ that occupies the slots $[t-h_\sigma+1,t]$ is matched with occurrences of $\sigma$ whose timestamps lie in the same window: the packet of $a$ with two $a$'s of time $0$, the packet of $c$ with the two $c$'s of time $2$, and the packet of $b$ with the two $b$'s of time $4$. The windows are disjoint and timestamps are nondecreasing along $Y$, so the matched occurrences (thick) form the common subsequence $aaccbb$.}
\label{fig:align}
\end{figure}

\paragraph{Step 3a: a long clock.} Suppose that $\tend\ge|P|$. We place $P$ on the time axis, one symbol per time unit, shifted by some integer $\delta$. A packet of $\sigma$ then occupies a window of $h_\sigma$ time units, and we match it with the occurrences of $\sigma$ in $Y|_A$ whose timestamps lie in the same window, as many as possible, that is, $\min\{h_\sigma,c_\sigma(t)\}$ of them if the window ends at time $t$. Different packets occupy disjoint windows, and timestamps are nondecreasing along $Y$, so the matched occurrences form a common subsequence (\cref{fig:align}). Now average over all shifts $\delta$. Every time $t<\tend$ has about $q$ full symbols, and every active symbol has $\Omega(f/h_\sigma)$ packets, so the average shift matches $\Omega(qf)$ symbols (\cref{lem:long}). With $q=128g$, this is at least $2gf$. The best shift can be found with one fast Fourier transform per symbol.

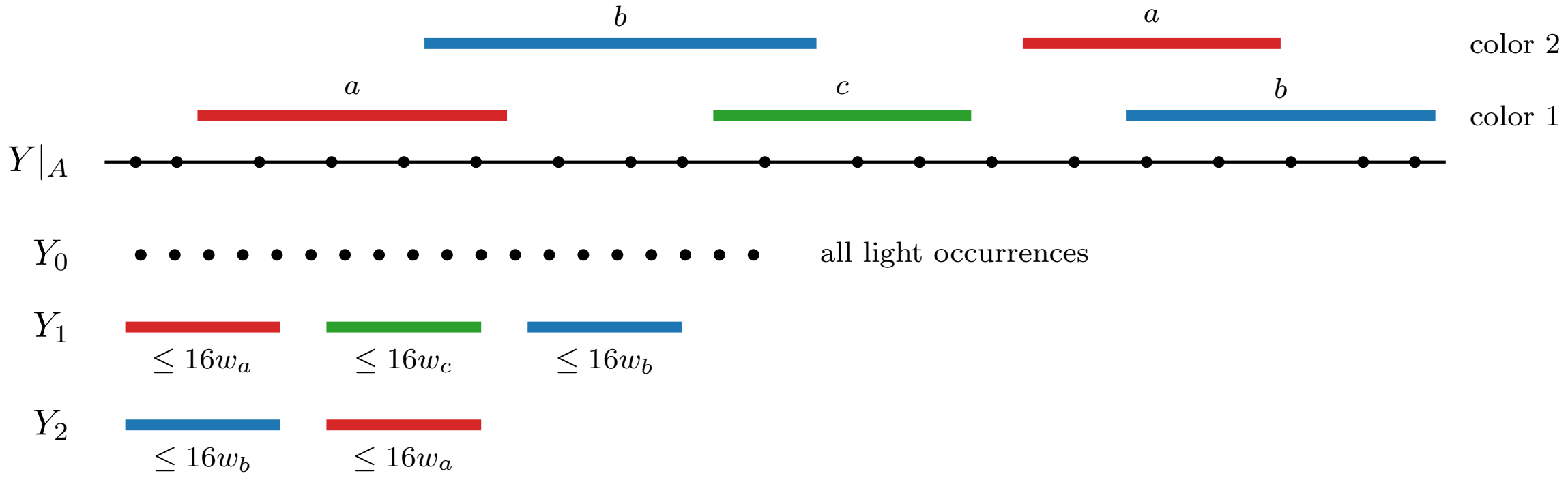
\begin{figure}[t]
\centering
\begin{tikzpicture}[font=\small]
\def\L{13.0}
% the string Y|_A
\node[anchor=east] at (-0.2,0) {$Y|_A$};
\draw[thick] (0,0) -- (\L,0);
% light occurrences as small dots
\foreach \x in {0.3,0.7,1.5,2.2,2.9,3.6,4.4,5.1,5.6,6.4,7.3,7.9,8.6,9.4,10.1,10.8,11.5,12.2,12.7}
  {\fill (\x,0) circle (1.6pt);}
% heavy intervals: color 1 (lower row), color 2 (upper row)
\foreach \a/\b/\c/\l in {0.9/3.9/cola/a,5.9/8.4/colc/c,9.9/12.9/colb/b}
  {\draw[line width=3pt,\c] (\a,0.45) -- (\b,0.45); \node[font=\scriptsize] at ({(\a+\b)/2},0.72) {$\l$};}
\foreach \a/\b/\c/\l in {3.1/6.9/colb/b,8.9/11.4/cola/a}
  {\draw[line width=3pt,\c] (\a,1.15) -- (\b,1.15); \node[font=\scriptsize] at ({(\a+\b)/2},1.42) {$\l$};}
\node[anchor=west,font=\scriptsize] at (\L+0.1,0.45) {color $1$};
\node[anchor=west,font=\scriptsize] at (\L+0.1,1.15) {color $2$};
% compressed strings
\node[anchor=east] at (-0.2,-0.9) {$Y_0$};
\foreach \j in {0,...,18} {\fill ({0.35+0.33*\j},-0.9) circle (1.6pt);}
\node[anchor=west,font=\scriptsize] at (6.8,-0.9) {all light occurrences};
\node[anchor=east] at (-0.2,-1.6) {$Y_1$};
\foreach \a/\c/\l in {0.2/cola/a,2.15/colc/c,4.1/colb/b}
  {\draw[line width=3pt,\c] (\a,-1.6) -- ({\a+1.5},-1.6); \node[font=\scriptsize,below] at ({\a+0.75},-1.68) {$\le16w_\l$};}
\node[anchor=east] at (-0.2,-2.55) {$Y_2$};
\foreach \a/\c/\l in {0.2/colb/b,2.15/cola/a}
  {\draw[line width=3pt,\c] (\a,-2.55) -- ({\a+1.5},-2.55); \node[font=\scriptsize,below] at ({\a+0.75},-2.63) {$\le16w_\l$};}
\end{tikzpicture}
\caption{Compression in the short-clock case, schematically. Every bin with more than $h_\sigma$ occurrences of $\sigma$ gives a heavy interval of $\sigma$ (bars above $Y|_A$, labeled by their symbols), which spans the heavy occurrences of the bin. At every position, at most $q+1$ heavy intervals overlap, so they can be colored with $q+1$ colors such that intervals of the same color are disjoint; two colors are shown, which can occur when $q\ge3$. The string $Y_0$ consists of all light occurrences (dots), and $Y_\kappa$ concatenates, over the intervals of color $\kappa$, up to the first $16w_\sigma$ occurrences of the symbol $\sigma$ of the interval.}
\label{fig:compress}
\end{figure}

\paragraph{Step 3b: a short clock.} Suppose that $\tend<|P|$. Then $Y|_A$ has few moments at which $q$ symbols are full, and the algorithm compresses it. For every symbol $\sigma$, the time axis is cut into \emph{bins} of $h_\sigma$ time units. In each bin, the first $h_\sigma$ occurrences of $\sigma$ are \emph{light}, and all later ones are \emph{heavy}. There are few light occurrences: each of them contributes to $\varphi$ for $h_\sigma$ time units, and $\varphi\le q+1$ always, so there are $O(q(\tend+\hmax))$ light occurrences, which is $O(gsf)$. Heavy occurrences may be many, but they arrive while their symbol is full. For every bin that has heavy occurrences, the \emph{heavy interval} is the interval of $Y$ from the first to the last heavy occurrence of the bin. Since every symbol is full throughout its heavy intervals, at most $q+1$ heavy intervals overlap at any position (\cref{lem:compress}). Hence they can be colored with $q+1$ colors such that intervals of the same color are disjoint. The algorithm builds $q+2$ short strings (\cref{fig:compress}):
\begin{itemize}
\item $Y_0$ consists of all light occurrences, and
\item for every color $\kappa\in[q+1]$, $Y_\kappa$ concatenates, over the heavy intervals of color $\kappa$ from left to right, up to the first $16w_\sigma$ occurrences of the symbol $\sigma$ of the interval.
\end{itemize}
These strings are subsequences of $Y|_A$, and their total length is $O(b)$ times the number of light occurrences, where $b=\Theta(\ell^2)$ is a parameter that relates the two scales of a symbol: $w_\sigma\le2bh_\sigma$. Hence they all have length at most $\mathrm{poly}(\ell)\cdot sf$, and so does $X|_A$. The algorithm runs $\Dense(X|_A,Y_\kappa)$ for every $\kappa$. In \cref{sec:overview-compression}, we explain why one of the compressed strings shares a common subsequence of length $sf/\mathrm{poly}(\ell)$ with $X|_A$. The density of this pair is then $1/\mathrm{poly}(\ell)$, and $\Dense$ returns $sf/\mathrm{poly}(\ell)\ge2gf$, since $s=2^\ell$. Thus both branches reach the common target $2gf$: the long clock directly, and the short clock through a dense pair.

\subsection{What We Need from the Witness}\label{sec:overview-needs}

The algorithm succeeds if the witness has two properties, for a suitable set $S$ of $s$ symbols and suitable packet sizes and scales.
\begin{enumerate}[label=(P\arabic*)]
\item\label{prop:packing} \emph{Packing.} The witness contains packets of the symbols of $S$ with pairwise disjoint spans and total size $\Omega(sf)$. Since the witness is a subsequence of $X$, so are these packets, so the scheduling of Step~1 finds a packing of total size $\Omega(sf)$. Since no symbol can contribute more than $2gf$, every active symbol then has total packet size $\Omega(f)$, and the long-clock case succeeds.
\item\label{prop:survival} \emph{Survival.} For \emph{every} set $A$ of $a$ symbols of $S$, compressing $Y|_A$ keeps a large part of the witness: the sum, over the $q+2$ compressed strings, of their \textsf{LCS} with $X|_A$ is at least $sf/\mathrm{poly}(\ell)$. Then the short-clock case succeeds.
\end{enumerate}
Property~\ref{prop:survival} must hold for every set $A$, since the active symbols are chosen by the algorithm, based on $X$, and we have no control over which symbols win the scheduling. Both properties are about how the occurrences of a symbol are distributed in the witness relative to other symbols. We now explain how we measure this, and why the two properties hold.

\subsection{Reference Symbols and Natural Scales}\label{sec:overview-reference}

We choose $2m$ symbols of the witness as \emph{references}: $m$ on each side of the candidate symbols, in a fixed order of the alphabet. The algorithm never looks at the references; they only serve as a ruler in the analysis. We put mass $1/(2m)$ on every occurrence of a reference symbol in the witness. This \emph{reference measure} $\mu$ has total mass $f$, since every reference symbol occurs $f$ times.

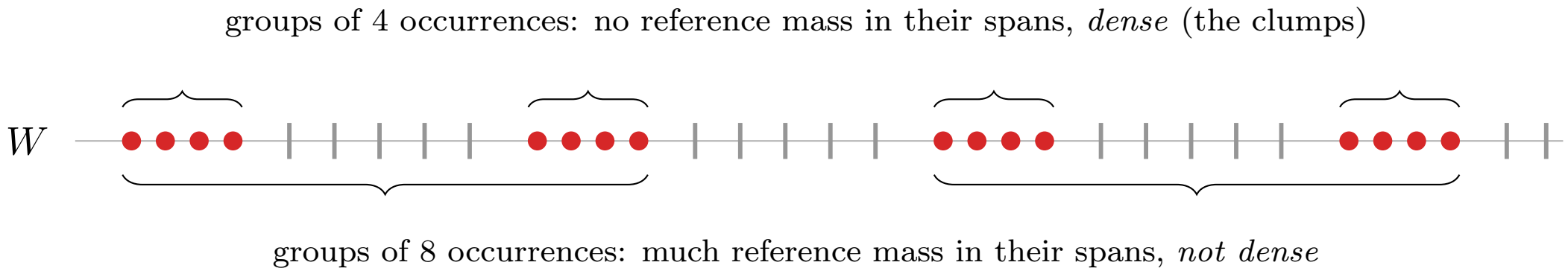
\begin{figure}[t]
\centering
\begin{tikzpicture}[font=\small]
\draw[gray!60] (-0.2,0) -- (13.0,0);
\node[anchor=east] at (-0.3,0) {$W$};
\foreach \x in {0.3,0.6,0.9,1.2, 3.9,4.2,4.5,4.8, 7.5,7.8,8.1,8.4, 11.1,11.4,11.7,12.0}
  {\fill[cola] (\x,0) circle (2.4pt);}
\foreach \x in {1.7,2.1,2.5,2.9,3.3, 5.3,5.7,6.1,6.5,6.9, 8.9,9.3,9.7,10.1,10.5, 12.5,12.85}
  {\draw[colref,line width=1.1pt] (\x,-0.16) -- (\x,0.16);}
% groups of 4: dense (clumps)
\foreach \a/\b in {0.3/1.2,3.9/4.8,7.5/8.4,11.1/12.0}
  {\draw[decorate,decoration={brace,amplitude=4pt}] (\a-0.08,0.3) -- (\b+0.08,0.3);}
\node[font=\scriptsize,align=center] at (6.2,1.05) {groups of $4$ occurrences: no reference mass in their spans, \emph{dense} (the clumps)};
% groups of 8: not dense
\foreach \a/\b in {0.3/4.8,7.5/12.0}
  {\draw[decorate,decoration={brace,amplitude=5pt,mirror}] (\a-0.08,-0.3) -- (\b+0.08,-0.3);}
\node[font=\scriptsize,align=center] at (6.2,-1.0) {groups of $8$ occurrences: much reference mass in their spans, \emph{not dense}};
\end{tikzpicture}
\caption{The occurrences of a symbol $\sigma$ in the witness (dots) and the occurrences of reference symbols (gray ticks), schematically. Groups of $4$ consecutive occurrences of $\sigma$ (top braces) have no reference mass in their spans, so they are dense: they are the clumps of $\sigma$. Groups of $8$ consecutive occurrences (bottom braces) span a lot of reference mass, so they are not dense. Hence the natural scale of $\sigma$ is $w_\sigma=4$. In the analysis of compression, $\sigma$ \emph{claims} the reference mass in the spans of its non-dense groups of size $2w_\sigma$.}
\label{fig:reference}
\end{figure}

For a candidate symbol $\sigma$ and a power of two $w$, cut the $f$ occurrences of $\sigma$ in the witness into \emph{groups} of $w$ consecutive occurrences. A group is \emph{dense} if the reference mass in its span is at most $\theta w$, where $\theta=1/(s\ell^{20})$ is tiny. In words, $\sigma$ is much denser than the references inside a dense group. The \emph{natural scale} $w_\sigma$ is the largest $w$ for which at least half of the occurrences of $\sigma$ lie in dense groups, and the dense groups at the natural scale are the \emph{clumps} of $\sigma$ (\cref{fig:reference}). Thus, at its natural scale, $\sigma$ is clumped. If $w_\sigma\le f/8$, then fewer than $2w_\sigma$ occurrences are left over at twice the natural scale and fewer than $f/2$ of them belong to dense groups, so at least a quarter of the occurrences lie in groups of size $2w_\sigma$ that span a lot of reference mass. If $w_\sigma>f/8$, the compression cap $16w_\sigma$ exceeds $f$, and this case is easy. Note that the natural scale depends only on the witness and on the references, and not on the strings $X$ and $Y$ beyond the witness. The algorithm uses packets of size $h_\sigma\approx w_\sigma/(2b)$, a small fraction of a clump, and caps of $16w_\sigma$ in compression.

\subsection{Why Compression Keeps the Witness}\label{sec:overview-compression}

We now explain Property~\ref{prop:survival}. Consider a symbol $\sigma$ with natural scale $w_\sigma\le f/8$. At least a quarter of its occurrences lie in non-dense groups of size $2w_\sigma$, and the span of every such group carries more than $2\theta w_\sigma$ units of reference mass. (If $w_\sigma>f/8$, the cap of $16w_\sigma$ exceeds $f$, so compression keeps every occurrence of $\sigma$, and we can let $\sigma$ claim the constant $\theta/4$ everywhere.) We let $\sigma$ \emph{claim} $2\theta w_\sigma$ units of reference mass in the span of every such group, spread over the reference positions with density at most one. This gives a function $v_\sigma\le1$ on the reference positions with total claimed mass $\sum_x v_\sigma(x)\mu(x)\ge\theta f/4$ (\cref{lem:density}).

Now consider the heavy intervals of $\sigma$ in $Y$, and the reference positions of the witness that they cover, through the embedding of the witness into $Y$. We show that the mass that $\sigma$ claims \emph{outside} its own heavy intervals is at most $\theta\kept_\sigma$, where the \emph{capped count} $\kept_\sigma$ counts how many witness occurrences of $\sigma$ compression keeps: all those outside the heavy intervals of $\sigma$, and up to $16w_\sigma$ of those inside each heavy interval. These counts can be realized, in order, across the compressed strings (\cref{lem:compress}(v)), although not necessarily by the original occurrences (\cref{lem:capped}). The reason is that a heavy interval that swallows many occurrences of $\sigma$ swallows whole groups of $2w_\sigma$ occurrences, together with their claims. At most two groups stick out of each interval, one at each end, and the cap of $16w_\sigma$ occurrences pays for them.

So if compression destroyed most of the witness, then most claims would lie inside the claimers' own heavy intervals. But at most $q+1$ heavy intervals overlap at any position, so most claimed mass would be claimed by at most $q+1$ symbols at a time. We show that this is impossible. Let every symbol $\sigma\in A$ claim every reference position $x$ independently with probability $v_\sigma(x)$, and define the \emph{excess} of $A$ as the expected number of claims beyond the first $q+1$ at a position, weighted by the reference mass of the position,
\[
\ex(A)=\sum_x\mu(x)\cdot\E\big[(N_A(x)-q-1)^+\big],
\]
where $N_A(x)$ is the number of symbols of $A$ that claim $x$.
Bounded overlap gives $\ex(A)\le\theta\sum_{\sigma\in A}\kept_\sigma$ (\cref{lem:depth}). Conversely, the excess is large. Suppose first that we draw $a$ symbols independently, with replacement, from a large pool, with fresh claims for every draw. Then the number of claims at $x$ is a binomial random variable whose mean is $a$ times the average claim at $x$, and since $t\mapsto\E[(\Bin(a,t)-q-1)^+]$ is convex, the expected excess is smallest when all claims are spread uniformly, with density $\theta/4$. (A uniformly random set of $a$ distinct symbols does not give a binomial count, but in a large pool, repeated draws are rare, and we bound their contribution before extracting a set of distinct symbols.) Even then, every reference position is claimed by $q+2$ symbols with probability about $\binom a{q+2}(\theta/4)^{q+2}$. This gives $\ex(A)\ge\eta f$ in expectation, for $\eta=\ell^{-O(g)}$, so some set $A$ has excess at least $\eta f$. A second application of Ramsey's theorem upgrades this to \emph{every} $a$-subset of a suitable set of $2s$ symbols (\cref{lem:excess}). Combining the two bounds,
\begin{align*}
\sum_{\sigma\in A}\kept_\sigma&\ge\frac{\ex(A)}{\theta} &&\text{(bounded overlap)}\\
&\ge\frac{\eta f}{\theta} &&\text{(large excess, for every $a$-subset)}\\
&=\eta\,\ell^{20}sf=\frac{sf}{\ell^{O(g)}} &&\text{(since $\theta=1/(s\ell^{20})$ and $\eta=\ell^{-O(g)}$)}.
\end{align*}
The surviving occurrences of the witness form common subsequences of $X|_A$ with the $q+2$ compressed strings, so one of these strings shares $sf/\ell^{O(g)}$ symbols with $X|_A$, as promised.

\subsection{Why the Witness Packs}\label{sec:overview-packing}

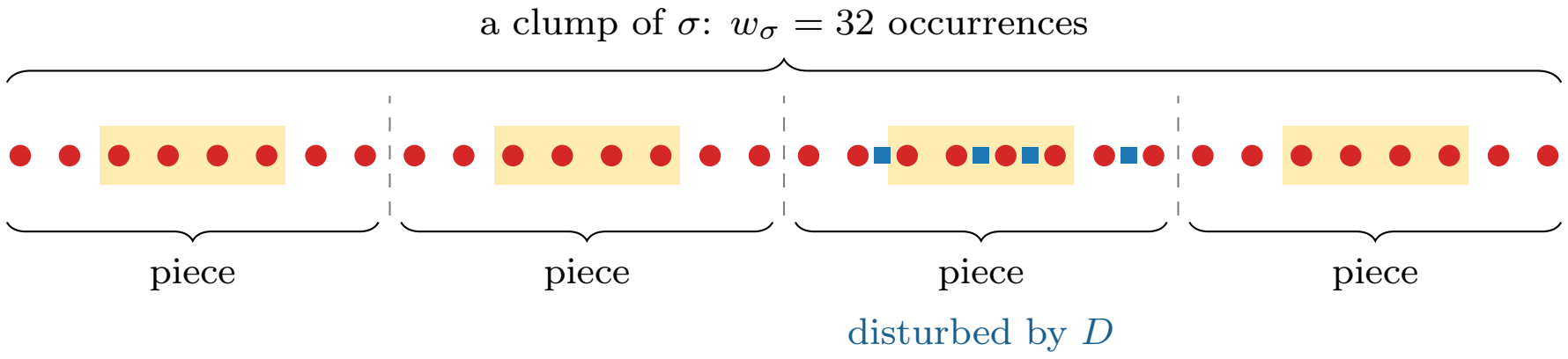
\begin{figure}[t]
\centering
\begin{tikzpicture}[font=\small]
\def\dx{0.37}
\foreach \p in {0,1,2,3}
  {\fill[colhl] ({\dx*(8*\p+2)-0.14},-0.22) rectangle ({\dx*(8*\p+5)+0.14},0.22);}
\foreach \i in {0,...,31} {\fill[cola] ({\dx*\i},0) circle (2.3pt);}
\foreach \p in {1,2,3} {\draw[gray,dashed] ({\dx*(8*\p)-\dx/2},-0.45) -- ({\dx*(8*\p)-\dx/2},0.45);}
\foreach \x in {17.5,19.5,20.5,22.5} {\fill[colb] ({\dx*\x-0.06},-0.06) rectangle ({\dx*\x+0.06},0.06);}
\foreach \p in {0,1,2,3}
  {\draw[decorate,decoration={brace,amplitude=4pt,mirror}] ({\dx*(8*\p)-0.1},-0.5) -- ({\dx*(8*\p+7)+0.1},-0.5) node[midway,below=4pt,font=\scriptsize] {piece};}
\draw[decorate,decoration={brace,amplitude=5pt}] (-0.1,0.55) -- ({\dx*31+0.1},0.55) node[midway,above=5pt,font=\scriptsize] {a clump of $\sigma$: $w_\sigma=32$ occurrences};
\node[font=\scriptsize,colb!80!black] at ({\dx*19.5},-1.35) {disturbed by $D$};
\end{tikzpicture}
\caption{A clump of $\sigma$ with $w_\sigma=32$ occurrences (dots), cut into $b=4$ pieces of $u_\sigma=8$ consecutive occurrences. The middle half of every piece is a packet, so $h_\sigma=4$ (shaded). The third piece contains occurrences of symbols of a set $D$ (squares); if there are at least $u_\sigma/16$ of them, the piece is disturbed by $D$.}
\label{fig:pieces}
\end{figure}

We now explain Property~\ref{prop:packing}. The clumps of $\sigma$ contain at least $f/2$ occurrences of $\sigma$ and little reference mass, but they may contain many occurrences of other symbols of $S$. So clumps of different symbols may overlap heavily, and we need a finer structure. We cut every clump of $\sigma$ into $b$ \emph{pieces} of $u_\sigma=w_\sigma/b$ consecutive occurrences, and we keep the middle half of every piece as a packet, so $h_\sigma=u_\sigma/2$ (\cref{fig:pieces}). A piece of $\sigma$ is \emph{disturbed} by a set $D$ of $s$ other symbols if its span contains at least $u_\sigma/16$ occurrences of symbols of $D$. The \emph{test} $(\sigma,D)$ \emph{fails} if the disturbed pieces of $\sigma$ contain at least $f/16$ occurrences of $\sigma$, and it \emph{passes} otherwise.

\paragraph{From passing tests to disjoint packets.} Suppose that for every symbol $\sigma\in S$, the other symbols of $S$ that come before $\sigma$ in the order of the alphabet, padded to $s$ symbols by further candidates, form a set $D^-$ whose test $(\sigma,D^-)$ passes, and the same holds for the symbols after $\sigma$, which form a set $D^+$. Discarding the pieces disturbed by $D^-$ or $D^+$ loses at most $f/8$ of the $f/2$ occurrences in clumps, and every remaining piece of $\sigma$ contains fewer than $u_\sigma/8$ occurrences of other symbols of $S$. A charging argument then resolves the overlaps between packets: when two packets overlap, we delete one of them and charge it to the piece of the other, and every piece receives a charge of less than half its size. This leaves packets with pairwise disjoint spans and total size at least $3sf/32$ (\cref{lem:packing}).

\paragraph{One-sided interference.} It remains to explain why tests pass. Here we need that the test set $D$ lies on one side of $\sigma$, and this is where the order of the alphabet and the references enter. \Cref{lem:interference} shows that, if the witness has enough symbols, we can choose the references and a set of candidates such that every test $(\sigma,D)$ with $D$ entirely before $\sigma$, or entirely after $\sigma$, passes. Its proof has two parts.

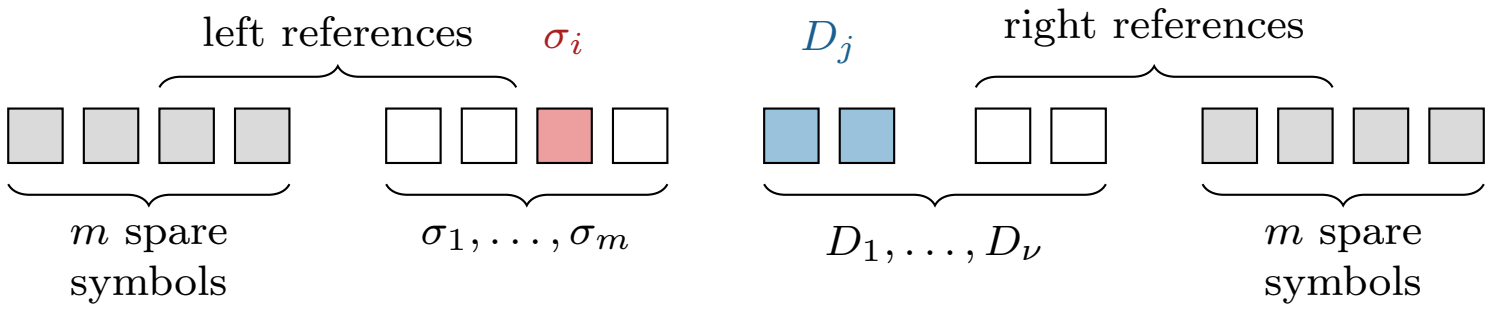
\begin{figure}[t]
\centering
\begin{tikzpicture}[font=\small,
  sq/.style={rectangle,draw,minimum size=3.6mm,inner sep=0pt},
  spare/.style={sq,fill=colref!35}]
\def\dx{0.5}
\foreach \i in {0,...,3} {\node[spare] at ({\dx*\i},0) {};}
\foreach \i in {5,6,8} {\node[sq] at ({\dx*\i},0) {};}
\node[sq,fill=cola!45] at ({\dx*7},0) {};
\foreach \x in {10,11} {\node[sq,fill=colb!45] at ({\dx*\x},0) {};}
\foreach \x in {12.8,13.8} {\node[sq] at ({\dx*\x},0) {};}
\foreach \i in {15.8,16.8,17.8,18.8} {\node[spare] at ({\dx*\i},0) {};}
% labels below
\draw[decorate,decoration={brace,amplitude=4pt,mirror}] ({-0.18},-0.32) -- ({\dx*3+0.18},-0.32) node[midway,below=4pt,font=\scriptsize,align=center] {$m$ spare\\ symbols};
\draw[decorate,decoration={brace,amplitude=4pt,mirror}] ({\dx*5-0.18},-0.32) -- ({\dx*8+0.18},-0.32) node[midway,below=4pt,font=\scriptsize] {$\sigma_1,\ldots,\sigma_m$};
\draw[decorate,decoration={brace,amplitude=4pt,mirror}] ({\dx*10-0.18},-0.32) -- ({\dx*13.8+0.18},-0.32) node[midway,below=4pt,font=\scriptsize] {$D_1,\ldots,D_\nu$};
\draw[decorate,decoration={brace,amplitude=4pt,mirror}] ({\dx*15.8-0.18},-0.32) -- ({\dx*18.8+0.18},-0.32) node[midway,below=4pt,font=\scriptsize,align=center] {$m$ spare\\ symbols};
% labels above for the pair (i,j) = (3,1)
\draw[decorate,decoration={brace,amplitude=4pt}] ({\dx*2-0.18},0.32) -- ({\dx*6+0.18},0.32) node[midway,above=4pt,font=\scriptsize] {left references};
\node[font=\scriptsize,cola!80!black] at ({\dx*7},0.62) {$\sigma_i$};
\node[font=\scriptsize,colb!80!black] at ({\dx*10.5},0.62) {$D_j$};
\draw[decorate,decoration={brace,amplitude=4pt}] ({\dx*12.8-0.18},0.32) -- ({\dx*16.8+0.18},0.32) node[midway,above=4pt,font=\scriptsize] {right references};
\end{tikzpicture}
\caption{The array of failing tests in the proof of \cref{lem:interference}, drawn for $s=2$ and $\nu=2$, so that $m=s\nu=4$, and for the pair $i=3$, $j=1$. The test $(\sigma_i,D_j)$ uses the earlier symbols $\sigma_1,\ldots,\sigma_{i-1}$ and the later test sets $D_{j+1},\ldots,D_\nu$ as references, completed by spare symbols to $m$ references on each side. Hence every clump of $\sigma_i$ for this test contains few occurrences of these \emph{exterior} symbols.}
\label{fig:array}
\end{figure}

\emph{Ramsey reduction.} We color every ordered selection of $2m+s+1$ symbols by whether the test fails for the middle symbols, with the first $m$ symbols and the last $m$ symbols as references. Ramsey's theorem gives a large set of symbols on which all selections have the same color. If this color is ``pass'', we are done. Otherwise, \emph{every} such test fails, and we derive a contradiction. We line up symbols $\sigma_1,\ldots,\sigma_m$, followed by disjoint test sets $D_1,\ldots,D_\nu$ of $s$ symbols each, and for every pair $(i,j)$ we use the earlier symbols $\sigma_{i'}$, $i'<i$, and the later test sets $D_{j'}$, $j'>j$, as references (\cref{fig:array}). Every test $(\sigma_i,D_j)$ fails.

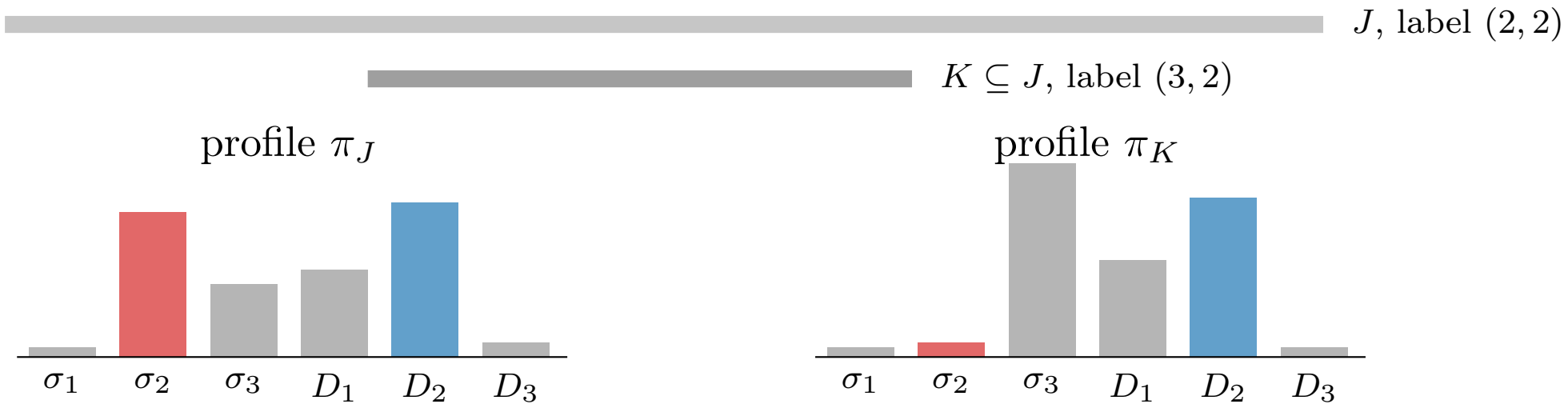
\begin{figure}[t]
\centering
\begin{tikzpicture}[font=\scriptsize]
% nested intervals
\draw[line width=4pt,gray!45] (0.4,2.75) -- (11.3,2.75); \node[anchor=west] at (11.4,2.75) {$J$, label $(2,2)$};
\draw[line width=4pt,gray!75] (3.4,2.3) -- (7.9,2.3); \node[anchor=west] at (8.0,2.3) {$K\subseteq J$, label $(3,2)$};
% bar charts
\def\bw{0.55}
\begin{scope}[shift={(0.6,0)}]
\node[font=\small] at (2.15,1.75) {profile $\pi_J$};
\foreach \k/\v/\c/\n in {0/0.02/colref/\sigma_1,1/0.30/cola/\sigma_2,2/0.15/colref/\sigma_3,3/0.18/colref/D_1,4/0.32/colb/D_2,5/0.03/colref/D_3}
  {\fill[\c!70] ({0.75*\k},0) rectangle ({0.75*\k+\bw},{4*\v}); \node[below] at ({0.75*\k+\bw/2},0) {$\n$};}
\draw (-0.1,0) -- (4.45,0);
\end{scope}
\begin{scope}[shift={(7.2,0)}]
\node[font=\small] at (2.15,1.75) {profile $\pi_K$};
\foreach \k/\v/\c/\n in {0/0.02/colref/\sigma_1,1/0.03/cola/\sigma_2,2/0.40/colref/\sigma_3,3/0.20/colref/D_1,4/0.33/colb/D_2,5/0.02/colref/D_3}
  {\fill[\c!70] ({0.75*\k},0) rectangle ({0.75*\k+\bw},{4*\v}); \node[below] at ({0.75*\k+\bw/2},0) {$\n$};}
\draw (-0.1,0) -- (4.45,0);
\end{scope}
\end{tikzpicture}
\caption{A labeled interval $J$ with label $(2,2)$, a nested interval $K$ with label $(3,2)$, and their profiles, that is, the distributions of the category of a uniformly random position. The category $\sigma_2$ belongs to the label of $J$, so it is frequent in $J$. For the label of $K$, the category $\sigma_2$ is exterior (it comes before $\sigma_3$), so it is rare in $K$. Hence $\pi_K$ and $\pi_J$ differ in a large coordinate, and the divergence $\KL(\pi_K\|\pi_J)$ is large (\cref{lem:far}).}
\label{fig:profile}
\end{figure}

\emph{An entropy argument.} Every failing test $(\sigma_i,D_j)$ produces many disjoint intervals of the witness, which contain many occurrences of $\sigma_i$ and of $D_j$, but few occurrences of the exterior symbols of the pair: the earlier $\sigma$'s and the later $D$'s, which are references for this test and therefore rare in clumps. We round every such interval to a dyadic interval inside it, using the same dyadic grid for all pairs, so that the intervals of all pairs form a laminar family, and we label every interval with its pair. Consider an interval $J$ with label $(i,j)$ and a nested interval $K\subseteq J$ with a different label $(i',j')$. We think of $\sigma_1,\ldots,\sigma_m$ and $D_1,\ldots,D_\nu$ as \emph{categories} of symbols. Either a category of the label of $K$ is exterior for $J$, which is rare since $J$ contains few exterior occurrences, or one of the two categories of $J$, namely $\sigma_i$ or $D_j$, is exterior for $K$. In the second case, the distribution of categories changes significantly from $J$ to $K$: a category that is frequent in $J$ is rare in $K$ (\cref{fig:profile}). The chain rule of entropy shows that these changes, weighted by the lengths of the intervals, add up to at most the length of the witness times the logarithm of the number of symbols. This bounds the total weight of the intervals by $O(\ell^4\,s\nu f)$. On the other hand, the failing tests produce total weight $\Omega(s\nu^2f)$, one $\Omega(f)$ for each of the $s\nu\cdot\nu$ pairs. Choosing $\nu=\ell^{10}$ gives the desired contradiction.

\subsection{Putting Everything Together}\label{sec:overview-together}

\paragraph{The parameters.} All our parameters are determined by the gain $g$ and by an integer $\ell=\Theta(g\log(2g))$. The number of symbols is $s=2^\ell$; the parameters $a$, $m$, and $1/\theta$ are proportional to $s$ up to factors polynomial in $\ell$ and $g$; and $b$, $\nu$, $q$, and $p$ are polynomial in $\ell$ and $g$. For every fixed $g$, the losses of our analysis are polynomial in $\ell$, of degree $O(g)$, and the logarithm of their leading coefficient is $O(g\log(2g))$. \Cref{tab:parameters} in \cref{sec:witness} lists all parameters. The two Ramsey arguments require the witness to have a huge, but finite, number of balanced symbols, which depends only on $g$: a tower of height $2^{O(g\log(2g))}$. This is where we use that the alphabet is large, and this is what determines our approximation factor.

\paragraph{Guessing.} The algorithm knows neither $g$, nor the witness, nor the set $S$, nor the scales. It partitions the alphabet into blocks of $\beta=\Theta(\sqrt{\log n})$ symbols and projects both strings onto every block. Within a block, it tries both choices of the string $X$, all subsets $S$ of the block, all powers of two up to $n$ as scales, and all small values of $b$, $a$, and $q$. These are $2^{O(\beta\log\log n)}=n^{o(1)}$ guesses per block. Some block contains many balanced symbols, as soon as the alphabet is large: there are more than $k/(2g)$ balanced symbols, so some block contains at least $\min\{k,\beta\}/(4g)$ of them, and this tends to infinity with $k$. Every guess yields a value that is the length of a common subsequence (or a lower estimate of it, if it comes from $\Dense$), so wrong guesses do no harm. For the running time, let $m_i$ be the total length of the projections of $X$ and $Y$ onto the $i$-th block, which all together are computed in one pass over the strings. These lengths add up to $|X|+|Y|\le2n$. All steps except $\Dense$ take time $\tilde O(\beta m_i)$ per guess for the $i$-th block, and the $q+2$ calls of $\Dense$ take time $\tilde O(\beta m_i^{39/20})$. Since $\sum_im_i^{39/20}\le(2n)^{39/20}$, the total running time is $n^{39/20+o(1)}$ (\cref{lem:runtime}).

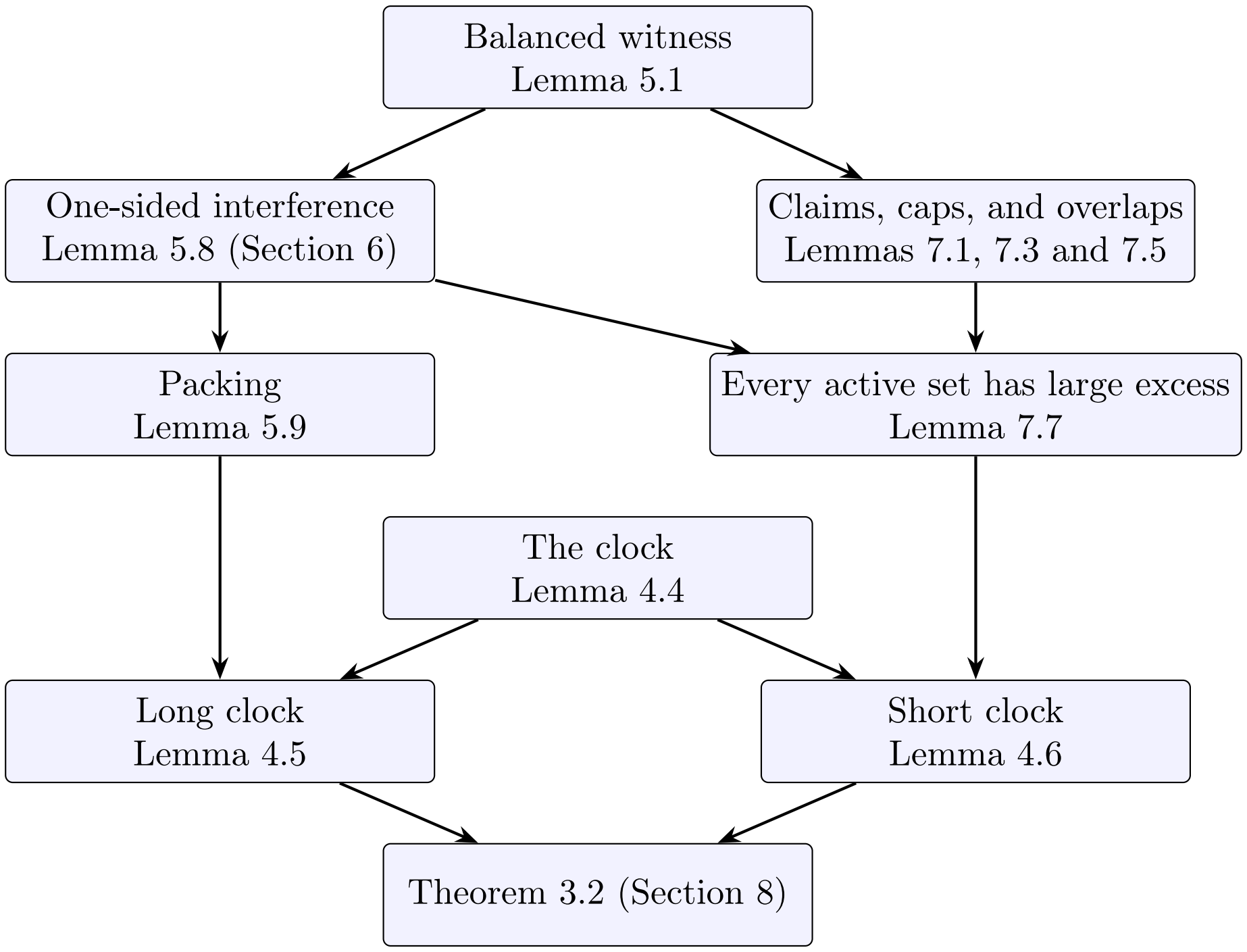
\begin{figure}[t]
\centering
\begin{tikzpicture}[font=\small,
  box/.style={rectangle,rounded corners=2pt,draw,fill=blue!5,align=center,minimum width=4.2cm,minimum height=10mm,inner sep=3pt},
  arr/.style={-{Stealth[length=2.2mm]},thick}]
\node[box] (wit) at (0,0) {Balanced witness\\ \cref{lem:witness}};
\node[box] (int) at (-3.7,-1.7) {One-sided interference\\ \cref{lem:interference} (\cref{sec:interference})};
\node[box] (pack) at (-3.7,-3.4) {Packing\\ \cref{lem:packing}};
\node[box] (comp) at (3.7,-1.7) {Claims, caps, and overlaps\\ \cref{lem:density,lem:capped,lem:depth}};
\node[box] (exc) at (3.7,-3.4) {Every active set has large excess\\ \cref{lem:excess}};
\node[box] (clk) at (0,-5.0) {The clock\\ \cref{lem:clock}};
\node[box] (long) at (-3.7,-6.6) {Long clock\\ \cref{lem:long}};
\node[box] (short) at (3.7,-6.6) {Short clock\\ \cref{lem:compress}};
\node[box] (thm) at (0,-8.2) {\Cref{thm:gain} (\cref{sec:proof})};
\draw[arr] (wit) -- (int);
\draw[arr] (wit) -- (comp);
\draw[arr] (int) -- (pack);
\draw[arr] (int) -- (exc);
\draw[arr] (comp) -- (exc);
\draw[arr] (pack) -- (long);
\draw[arr] (exc) -- (short);
\draw[arr] (clk) -- (long);
\draw[arr] (clk) -- (short);
\draw[arr] (long) -- (thm);
\draw[arr] (short) -- (thm);
\end{tikzpicture}
\caption{The structure of the proof. The left branch shows that the scheduling of Step~1 finds many disjoint packets, which the long-clock case needs. The right branch shows that compression keeps a large part of the witness, which the short-clock case needs.}
\label{fig:roadmap}
\end{figure}

\paragraph{Roadmap.} \Cref{fig:roadmap} shows how the lemmas of the following sections fit together.

%% file: src/algorithm.tex
\section{The Algorithm}\label{sec:algorithm}

In this section, we describe our algorithm $\Solve$ and bound its running time. \Cref{sec:core} describes the core procedure, which works with a single guess of the parameters, and proves the properties of the clock and of compression that the analysis needs. \Cref{sec:full} describes the full algorithm, which tries all guesses within small blocks of the alphabet. That some guess yields a long common subsequence is the subject of \cref{sec:witness,sec:interference,sec:compression,sec:proof}.

We use three standard algorithmic tools.

\begin{fact}[Weighted interval scheduling~\cite{kleinberg2006algorithm}]\label{fact:scheduling}
Given $n_1$ intervals of integers with nonnegative weights, a family of pairwise disjoint intervals of maximum total weight can be computed in time $O(n_1\log n_1)$.
\end{fact}

Indeed, after sorting the intervals by their right endpoints, the best total weight $\mathrm{dp}(j)$ of the first $j$ intervals satisfies $\mathrm{dp}(j)=\max\{\mathrm{dp}(j-1),\ \text{weight}(j)+\mathrm{dp}(j')\}$, where $j'$ is the last interval that ends before interval $j$ starts.

\begin{fact}[Interval partitioning~\cite{kleinberg2006algorithm}]\label{fact:coloring}
If every point lies in at most $d$ intervals of a finite family of intervals, then the family can be colored with $d$ colors such that intervals of the same color are pairwise disjoint. Such a coloring is found in time $O(n_1\log n_1)$, where $n_1$ is the size of the family, by scanning the intervals by left endpoint and giving every interval a color that is not used by an earlier interval that contains its left endpoint.
\end{fact}

\begin{fact}[Fast Fourier transform~\cite{cormen2009introduction}]\label{fact:fft}
Given two arrays $F$ and $M$ of lengths $n_1$ and $n_2$ whose entries are integers between $0$ and $n_1+n_2$, all the values $\sum_{e}F[e]\cdot M[e+\delta]$, for $-n_1<\delta<n_2$, can be computed in time $\tilde O(n_1+n_2)$.
\end{fact}

\subsection{The Core Procedure}\label{sec:core}

The core procedure $\Core$ receives two strings $X$ and $Y$, a set $S$ of symbols, a power of two $w_\sigma$ for every $\sigma\in S$, a power of two $b$, and two positive integers $a\le|S|$ and $q$. It sets
\[
u_\sigma=\max\Big\{1,\frac{w_\sigma}b\Big\}\qquad\text{and}\qquad h_\sigma=\max\Big\{1,\frac{u_\sigma}2\Big\}\qquad\text{for every }\sigma\in S.
\]
Since $w_\sigma$ and $b$ are powers of two, so are $u_\sigma$ and $h_\sigma$. We call $h_\sigma$ the \emph{packet size} and $w_\sigma$ the \emph{scale} of $\sigma$. The procedure consists of the following steps.

\paragraph{Step 1: packets.} A \emph{packet} of $\sigma$ in a string is a set of $h_\sigma$ consecutive occurrences of $\sigma$, that is, the $j$-th, $(j+1)$-th, \ldots, $(j+h_\sigma-1)$-th occurrence of $\sigma$ for some $j$. Its \emph{size} is $h_\sigma$, and its \emph{span} is the interval from its first to its last occurrence; the span may contain other symbols. Using \cref{fact:scheduling}, $\Core$ computes a family $\cl P$ of packets in $X$ of symbols of $S$ with pairwise disjoint spans and maximum total size. There are at most $|X|$ packets to choose from, one for every occurrence at which a packet can start.

\paragraph{Step 2: active symbols.} For $\sigma\in S$, let $\cl P_\sigma\subseteq\cl P$ be the set of packets of $\sigma$, whose total size is $h_\sigma|\cl P_\sigma|$. The set $A$ of \emph{active} symbols consists of the $a$ symbols $\sigma\in S$ with the largest values of $h_\sigma|\cl P_\sigma|$, breaking ties arbitrarily. The \emph{packet string} $P$ is the subsequence of $X$ that consists of the occurrences in the packets of active symbols. Since the spans of the packets are disjoint, $P$ is the concatenation of these packets from left to right, and every packet is a run $\sigma^{h_\sigma}$ in $P$. We index the positions of $P$ by $0,1,\ldots,|P|-1$.

\paragraph{Step 3: the clock.} Let $Z=Y|_A$. If $P$ or $Z$ is empty, the procedure returns $0$. Otherwise, the clock assigns a \emph{timestamp} $\tau(z)\in\{0,1,2,\ldots\}$ to every position $z$ of $Z$ as follows.
\begin{quote}
Set $t=0$. For $z=1,2,\ldots,|Z|$: set $\tau(z)=t$, and then, while $\varphi_z(t)\ge q$, increase $t$ by one.\\
Finally, set $\tend=t$.
\end{quote}
Here, for a time $t$ and a position $z$, the \emph{count} $c_{\sigma,z}(t)$ is the number of positions $z'\le z$ with $Z[z']=\sigma$ and $\tau(z')\in[t-h_\sigma+1,t]$, and the \emph{potential} is
\[
\varphi_z(t)=\sum_{\sigma\in A}\min\Big\{1,\frac{c_{\sigma,z}(t)}{h_\sigma}\Big\}.
\]
In words, $c_{\sigma,z}(t)$ counts the occurrences of $\sigma$ among the first $z$ symbols whose timestamps lie in the window of the last $h_\sigma$ time units before $t$, and $\varphi_z(t)$ counts the symbols that are full, fractionally. After the procedure, we write $c_\sigma(t)=c_{\sigma,|Z|}(t)$ and $\varphi(t)=\varphi_{|Z|}(t)$ for the final counts and potentials. We write $\hmax=\max_\sigma h_\sigma$. The procedure maintains, for every active symbol, the queue of timestamps in its current window, and the potential multiplied by $\hmax$, which is an integer since every $h_\sigma$ is a power of two that divides $\hmax$; hence all comparisons of the potential with $q$ are exact.

\begin{lemma}[The clock]\label{lem:clock}
The timestamps satisfy the following properties.
\begin{enumerate}[label=(\roman*)]
\item They are nondecreasing along $Z$, and they lie in $[0,\tend]$.
\item Right after reading a symbol, the potential at the current time is less than $q+1$: $\varphi_z(\tau(z))<q+1$ for every position $z$.
\item $\varphi(t)<q+1$ for every time $t\ge0$, and $\varphi(t)\ge q$ for every time $0\le t<\tend$.
\item $q\cdot\tend\le|Z|$.
\end{enumerate}
\end{lemma}
\begin{proof}
Part~(i) holds since $t$ never decreases.

For part~(ii), let $t=\tau(z)$ be the current time when position $z$ is read. Just before reading $z$, the potential at time $t$ is less than $q$: either $z=1$ and all counts are zero, or the loop that followed position $z-1$ stopped at time $t$ because $\varphi_{z-1}(t)<q$. Reading a symbol $\sigma$ increases $c_{\sigma}(t)$ by one, so it increases $\varphi(t)$ by at most $1/h_\sigma\le1$. Hence $\varphi_z(t)<q+1$.

For part~(iii), we first observe that while the clock ticks after position $z$, the potential at the current time does not increase. Indeed, all symbols read so far have timestamps at most $\tau(z)$, so for every time $t>\tau(z)$, the window $[t-h_\sigma+1,t]$ contains no timestamp $t$, and its timestamps lie in the window $[t-h_\sigma,t-1]$. Hence $c_{\sigma,z}(t)\le c_{\sigma,z}(t-1)$ for every $\sigma$, and $\varphi_z(t)\le\varphi_z(t-1)$. By part~(ii), the potential is therefore less than $q+1$ at every time at which the clock stands after reading a symbol. Now fix a time $t<\tend$. The clock left time $t$ by a tick after reading some position $z$, so $\varphi_z(t)\ge q$ and $\varphi_z(t)<q+1$. All positions read later receive timestamps larger than $t$, which lie in no window that ends at time $t$, so $\varphi(t)=\varphi_z(t)\in[q,q+1)$. Finally, the loop after the last position stopped at time $\tend$, so $\varphi(\tend)<q$, and for $t>\tend$, the window $[t-h_\sigma+1,t]$ contains only timestamps in $[t-h_\sigma+1,\tend]$, which lie in the window of $\tend$. Hence $\varphi(t)\le\varphi(\tend)<q$ for all $t\ge\tend$.

For part~(iv), every position $z$ with $Z[z]=\sigma$ lies in the windows of exactly $h_\sigma$ times, namely $\tau(z),\ldots,\tau(z)+h_\sigma-1$. Therefore
\begin{align*}
q\cdot\tend&\le\sum_{t=0}^{\tend-1}\varphi(t) &&\text{(by part~(iii))}\\
&\le\sum_{t\ge0}\sum_{\sigma\in A}\frac{c_\sigma(t)}{h_\sigma} &&\text{(since $\min\{1,x\}\le x$)}\\
&=\sum_{\sigma\in A}\frac{1}{h_\sigma}\cdot\#_\sigma(Z)\cdot h_\sigma=|Z| &&\text{(every occurrence of $\sigma$ is counted at $h_\sigma$ times)},
\end{align*}
which proves part~(iv).
\end{proof}

\paragraph{Step 4a: a long clock.} If $\tend\ge|P|$, the procedure aligns $P$ with the timestamps. For every active symbol $\sigma$, let $F_\sigma[e]=1$ if a packet of $\sigma$ ends at position $e$ of $P$, and $F_\sigma[e]=0$ otherwise, and let $M_\sigma[t]=\min\{h_\sigma,c_\sigma(t)\}$ for $0\le t<\tend$. For every \emph{shift} $\delta$ with $-|P|<\delta<\tend$, the \emph{score} of $\delta$ is
\[
\mathrm{score}(\delta)=\sum_{\sigma\in A}\sum_{e=0}^{|P|-1}F_\sigma[e]\cdot M_\sigma[e+\delta],
\]
where $M_\sigma[t]=0$ for $t\notin[0,\tend)$. If an active symbol $\sigma$ has no packet in $P$, then $F_\sigma$ vanishes, so $\sigma$ contributes nothing to any score, and $\Core$ skips it. For every other active symbol $\sigma$, the entries of $F_\sigma$ are $0$ or $1$, and the entries of $M_\sigma$ are integers between $0$ and $h_\sigma\le|P|$, since $P$ contains a packet of $\sigma$. Using \cref{fact:fft} once for every such symbol, with arrays of lengths $|P|$ and $\tend$, $\Core$ computes all scores, picks a shift of maximum score, and returns this maximum score; the corresponding common subsequence can be constructed as in the following lemma.

\begin{lemma}[A long clock]\label{lem:long}
For every shift $\delta$, there is a common subsequence of $P$ and $Z$ of length $\mathrm{score}(\delta)$, and it can be constructed in linear time. Moreover, if $\tend\ge|P|\ge1$, and if $h_\sigma|\cl P_\sigma|\ge y$ for every $\sigma\in A$ and some number $y$, then some shift has score at least $qy/2$.
\end{lemma}
\begin{proof}
Fix a shift $\delta$, and let $\Pi_1,\Pi_2,\ldots$ be the packets of $P$ from left to right. Let $\sigma_r$ be the symbol of $\Pi_r$, and let $e_r$ be its last position in $P$. The packet $\Pi_r$ occupies the positions $[e_r-h_{\sigma_r}+1,e_r]$ of $P$, and we assign it the time window $T_r=[e_r+\delta-h_{\sigma_r}+1,e_r+\delta]$. Since the packets occupy disjoint, consecutive ranges of positions, the windows $T_1,T_2,\ldots$ are pairwise disjoint, and every time in $T_r$ is smaller than every time in $T_{r+1}$. If $0\le e_r+\delta<\tend$, we match the first $M_{\sigma_r}[e_r+\delta]=\min\{h_{\sigma_r},c_{\sigma_r}(e_r+\delta)\}$ symbols of $\Pi_r$ with the first as many occurrences of $\sigma_r$ in $Z$ whose timestamps lie in $T_r$; there are $c_{\sigma_r}(e_r+\delta)$ such occurrences by definition. Since timestamps are nondecreasing along $Z$, all occurrences that are matched with $\Pi_r$ precede all occurrences that are matched with $\Pi_{r+1}$. Hence the matched pairs form a common subsequence of $P$ and $Z$, of length $\mathrm{score}(\delta)$.

For the second part, we sum the scores over all $\tend+|P|-1$ shifts. For a fixed position $e\in[0,|P|-1]$, as $\delta$ ranges over $(-|P|,\tend)$, the time $e+\delta$ ranges over an interval that contains $[0,\tend-1]$, and $M_\sigma$ vanishes outside this interval. Therefore
\begin{align*}
\sum_{\delta}\mathrm{score}(\delta)&=\sum_{\sigma\in A}\sum_{e}F_\sigma[e]\sum_{t=0}^{\tend-1}M_\sigma[t]\\
&=\sum_{t=0}^{\tend-1}\sum_{\sigma\in A}|\cl P_\sigma|\cdot\min\{h_\sigma,c_\sigma(t)\} &&\text{($\textstyle\sum_eF_\sigma[e]$ is the number of packets of $\sigma$)}\\
&=\sum_{t=0}^{\tend-1}\sum_{\sigma\in A}h_\sigma|\cl P_\sigma|\cdot\min\Big\{1,\frac{c_\sigma(t)}{h_\sigma}\Big\}\\
&\ge y\sum_{t=0}^{\tend-1}\varphi(t) &&\text{(since $h_\sigma|\cl P_\sigma|\ge y$ for every $\sigma\in A$)}\\
&\ge y\cdot q\cdot\tend &&\text{(by \cref{lem:clock}(iii))}.
\end{align*}
Since $1\le|P|\le\tend$, there are $\tend+|P|-1<2\tend$ shifts, so the best shift has score at least $qy\tend/(2\tend)=qy/2$.
\end{proof}

\paragraph{Step 4b: a short clock.} If $\tend<|P|$, the procedure compresses $Z$. For an active symbol $\sigma$ and an integer $j\ge0$, the \emph{$j$-th bin} of $\sigma$ is the set of times $[jh_\sigma,(j+1)h_\sigma-1]$. Among the occurrences of $\sigma$ in $Z$ whose timestamps lie in a bin, the first $h_\sigma$ in the order of $Z$ are \emph{light}, and the others are \emph{heavy}. For every bin of $\sigma$ that contains a heavy occurrence, the \emph{heavy interval} of the bin is the interval of $Z$ from the first to the last heavy occurrence of $\sigma$ in the bin. Let $\cl I_\sigma$ be the family of heavy intervals of $\sigma$, and $\cl I=\bigcup_{\sigma\in A}\cl I_\sigma$; we say that $\sigma$ is the \emph{symbol} of the intervals in $\cl I_\sigma$. The procedure colors $\cl I$ with $q+1$ colors, using \cref{fact:coloring}, such that intervals of the same color are pairwise disjoint; this is possible by \cref{lem:compress}(ii) below. It then builds the $q+2$ \emph{compressed strings}
\begin{itemize}
\item $Y_0$, the subsequence of $Z$ of all light occurrences, and
\item $Y_\kappa$ for every color $\kappa\in[q+1]$, the concatenation, over the intervals $I$ of color $\kappa$ from left to right, of the first $\min\{16w_\sigma,\#_\sigma(I)\}$ occurrences of the symbol $\sigma$ of $I$ in $I$.
\end{itemize}
Finally, it runs $\Dense(X|_A,Y_\kappa)$ for every $\kappa\in\{0,\ldots,q+1\}$ such that $Y_\kappa$ is nonempty, each time $O(\log n)$ times independently, taking the median, and returns the largest of these values. (The string $X|_A$ is nonempty, since it contains $P$, and so is $Y_0$, since the first occurrence of a symbol in a bin is light.)

\begin{lemma}[A short clock]\label{lem:compress}
The heavy intervals and the compressed strings satisfy the following properties.
\begin{enumerate}[label=(\roman*)]
\item There are fewer than $2(q+1)(\tend+\hmax)$ light occurrences, that is, $|Y_0|<2(q+1)(\tend+\hmax)$.
\item The intervals of $\cl I_\sigma$ are pairwise disjoint for every $\sigma$, and every position of $Z$ lies in at most $q+1$ intervals of $\cl I$.
\item $|\cl I_\sigma|\cdot h_\sigma$ is at most the number of light occurrences of $\sigma$, for every $\sigma\in A$.
\item The compressed strings are subsequences of $Z$. If $w_\sigma\le2bh_\sigma$ for every $\sigma\in A$, then $\sum_{\kappa=0}^{q+1}|Y_\kappa|\le(1+32b)|Y_0|$.
\item Let $W'$ be a common subsequence of a string $X'$ and of $Z$, with an embedding $\iota$ into $Z$. For $\sigma\in A$ and $I\in\cl I_\sigma$, let $n_\sigma(I)$ be the number of occurrences of $\sigma$ in $W'$ whose images under $\iota$ lie in $I$. Then
\[
\sum_{\kappa=0}^{q+1}\lcs(X',Y_\kappa)\ \ge\ \sum_{\sigma\in A}\Big(\#_\sigma(W')-\sum_{I\in\cl I_\sigma}n_\sigma(I)+\sum_{I\in\cl I_\sigma}\min\{16w_\sigma,n_\sigma(I)\}\Big).
\]
\end{enumerate}
\end{lemma}
\begin{proof}
\emph{Part (i).} For a time $t$ and a symbol $\sigma$, let $\lambda_\sigma(t)$ be the number of light occurrences of $\sigma$ whose timestamps lie in the window $[t-h_\sigma+1,t]$. The window meets at most two bins of $\sigma$, and every bin has at most $h_\sigma$ light occurrences, so $\lambda_\sigma(t)\le2h_\sigma$. Moreover, every light occurrence of $\sigma$ lies in the windows of exactly $h_\sigma$ times. Hence
\begin{align*}
\sum_{t\ge0}\varphi(t)&\ge\sum_{t\ge0}\sum_{\sigma\in A}\min\Big\{1,\frac{\lambda_\sigma(t)}{h_\sigma}\Big\} &&\text{(since $\lambda_\sigma(t)\le c_\sigma(t)$)}\\
&\ge\sum_{t\ge0}\sum_{\sigma\in A}\frac{\lambda_\sigma(t)}{2h_\sigma} &&\text{(since $\lambda_\sigma(t)\le2h_\sigma$)}\\
&=\sum_{\sigma\in A}\frac{h_\sigma}{2h_\sigma}\cdot\#\{\text{light occurrences of }\sigma\}=\frac{|Y_0|}2.
\end{align*}
On the other hand, all timestamps are at most $\tend$, so $c_\sigma(t)=0$ for all $t\ge\tend+h_\sigma$, and $\varphi(t)=0$ for all $t\ge\tend+\hmax$. By \cref{lem:clock}(iii), $\varphi(t)<q+1$ for all other $t$, so $\sum_{t\ge0}\varphi(t)<(q+1)(\tend+\hmax)$. Combining the two bounds proves part~(i).

\emph{Part (ii).} Since timestamps are nondecreasing along $Z$, the positions whose timestamps lie in a bin of $\sigma$ form an interval of $Z$, and these intervals are disjoint for different bins. The heavy interval of a bin lies in the interval of the bin, so the heavy intervals of $\sigma$ are pairwise disjoint.

Now fix a position $z$ of $Z$, and let $\sigma$ be the symbol of a heavy interval $I\in\cl I_\sigma$ that contains $z$. Let $z_1$ and $z_2$ be the endpoints of $I$, which are heavy occurrences of $\sigma$ in some bin $[jh_\sigma,(j+1)h_\sigma-1]$. Since $z_1\le z\le z_2$, the timestamp $t=\tau(z)$ lies in the same bin. Consider the moment right after position $z$ is read. The $h_\sigma$ light occurrences of $\sigma$ in this bin precede $z_1$, so they have been read, and their timestamps lie in $[jh_\sigma,t]$, which is contained in the window $[t-h_\sigma+1,t]$, since $t\le(j+1)h_\sigma-1$. Hence $c_{\sigma,z}(t)\ge h_\sigma$, that is, $\sigma$ contributes exactly $1$ to $\varphi_z(t)$. By \cref{lem:clock}(ii), $\varphi_z(t)<q+1$, so at most $q$ symbols have a heavy interval that contains $z$. Since the heavy intervals of every symbol are pairwise disjoint, $z$ lies in at most $q\le q+1$ intervals of $\cl I$.

\emph{Part (iii).} Every bin of $\sigma$ that contains a heavy occurrence contains exactly $h_\sigma$ light occurrences of $\sigma$, and different bins contain different occurrences.

\emph{Part (iv).} The string $Y_0$ is a subsequence of $Z$ by definition. For $\kappa\ge1$, the intervals of color $\kappa$ are pairwise disjoint and are processed from left to right, and the occurrences taken from each interval lie in it, so $Y_\kappa$ is a subsequence of $Z$. Moreover,
\begin{align*}
\sum_{\kappa=1}^{q+1}|Y_\kappa|&\le\sum_{\sigma\in A}|\cl I_\sigma|\cdot16w_\sigma &&\text{(every interval contributes at most $16w_\sigma$ symbols)}\\
&\le\sum_{\sigma\in A}|\cl I_\sigma|\cdot32bh_\sigma &&\text{(since $w_\sigma\le2bh_\sigma$)}\\
&\le32b\,|Y_0| &&\text{(by part~(iii))}.
\end{align*}

\emph{Part (v).} Every heavy occurrence of $\sigma$ lies in the heavy interval of its bin. Hence, if the image of an occurrence of $\sigma$ in $W'$ lies outside all intervals of $\cl I_\sigma$, then the image is a light occurrence. Let $W'_0$ be the subsequence of $W'$ that consists of all such occurrences, over all $\sigma\in A$. It is a subsequence of $X'$, and its images, in increasing order, are positions of light occurrences, so it is also a subsequence of $Y_0$. Hence
\[
\lcs(X',Y_0)\ge|W'_0|=\sum_{\sigma\in A}\Big(\#_\sigma(W')-\sum_{I\in\cl I_\sigma}n_\sigma(I)\Big).
\]
Now fix a color $\kappa\ge1$, and let $I_1,I_2,\ldots$ be the intervals of color $\kappa$ from left to right, with symbols $\sigma_1,\sigma_2,\ldots$. Let $c_r=\min\{16w_{\sigma_r},n_{\sigma_r}(I_r)\}$, and let $W'_\kappa$ be the subsequence of $W'$ that consists of, for every $r$, the first $c_r$ occurrences of $\sigma_r$ in $W'$ whose images lie in $I_r$. Since $\iota$ is increasing and the intervals are disjoint and ordered, $W'_\kappa=\sigma_1^{c_1}\sigma_2^{c_2}\cdots$. By construction, $Y_\kappa=\sigma_1^{d_1}\sigma_2^{d_2}\cdots$, where $d_r=\min\{16w_{\sigma_r},\#_{\sigma_r}(I_r)\}\ge c_r$. Hence $W'_\kappa$ is a common subsequence of $X'$ and $Y_\kappa$, and
\[
\lcs(X',Y_\kappa)\ge\sum_rc_r=\sum_{I\text{ of color }\kappa}\min\{16w_{\sigma(I)},n_{\sigma(I)}(I)\},
\]
where $\sigma(I)$ is the symbol of $I$. Summing over all colors and adding the bound for $Y_0$ proves part~(v).
\end{proof}

\paragraph{Running time of the core procedure.} Let $\bar n=|X|+|Y|$. Step~1 takes time $O(\bar n\log \bar n)$ by \cref{fact:scheduling}, and Step~2 takes time $O(\bar n+|S|\log|S|)$. The clock reads $|Z|\le \bar n$ symbols and ticks $\tend\le|Z|/q$ times (\cref{lem:clock}(iv)). A single tick may expire many timestamps at once, but every timestamp enters and leaves its queue at most once. Hence, if every read updates one queue and the potential in time $O(1)$, and every tick checks the fronts of all $a$ queues, Step~3 takes time $O(|Z|+a\cdot\tend)=O(a\bar n)$ in total. The counts $c_\sigma(t)$ for all $\sigma$ and $t<\tend$ can be read off the timestamps in time $O(a\bar n)$. Step~4a takes time $\tilde O(a\bar n)$ by \cref{fact:fft}, since $|P|+\tend\le2\bar n$. In Step~4b, the bins, the light and heavy occurrences, the heavy intervals, their coloring, and the compressed strings are computed in time $O(\bar n\log \bar n)$. The compressed strings and $X|_A$ have length at most $\bar n$, so the $q+2$ calls of $\Dense$, with $O(\log n)$ repetitions each, take time $\tilde O(q\,\bar n^{39/20}\log n)$ by \cref{thm:dense}. In total, $\Core$ runs in time $\tilde O((a+q)\,\bar n^{39/20}\log n)$.

\subsection{The Full Algorithm}\label{sec:full}

We may assume that $n$ is larger than a suitable absolute constant, since otherwise we can compute $\opt$ exactly in constant time. The algorithm $\Solve$ works as follows.
\begin{enumerate}[label=(\arabic*)]
\item If $X$ or $Y$ is empty, output $0$. Otherwise, compute $\opt_1$, and let $\mathrm{best}=\opt_1$.
\item Let $\beta=\max\{2,\lfloor\sqrt{\log(n+2)}\rfloor\}$. Sort the symbols of $\Sigma$ and rename them as $1,\ldots,k$, and partition $\Sigma$ into the $\lceil k/\beta\rceil$ \emph{blocks} $\Gamma_i=\{(i-1)\beta+1,\ldots,i\beta\}\cap[k]$ of at most $\beta$ symbols each. Compute the projections $X|_{\Gamma_i}$ and $Y|_{\Gamma_i}$ for all blocks $\Gamma_i$ in one pass over $X$ and $Y$, by appending every symbol $\sigma$ to the projections of the block $\Gamma_{\lceil\sigma/\beta\rceil}$.
\item For every block $\Gamma_i$, for both ordered pairs $(X',Y')\in\{(X|_{\Gamma_i},Y|_{\Gamma_i}),(Y|_{\Gamma_i},X|_{\Gamma_i})\}$, for every nonempty set $S\subseteq\Gamma_i$, for every assignment of a power of two $w_\sigma\le n$ to every $\sigma\in S$, for every power of two $b\le\beta$, and for all integers $a\in[|S|]$ and $q\in[\beta]$: run $\Core(X',Y',S,(w_\sigma)_{\sigma\in S},b,a,q)$, and replace $\mathrm{best}$ by its output if it is larger.
\item Output $\mathrm{best}$.
\end{enumerate}

\begin{lemma}[Running time and soundness]\label{lem:runtime}
The algorithm $\Solve$ runs in time $n^{39/20+o(1)}$. With high probability, every call of $\Dense$ during its execution returns a value in $[c_0d^4/m^3,d]$, where $d$ is the length of an \textsf{LCS} of its two input strings and $m$ is their maximum length. In particular, with high probability, the output of $\Solve$ lies in $[\opt_1,\opt]$.
\end{lemma}
\begin{proof}
For a block $\Gamma_i$, the number of guesses is at most
\[
2\cdot2^{\beta}\cdot(\log n+1)^{\beta}\cdot\beta^3=2^{O(\beta\log\log n)}=2^{O(\sqrt{\log n}\,\log\log n)}=n^{o(1)}.
\]
Steps~(1) and~(2) take time $O(n\log n)$. Let $m_i=|X|_{\Gamma_i}|+|Y|_{\Gamma_i}|$. Since $a,q\le\beta$ and all strings involved have length at most $2n$, every guess for the block $\Gamma_i$ takes time $m_i^{39/20}\cdot(\log n)^{O(1)}$, by the running time of $\Core$. The blocks partition the alphabet, so $\sum_im_i=|X|+|Y|\le2n$, and therefore $\sum_im_i^{39/20}\le(2n)^{39/20}$. Since the bound on the number of guesses holds for every block, the total running time is $n^{o(1)}\cdot(2n)^{39/20}\cdot(\log n)^{O(1)}=n^{39/20+o(1)}$.

There are at most $\lceil k/\beta\rceil\cdot n^{o(1)}\cdot(\beta+2)\le n^{1+o(1)}$ calls of $\Dense$, each consisting of $O(\log n)$ repetitions whose median lies in the interval of \cref{thm:dense} with probability at least $1-n^{-10}$. By the union bound, all of them do with probability at least $1-n^{-9+o(1)}\ge1-1/n$. In this event, every value that $\Solve$ considers is at most $\opt$: the value $\opt_1$ and the scores of \cref{lem:long} are lengths of common subsequences of $X$ and $Y$ (up to exchanging the two strings), and every call of $\Dense$ returns at most $\lcs(X|_A,Y_\kappa)$, where $X|_A$ and $Y_\kappa$ are subsequences of the two input strings. Since $\mathrm{best}$ starts with $\opt_1$, the output lies in $[\opt_1,\opt]$.
\end{proof}

The analysis in the following sections shows that, if $\opt_1<g\cdot\opt/k$ and the alphabet is large enough, then one of the guesses gives a value of at least $g\cdot\opt/k$.

%% file: src/witness.tex
\section{The Witness and Its Packets}\label{sec:witness}

In this section, we start the analysis. We define the balanced witness (\cref{sec:balanced}) and our parameters (\cref{sec:parameters}). We then define the reference measure, natural scales, clumps, pieces, and tests (\cref{sec:clumps}), and we show that if tests pass on both sides of every symbol, then the witness contains many disjoint packets (\cref{sec:packing}). That tests do pass is \cref{lem:interference}, which we prove in \cref{sec:interference}.

\subsection{The Balanced Witness}\label{sec:balanced}

\begin{lemma}[Balanced witness]\label{lem:witness}
Let $g$ be a positive integer, and suppose that $\opt>0$ and $\opt_1<g\cdot\opt/k$. Let $f=\lceil\opt/(2k)\rceil$, and let $O$ be a longest common subsequence of $X$ and $Y$. Call a symbol \emph{balanced} if it occurs at least $f$ times in $O$. Then
\begin{enumerate}[label=(\roman*)]
\item $g\cdot\opt/k\le2gf$;
\item $\min\{\#_\sigma(X),\#_\sigma(Y)\}<2gf$ for every symbol $\sigma$;
\item more than $k/(2g)$ symbols are balanced; and
\item for every set $\Lambda$ of balanced symbols, there is a common subsequence $W$ of $X$ and $Y$ in which every symbol of $\Lambda$ occurs exactly $f$ times and no other symbol occurs.
\end{enumerate}
\end{lemma}
\begin{proof}
Part~(i) holds since $f\ge\opt/(2k)$. Part~(ii) follows from part~(i), since $\min\{\#_\sigma(X),\#_\sigma(Y)\}\le\opt_1<g\cdot\opt/k$. For part~(iii), every symbol that is not balanced occurs in $O$ at most $f-1<\opt/(2k)$ times, so these symbols together occur fewer than $k\cdot\opt/(2k)=\opt/2$ times in $O$. Therefore
\begin{align*}
\frac{\opt}2&<\sum_{\sigma\text{ balanced}}\#_\sigma(O) &&\text{(the other symbols occur fewer than $\opt/2$ times)}\\
&<\#\{\text{balanced symbols}\}\cdot\frac{g\cdot\opt}{k} &&\text{(since $\#_\sigma(O)\le\min\{\#_\sigma(X),\#_\sigma(Y)\}\le\opt_1<\tfrac{g\cdot\opt}k$)},
\end{align*}
and the number of balanced symbols is larger than $k/(2g)$. For part~(iv), we delete from $O$ all occurrences of symbols outside $\Lambda$, and all but the first $f$ occurrences of every symbol of $\Lambda$. The result is a subsequence of $O$, and hence a common subsequence of $X$ and $Y$.
\end{proof}

\paragraph{Setting for \cref{sec:witness,sec:interference,sec:compression}.} In these sections, $X$ and $Y$ are two strings, $\Lambda$ is a set of symbols, and $W$ is a common subsequence of $X$ and $Y$ in which every symbol of $\Lambda$ occurs exactly $f$ times and no other symbol occurs. We call $W$ the \emph{witness}, and we fix embeddings $\iota_X$ and $\iota_Y$ of $W$ into $X$ and $Y$. We also fix a linear order of $\Lambda$. For two sets $D$ and $D'$ of symbols, we write $D<D'$ if every symbol of $D$ precedes every symbol of $D'$, and for a symbol $\sigma$, we write $D<\sigma$ and $\sigma<D$ for $D<\{\sigma\}$ and $\{\sigma\}<D$. In \cref{sec:proof}, $X$ and $Y$ will be the projections of the input strings onto a block of the alphabet, and $W$ will be given by \cref{lem:witness}(iv).

\subsection{The Parameters}\label{sec:parameters}

Let $g$ be a positive integer and let $\ell$ be a large integer. \Cref{tab:parameters} lists our parameters. Throughout \cref{sec:witness,sec:interference,sec:compression,sec:proof}, we assume that $\ell$ is sufficiently large as a function of $g$. Concretely, we use a finite number of inequalities, each of the form $c(g)\le\ell$ or $\mathrm{poly}_g(\ell)\le2^\ell$, and therefore each true for all large $\ell$; we point them out with the words ``for large $\ell$'' when we use them.

\begin{table}[!htb]
\centering
\renewcommand{\arraystretch}{1.3}
\begin{tabular}{lll}
\toprule
Parameter & Value & Role\\
\midrule
$g$ & a positive integer & the target multiplier of $\opt/k$\\
$\ell$ & a large integer, depending on $g$ & the master parameter\\
$s$ & $2^\ell$ & the number of symbols that we work with\\
$q$ & $128g$ & the threshold of the clock\\
$p$ & $q+2$ & the number of claims that we count as excess\\
$a$ & $\lfloor s/(512g)\rfloor$ & the number of active symbols\\
$b$ & $2^{\lceil2\log\ell\rceil}$, so $\ell^2\le b<2\ell^2$ & the number of pieces of a clump\\
$\nu$ & $\ell^{10}$ & the number of test sets in the array of \cref{sec:interference}\\
$m$ & $s\nu$ & the number of references on each side\\
$\theta$ & $1/(s\ell^{20})$ & the threshold for dense groups\\
$\eps$ & $2m\theta=2\ell^{-10}$ & the exterior fraction of a clump in \cref{sec:interference}\\
$\eta$ & $\frac12\binom ap(\theta/4)^p(1-\theta/4)^{a-p}$ & the excess per unit of reference mass\\
\bottomrule
\end{tabular}
\caption{The parameters of the analysis. Only $q$, $b$, and $a$ are also parameters of the algorithm; the algorithm tries all their values up to $\beta$.}
\label{tab:parameters}
\end{table}

We record a few simple consequences. Since $\ell^2\le b<2\ell^2$ and $\eps=2\ell^{-10}$,
\begin{equation}\label{eq:beps}
128\,b\,\eps<512\,\ell^{-8}\le1\qquad\text{for }\ell\ge3.
\end{equation}
Moreover, $a\theta\le\frac{s}{512g}\cdot\frac1{s\ell^{20}}\le1$, and for large $\ell$, we have $a\ge s/(1024g)$ and $a\ge p$.

\subsection{Reference Measures, Natural Scales, Clumps, and Pieces}\label{sec:clumps}

\begin{definition}[Reference measure]\label{def:measure}
Let $R\subseteq\Lambda$ be a set of $2m$ symbols, which we call \emph{references}. The \emph{reference measure} $\mu=\mu_R$ assigns mass $\mu(x)=1/(2m)$ to every position $x$ of $W$ with $W[x]\in R$, and mass $0$ to all other positions. For a set $I$ of positions of $W$, we write $\mu(I)=\sum_{x\in I}\mu(x)$.
\end{definition}

Every reference symbol occurs $f$ times in $W$, so $\mu$ has total mass $2m\cdot f/(2m)=f$.

\begin{definition}[Groups, natural scales, and clumps]\label{def:clumps}
Let $R$ be a set of references, and let $\sigma\in\Lambda\setminus R$. The occurrences of $\sigma$ in $W$ have \emph{ranks} $1,\ldots,f$ from left to right. For a power of two $w\le f$ and $j\in[\lfloor f/w\rfloor]$, the $j$-th \emph{$w$-group} of $\sigma$ consists of the occurrences of $\sigma$ with ranks $(j-1)w+1,\ldots,jw$. The span of a group is the span of its positions in $W$. A $w$-group with span $I$ is \emph{dense} if $\mu_R(I)\le\theta w$. The \emph{natural scale} $w_\sigma=w_\sigma(R)$ of $\sigma$ is the largest power of two $w\le f$ such that the dense $w$-groups of $\sigma$ contain at least $f/2$ occurrences in total. The dense $w_\sigma$-groups of $\sigma$ are its \emph{clumps}.
\end{definition}

\begin{observation}\label{obs:clumps}
Let $R$ be a set of references and $\sigma\in\Lambda\setminus R$.
\begin{enumerate}[label=(\roman*)]
\item The natural scale $w_\sigma$ is well defined.
\item For every $w$, the spans of the $w$-groups of $\sigma$ are pairwise disjoint.
\item The clumps of $\sigma$ contain at least $f/2$ occurrences of $\sigma$ in total.
\end{enumerate}
\end{observation}
\begin{proof}
For $w=1$, the span of every group is a single position that holds $\sigma\notin R$, so it has mass $0$, and all $f$ occurrences lie in dense groups; this proves~(i). Part~(ii) holds since the groups consist of consecutive ranks, and part~(iii) is the definition of $w_\sigma$.
\end{proof}

\begin{definition}[Pieces and packets]\label{def:pieces}
Let $u_\sigma=\max\{1,w_\sigma/b\}$ and $h_\sigma=\max\{1,u_\sigma/2\}$. We cut every clump of $\sigma$ into $w_\sigma/u_\sigma$ \emph{pieces} of $u_\sigma$ occurrences with consecutive ranks. The \emph{packet} of a piece consists of its middle $u_\sigma/2$ occurrences (those of ranks $u_\sigma/4+1,\ldots,3u_\sigma/4$ within the piece) if $u_\sigma\ge4$, and of its first occurrence if $u_\sigma\le2$.
\end{definition}

Since $w_\sigma$ and $b$ are powers of two, so is $u_\sigma$, and it divides $w_\sigma$. Hence the pieces of $\sigma$ are exactly the $u_\sigma$-groups of $\sigma$ that lie in clumps, and by \cref{obs:clumps}(ii), they have pairwise disjoint spans. Every packet of $\sigma$ consists of $h_\sigma$ consecutive occurrences of $\sigma$, so it is a packet in the sense of \cref{sec:core}. We will use the following relations:
\begin{equation}\label{eq:scales}
\frac{u_\sigma}2\le h_\sigma\le u_\sigma\qquad\text{and}\qquad w_\sigma\le2bh_\sigma.
\end{equation}
The first holds by definition. For the second, if $w_\sigma\ge b$, then $h_\sigma\ge u_\sigma/2=w_\sigma/(2b)$, and otherwise $w_\sigma<b\le2bh_\sigma$. Moreover, if $w_\sigma>b$, then $u_\sigma=w_\sigma/b$, and every clump of $\sigma$ has exactly $b$ pieces.

\begin{definition}[Tests]\label{def:tests}
Let $R$ be a set of references, let $\sigma\in\Lambda\setminus R$, and let $D\subseteq\Lambda\setminus(R\cup\{\sigma\})$ be a set of $s$ symbols. A piece of $\sigma$ with span $I$ is \emph{disturbed} by $D$ if $\#_D(I)\ge u_\sigma/16$, where the occurrences are counted in $W$. The \emph{test} $(\sigma,D)$ \emph{fails} if the pieces of $\sigma$ that are disturbed by $D$ contain at least $f/16$ occurrences of $\sigma$ in total, and it \emph{passes} otherwise.
\end{definition}

\begin{observation}\label{obs:singletons}
If $u_\sigma=1$, then every test $(\sigma,D)$ passes.
\end{observation}
\begin{proof}
The span of every piece is a single position, which holds $\sigma\notin D$, so no piece is disturbed.
\end{proof}

The following lemma, which we prove in \cref{sec:interference}, is the heart of the analysis of packing. It says that we can choose the references and many candidate symbols such that every test whose test set lies on one side of the tested symbol passes. The threshold on $|\Lambda|$ comes from Ramsey's theorem (\cref{thm:ramsey}).

\begin{restatable}[One-sided interference]{lemma}{interference}\label{lem:interference}
Let $t$ be a positive integer, and suppose that $|\Lambda|\ge\ram_{2m+s+1}(\max\{4m,2m+t\};4)$. Then, for large $\ell$, there are pairwise disjoint sets $R^-,C,R^+\subseteq\Lambda$ with $|R^-|=|R^+|=m$, $|C|=t$, and $R^-<C<R^+$, such that the following holds for the references $R=R^-\cup R^+$. For every $\sigma\in C$ and every set $D\subseteq C\setminus\{\sigma\}$ of $s$ symbols with $D<\sigma$ or $\sigma<D$, the test $(\sigma,D)$ passes.
\end{restatable}

We call the symbols of $C$ \emph{candidates}.

\subsection{From Passing Tests to Disjoint Packets}\label{sec:packing}

\begin{lemma}[Packing]\label{lem:packing}
Let $R^-$, $C$, and $R^+$ be as in \cref{lem:interference}, and let $S\subseteq C$ be a set of $s$ symbols such that at least $s$ symbols of $C$ precede all symbols of $S$, and at least $s$ symbols of $C$ follow all symbols of $S$. Then the witness contains a family of packets of symbols of $S$, in the sense of \cref{def:pieces}, with pairwise disjoint spans and total size at least $3sf/32$.
\end{lemma}
\begin{proof}
\emph{Good pieces.} Let $C^-$ and $C^+$ be the sets of symbols of $C$ that precede all symbols of $S$ and that follow all symbols of $S$, respectively, so $|C^-|,|C^+|\ge s$. Fix $\sigma\in S$. The symbols of $S$ that precede $\sigma$ are fewer than $s$, so we can add symbols of $C^-$ to them to obtain a set $D^-_\sigma$ of exactly $s$ symbols with $D^-_\sigma<\sigma$. Similarly, the symbols of $S$ that follow $\sigma$, together with symbols of $C^+$, form a set $D^+_\sigma$ of $s$ symbols with $\sigma<D^+_\sigma$. By \cref{lem:interference}, the tests $(\sigma,D^-_\sigma)$ and $(\sigma,D^+_\sigma)$ pass. We call a piece of $\sigma$ \emph{good} if it is disturbed by neither $D^-_\sigma$ nor $D^+_\sigma$, and we denote by $\cl Q_\sigma$ the set of good pieces of $\sigma$ and by $\cl Q=\bigcup_{\sigma\in S}\cl Q_\sigma$. For a piece $Q\in\cl Q$, we denote by $\sigma(Q)$ its symbol, by $I(Q)$ its span, and by $J(Q)\subseteq I(Q)$ the span of its packet. We first show that
\begin{equation}\label{eq:goodpieces}
|\cl Q_\sigma|\,u_\sigma>\frac{3f}8\qquad\text{and}\qquad\sum_{\sigma'\in S\setminus\{\sigma\}}\#_{\sigma'}(I(Q))<\frac{u_\sigma}8\quad\text{for every }Q\in\cl Q_\sigma.
\end{equation}
The pieces of $\sigma$ partition its clumps, which contain at least $f/2$ occurrences (\cref{obs:clumps}). Since both tests pass, the pieces disturbed by $D^-_\sigma$ contain fewer than $f/16$ occurrences, and so do the pieces disturbed by $D^+_\sigma$. Hence the good pieces contain more than $f/2-f/8=3f/8$ occurrences. For the second inequality, $S\setminus\{\sigma\}\subseteq D^-_\sigma\cup D^+_\sigma$, and a good piece contains fewer than $u_\sigma/16$ occurrences of symbols of each of the two sets. By~\eqref{eq:goodpieces},
\begin{equation}\label{eq:u0}
u_0=\sum_{Q\in\cl Q}u_{\sigma(Q)}=\sum_{\sigma\in S}|\cl Q_\sigma|\,u_\sigma>\frac{3sf}8.
\end{equation}

\emph{Resolving conflicts.} Two pieces $Q,Q'\in\cl Q$ \emph{conflict} if $J(Q)\cap J(Q')\ne\emptyset$. Then $\sigma(Q)\ne\sigma(Q')$, since the pieces of a symbol have pairwise disjoint spans (\cref{obs:clumps}(ii)), and therefore $I(Q)\ne I(Q')$, since their endpoints hold different symbols. For every conflicting pair, we \emph{mark} one of the two pieces and \emph{charge} it to the other one, which we call the \emph{receiver}, as follows.
\begin{itemize}
\item If one of the spans contains the other, say $I(Q)\subseteq I(Q')$, we mark $Q$ and charge it to $Q'$.
\item Otherwise, let $Q$ be the piece whose span starts first. We mark $Q$ and charge it to $Q'$.
\end{itemize}
We claim that if $Q$ is charged to $Q'$, then at least $u_{\sigma(Q)}/4$ occurrences of $Q$ lie in $I(Q')$. In the first case, all occurrences of $Q$ lie in $I(Q')$. In the second case, $I(Q)$ starts before $I(Q')$, and since $I(Q')\not\subseteq I(Q)$, it ends before $I(Q')$ ends. If $u_{\sigma(Q)}\le2$, then $J(Q)$ is the first position of $I(Q)$, which lies before $I(Q')\supseteq J(Q')$, contradicting the conflict. So $u_{\sigma(Q)}\ge4$, and $J(Q)$ is the span of the middle half of $Q$. Since $J(Q)$ meets $J(Q')\subseteq I(Q')$, the interval $I(Q')$ starts no later than $J(Q)$ ends. Hence $I(Q')$ contains all positions from the end of $J(Q)$ to the end of $I(Q)$, and in particular the last $u_{\sigma(Q)}/4$ occurrences of $Q$. This proves the claim.

\emph{Charges are small.} Fix a receiver $Q'$ and a symbol $\sigma\ne\sigma(Q')$. The pieces of $\sigma$ that are charged to $Q'$ satisfy
\begin{align*}
\sum_{Q\text{ of }\sigma\text{ charged to }Q'}u_\sigma&\le4\sum_{Q\text{ of }\sigma\text{ charged to }Q'}\#\{\text{occurrences of $Q$ in }I(Q')\} &&\text{(by the claim)}\\
&\le4\,\#_\sigma(I(Q')) &&\text{(pieces of $\sigma$ are disjoint)}.
\end{align*}
Summing over all $\sigma\in S\setminus\{\sigma(Q')\}$ and using~\eqref{eq:goodpieces}, the pieces charged to $Q'$ have $\sum u_{\sigma(Q)}<4\cdot u_{\sigma(Q')}/8=u_{\sigma(Q')}/2$.

\emph{Conclusion.} Every marked piece is charged to at least one receiver, so the marked pieces have $\sum u_{\sigma(Q)}<\sum_{Q'\in\cl Q}u_{\sigma(Q')}/2=u_0/2$. Hence the unmarked pieces have $\sum u_{\sigma(Q)}>u_0/2$. Every conflicting pair contains a marked piece, so the packets of the unmarked pieces have pairwise disjoint spans. Their total size is
\begin{align*}
\sum_{Q\text{ unmarked}}h_{\sigma(Q)}&\ge\sum_{Q\text{ unmarked}}\frac{u_{\sigma(Q)}}2 &&\text{(by~\eqref{eq:scales})}\\
&>\frac{u_0}4 &&\text{(the unmarked pieces have $\textstyle\sum u_{\sigma(Q)}>u_0/2$)}\\
&>\frac{3sf}{32} &&\text{(by~\eqref{eq:u0})},
\end{align*}
which proves the lemma.
\end{proof}

%% file: src/interference.tex
\section{One-Sided Interference}\label{sec:interference}

In this section, we prove \cref{lem:interference}. \Cref{sec:ramsey} uses Ramsey's theorem to reduce the lemma to the claim that tests cannot fail for \emph{all} choices of symbols. Assuming that they do, \cref{sec:array} builds an array of failing tests, and \cref{sec:dyadic} turns it into a laminar family of labeled dyadic intervals. \Cref{sec:entropy} bounds the total weight of this family by an entropy argument, which gives a contradiction.

\subsection{A Ramsey Reduction}\label{sec:ramsey}

Let $d=2m+s+1$. For a $d$-subset $V$ of $\Lambda$, let $\zeta_1<\zeta_2<\cdots<\zeta_d$ be its elements in increasing order, and let $R(V)=\{\zeta_1,\ldots,\zeta_m\}\cup\{\zeta_{m+s+2},\ldots,\zeta_d\}$ consist of its first $m$ and its last $m$ elements. The middle $s+1$ elements are $\zeta_{m+1},\ldots,\zeta_{m+s+1}$. We color $V$ by the pair $(\chi_1(V),\chi_2(V))\in\{0,1\}^2$, where
\begin{itemize}
\item $\chi_1(V)=1$ if and only if the test $(\zeta_{m+1},\{\zeta_{m+2},\ldots,\zeta_{m+s+1}\})$ fails for the references $R(V)$, and
\item $\chi_2(V)=1$ if and only if the test $(\zeta_{m+s+1},\{\zeta_{m+1},\ldots,\zeta_{m+s}\})$ fails for the references $R(V)$.
\end{itemize}
In words, $\chi_1$ tests the first middle element against the other middle elements, which lie after it, and $\chi_2$ tests the last middle element against the other middle elements, which lie before it. By Ramsey's theorem (\cref{thm:ramsey}) and the assumption on $|\Lambda|$, there is a set $H\subseteq\Lambda$ of size $\max\{4m,2m+t\}$ whose $d$-subsets all have the same color $(\bar\chi_1,\bar\chi_2)$.

\begin{claim}\label{claim:homogeneous}
For large $\ell$, $\bar\chi_1=0$ and $\bar\chi_2=0$.
\end{claim}

\begin{proof}[of \cref{lem:interference} using \cref{claim:homogeneous}]
Let $R^-$ and $R^+$ consist of the $m$ smallest and the $m$ largest elements of $H$, and let $C$ consist of any $t$ other elements of $H$, which exist since $|H|\ge2m+t$. Then $R^-<C<R^+$. Let $\sigma\in C$, and let $D\subseteq C\setminus\{\sigma\}$ be a set of $s$ symbols with $\sigma<D$. Then $V=R^-\cup\{\sigma\}\cup D\cup R^+$ is a $d$-subset of $H$ with $R(V)=R^-\cup R^+$, whose first middle element is $\sigma$ and whose other middle elements form $D$. Since $\chi_1(V)=\bar\chi_1=0$, the test $(\sigma,D)$ passes for the references $R^-\cup R^+$. If $D<\sigma$, the same argument with $\chi_2$ applies.
\end{proof}

The tests, and all notions that they depend on (the reference measure, natural scales, clumps, pieces, and disturbance), do not depend on the order of $\Lambda$. If we reverse the order of $\Lambda$, then $R(V)$ does not change, and the roles of $\chi_1$ and $\chi_2$ are exchanged. Hence it suffices to prove $\bar\chi_1=0$, since the same proof, applied to the reversed order, gives $\bar\chi_2=0$. For the rest of this section, we assume for contradiction that $\bar\chi_1=1$, that is, $\chi_1(V)=1$ for every $d$-subset $V$ of $H$.

\subsection{The Array of Failing Tests}\label{sec:array}

We split the $4m$ smallest elements of $H$, in increasing order, into four consecutive parts (\cref{fig:array}):
\begin{itemize}
\item a set $L^-$ of $m$ \emph{spare} symbols,
\item $m$ \emph{single} symbols $\sigma_1<\sigma_2<\cdots<\sigma_m$,
\item $\nu$ \emph{test sets} $D_1<D_2<\cdots<D_\nu$ of $s$ consecutive symbols each, which is possible since $s\nu=m$, and
\item a set $L^+$ of $m$ spare symbols.
\end{itemize}
For every pair $(i,j)\in[m]\times[\nu]$, let
\begin{align*}
R^-_{ij}&=\{\sigma_{i'}:i'<i\}\cup(\text{any $m-i+1$ symbols of $L^-$}),\\
R^+_{ij}&=\bigcup_{j'>j}D_{j'}\cup(\text{any $m-s(\nu-j)$ symbols of $L^+$}),
\end{align*}
and $R_{ij}=R^-_{ij}\cup R^+_{ij}$. Both sets have exactly $m$ elements. The set $V_{ij}=R^-_{ij}\cup\{\sigma_i\}\cup D_j\cup R^+_{ij}$ is a $d$-subset of $H$: its first $m$ elements form $R^-_{ij}$, its next element is $\sigma_i$, its next $s$ elements form $D_j$, and its last $m$ elements form $R^+_{ij}$. Since $\chi_1(V_{ij})=1$,
\begin{equation}\label{eq:allfail}
\text{the test $(\sigma_i,D_j)$ fails for the references $R_{ij}$, for every pair $(i,j)\in[m]\times[\nu]$.}
\end{equation}
For every pair $(i,j)$, we denote by $w_{ij}$ the natural scale of $\sigma_i$ for the references $R_{ij}$, and we use the words clump and piece with respect to these references. By \cref{obs:singletons}, a failing test has $u_{\sigma_i}>1$, so $w_{ij}>b$, every piece has $w_{ij}/b$ occurrences, and every clump has exactly $b$ pieces.

\paragraph{The projected witness.} Let $\Gamma=\{\sigma_1,\ldots,\sigma_m\}\cup D_1\cup\cdots\cup D_\nu$ be the set of $2m$ \emph{array symbols}, and let $\overline W=W|_\Gamma$, whose length is $|\overline W|=2mf$. We index the positions of $\overline W$ by $0,1,\ldots,2mf-1$. Every interval $I$ of $W$ whose endpoints hold array symbols corresponds to an interval $\overline I$ of $\overline W$, from the image of its first position to the image of its last position, and $\#_{\sigma'}(\overline I)=\#_{\sigma'}(I)$ for every $\sigma'\in\Gamma$. The endpoints of the spans of clumps and pieces of $\sigma_i$ hold $\sigma_i\in\Gamma$, so these spans correspond to intervals of $\overline W$, which we call by the same names.

\paragraph{Categories.} The \emph{category} of a position of $\overline W$ is its symbol if this symbol is one of $\sigma_1,\ldots,\sigma_m$, and it is $D_j$ if its symbol belongs to $D_j$. So there are $m+\nu$ categories. For an interval $J$ of $\overline W$, we write $c_i(J)=\#_{\sigma_i}(J)$ and $d_j(J)=\#_{D_j}(J)$. For a pair $(i,j)$, the categories $\sigma_{i'}$ with $i'<i$ and $D_{j'}$ with $j'>j$ are \emph{exterior} for $(i,j)$, and the \emph{exterior count} of $J$ is
\[
\mathrm{ext}_{ij}(J)=\sum_{i'<i}c_{i'}(J)+\sum_{j'>j}d_{j'}(J).
\]

\begin{lemma}[Clumps avoid the exterior]\label{lem:exterior}
For every pair $(i,j)$ and every clump $G$ of $\sigma_i$ for the references $R_{ij}$, the span $\overline G$ of $G$ in $\overline W$ satisfies $\mathrm{ext}_{ij}(\overline G)\le\eps w_{ij}$.
\end{lemma}
\begin{proof}
The clump is dense, so the reference mass of its span is at most $\theta w_{ij}$. Every occurrence of a symbol of $R_{ij}$ has mass $1/(2m)$, so the span contains at most $2m\theta w_{ij}=\eps w_{ij}$ such occurrences. The exterior symbols of $(i,j)$ belong to $R_{ij}$, and projecting onto $\Gamma$ preserves their counts.
\end{proof}

\subsection{Labeled Dyadic Intervals}\label{sec:dyadic}

A \emph{dyadic interval} is a set of integers of the form $[c\cdot2^e,(c+1)\cdot2^e-1]$ for integers $c,e\ge0$. Two dyadic intervals are either disjoint or one of them contains the other.

\begin{figure}[t]
\centering
\begin{tikzpicture}[font=\small,x=0.45cm]
\draw[->] (-0.5,0) -- (29,0);
\foreach \x in {0,4,8,12,16,20,24,28} {\draw (\x,0.08) -- (\x,-0.08) node[below,font=\scriptsize] {$\x$};}
\foreach \a/\b/\c in {3/4/colc,4/8/colb,8/16/cola,16/24/cola,24/26/colb}
  {\filldraw[fill=\c!30,draw=black] (\a,0.25) rectangle (\b,0.85); \node[font=\scriptsize] at ({(\a+\b)/2},0.55) {$\the\numexpr\b-\a\relax$};}
\draw[very thick,red!70!black] (16,-0.35) -- (16,1.15) node[above,font=\scriptsize] {$z=16$};
\draw[decorate,decoration={brace,amplitude=4pt}] (3,1.0) -- (15.85,1.0) node[midway,above=4pt,font=\scriptsize] {$z-3=13=1+4+8$};
\draw[decorate,decoration={brace,amplitude=4pt}] (16.15,1.0) -- (26,1.0) node[midway,above=4pt,font=\scriptsize] {$26-z=10=8+2$};
\end{tikzpicture}
\caption{The dyadic cells of the interval $[3,25]$, with their lengths. The number $z=16$ is divisible by the largest power of two among the numbers in $[3,26]$. The cells to the left of $z$ come from the binary expansion of $z-3$, and those to the right of $z$ from the binary expansion of $26-z$. From left to right, the lengths of the cells increase and then decrease.}
\label{fig:dyadic}
\end{figure}
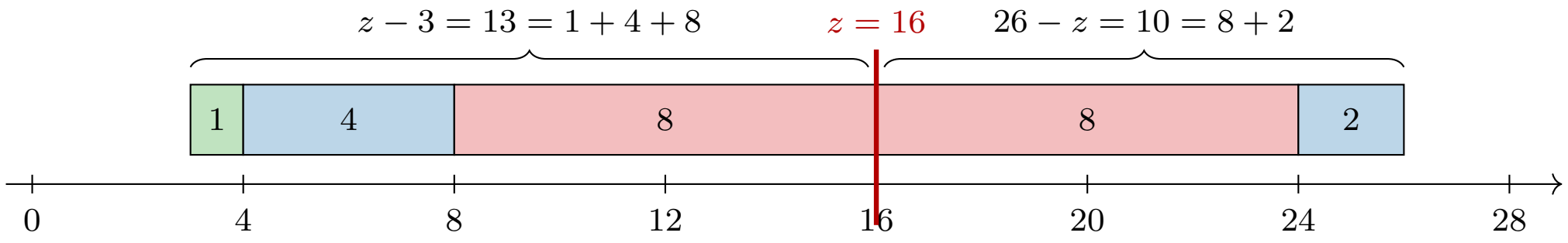

\begin{fact}[Dyadic cells]\label{fact:dyadic}
Every interval $I=[x,y]$ of nonnegative integers can be partitioned into dyadic intervals, which we call its \emph{cells}, such that, from left to right, the lengths of the cells first strictly increase and then strictly decrease, except that the two longest cells may have the same length. In particular, $I$ has at most two cells of each length (see \cref{fig:dyadic}).
\end{fact}
\begin{proof}
If $x=0$, let $z=0$, which is divisible by every power of two. Otherwise, let $2^e$ be the largest power of two that divides some number in $[x,y+1]$, and let $z$ be such a number. If $z-x\ge2^e$ or $y+1-z\ge2^e$, then $z-2^e$ or $z+2^e$ would be another multiple of $2^e$ in $[x,y+1]$, and one of two consecutive multiples of $2^e$ is a multiple of $2^{e+1}$, a contradiction. Hence $z-x<2^e$ and $y+1-z<2^e$. In both cases, $z$ is divisible by every power of two that is at most $\max\{z-x,y+1-z\}$. Let $z-x=2^{e_1}+2^{e_2}+\cdots$ with $e_1>e_2>\cdots$ be the binary expansion. The cells to the left of $z$ are $[z-2^{e_1},z-1]$, $[z-2^{e_1}-2^{e_2},z-2^{e_1}-1]$, and so on; each of them starts at a multiple of its length, since $z$ is a multiple of $2^e$. The cells to the right of $z$ are obtained in the same way from the binary expansion of $y+1-z$, starting with the longest cell $[z,z+2^{e'_1}-1]$.
\end{proof}

We now select one dyadic interval for every clump that witnesses the failure of a test. Fix a pair $(i,j)$ and write $w=w_{ij}$. A clump $G$ of $\sigma_i$ for the references $R_{ij}$ is \emph{long} if $|\overline G|>s^3w$, and \emph{weakly disturbed} if fewer than $b/64$ of its $b$ pieces are disturbed by $D_j$. All other clumps are \emph{useful}.

\begin{lemma}[Useful clumps]\label{lem:useful}
For large $\ell$ and every pair $(i,j)$, the useful clumps of $\sigma_i$ for the references $R_{ij}$ contain more than $f/32$ occurrences of $\sigma_i$.
\end{lemma}
\begin{proof}
Write $w=w_{ij}$. The clumps have pairwise disjoint spans (\cref{obs:clumps}), so fewer than $|\overline W|/(s^3w)$ of them are long. Hence the long clumps contain fewer than
\begin{align*}
\frac{|\overline W|}{s^3w}\cdot w&=\frac{2mf}{s^3}=\frac{2\nu f}{s^2} &&\text{(since $|\overline W|=2mf$ and $m=s\nu$)}\\
&\le\frac f{64} &&\text{(for large $\ell$, since $s^2=4^\ell\ge128\ell^{10}=128\nu$)}
\end{align*}
occurrences. A weakly disturbed clump has fewer than $b/64$ disturbed pieces, which contain fewer than $(b/64)\cdot(w/b)=w/64$ occurrences. There are at most $f/w$ clumps, so the disturbed pieces of weakly disturbed clumps contain fewer than $f/64$ occurrences. By~\eqref{eq:allfail}, the disturbed pieces of all clumps contain at least $f/16$ occurrences. Hence the disturbed pieces of useful clumps contain more than $f/16-f/64-f/64=f/32$ occurrences.
\end{proof}

\begin{lemma}[A cell for every useful clump]\label{lem:cell}
For large $\ell$, every pair $(i,j)$, and every useful clump $G$ of $\sigma_i$ for the references $R_{ij}$, there is a dyadic interval $J\subseteq\overline G$ such that, with $w=w_{ij}$,
\[
c_i(J)\ge\frac wb,\qquad d_j(J)\ge\frac w{16b},\qquad\frac wb\le|J|\le s^3w,\qquad\text{and}\qquad\mathrm{ext}_{ij}(J)\le\eps w.
\]
\end{lemma}
\begin{proof}
We partition $\overline G$ into its cells (\cref{fact:dyadic}). A cell is \emph{large} if its length is at least $w/(100b)$, and \emph{small} otherwise. Since the lengths of the cells increase and then decrease, the small cells form a prefix and a suffix of the sequence of cells, and since there is at most one small cell of each length on either side, the prefix and the suffix each have total length less than $2w/(100b)$. The lengths of the large cells are powers of two between $w/(100b)$ and $|\overline G|\le s^3w$, and there are at most two cells of each length, so for large $\ell$, the number of large cells is at most
\[
2\big(\log(100\,b\,s^3)+1\big)=2\big(3\ell+\log(100b)+1\big)\le8\ell.
\]
The $b$ pieces of $G$ have pairwise disjoint spans, each of length at least $w/b$, since a piece contains $w/b$ occurrences of $\sigma_i$. A piece whose span is not contained in a single large cell cannot lie inside the small prefix or the small suffix, which are too short. Hence its span meets some large cell without being contained in it, so it contains an endpoint of this cell together with the adjacent position outside the cell. Every large cell has two endpoints, and disjoint spans cannot contain the same pair of adjacent positions, so at most $16\ell$ pieces of $G$ are not contained in a single large cell. Since $G$ is useful, it has at least $b/64\ge\ell^2/64>16\ell$ disturbed pieces, for large $\ell$. Hence some disturbed piece $Q$ lies inside a single large cell $J$. Then $J$ contains the $w/b$ occurrences of $\sigma_i$ in $Q$, and at least $(w/b)/16$ occurrences of symbols of $D_j$, since $Q$ is disturbed by $D_j$. Moreover, $|J|\ge w/b$, since $J$ contains the span of $Q$, and $|J|\le|\overline G|\le s^3w$, since $G$ is not long. Finally, $\mathrm{ext}_{ij}(J)\le\mathrm{ext}_{ij}(\overline G)\le\eps w$ by \cref{lem:exterior}.
\end{proof}

For every pair $(i,j)$ and every useful clump $G$ of $\sigma_i$ for the references $R_{ij}$, we choose a dyadic interval $J$ as in \cref{lem:cell}, and we give it the \emph{label} $(i,j)$ and the \emph{weight} $w_J=w_{ij}$. Let $\cl J$ be the collection of all these labeled intervals. The same dyadic interval may appear several times in $\cl J$, with different labels, and we treat these appearances as different elements of $\cl J$. We summarize their properties. For every $J\in\cl J$ with label $(i,j)$,
\begin{equation}\label{eq:cellprops}
c_i(J)\ge\frac{w_J}b,\qquad d_j(J)\ge\frac{w_J}{16b},\qquad\frac{w_J}b\le|J|\le s^3w_J,\qquad\text{and}\qquad\mathrm{ext}_{ij}(J)\le\eps w_J.
\end{equation}
The intervals of $\cl J$ with the same label are pairwise disjoint, since they lie in the spans of different clumps of the same symbol. Finally, for every pair $(i,j)$, the useful clumps contain more than $f/32$ occurrences by \cref{lem:useful}, and each of them contributes $w_{ij}$ occurrences and one interval of weight $w_{ij}$. Summing over the $m\nu=s\nu^2$ pairs,
\begin{equation}\label{eq:weightlower}
\sum_{J\in\cl J}w_J>\frac{s\nu^2f}{32}.
\end{equation}

\subsection{The Entropy Argument}\label{sec:entropy}

We now show that the total weight of $\cl J$ is much smaller than~\eqref{eq:weightlower}, which completes the proof of \cref{claim:homogeneous}. We use the natural logarithm in this subsection.

\paragraph{Profiles, entropy, and divergence.} For a nonempty set $J$ of positions of $\overline W$, the \emph{profile} $\pi_J$ is the distribution of the category of a uniformly random position of $J$, so $\pi_J(\sigma_i)=c_i(J)/|J|$ and $\pi_J(D_j)=d_j(J)/|J|$. For distributions $\pi$ and $\pi'$ on the $m+\nu$ categories, the \emph{entropy} and the \emph{Kullback--Leibler divergence} are
\[
\Ent(\pi)=-\sum_\omega\pi(\omega)\ln\pi(\omega)\qquad\text{and}\qquad\KL(\pi'\|\pi)=\sum_\omega\pi'(\omega)\ln\frac{\pi'(\omega)}{\pi(\omega)},
\]
where the sums range over the categories $\omega$ with positive probability under the distribution in front of the logarithm. We use three standard facts~\cite{cover2006elements}: $0\le\Ent(\pi)\le\ln(m+\nu)$, $\KL(\pi'\|\pi)\ge0$, and the following two.

\begin{fact}\label{fact:hellinger}
$\KL(\pi'\|\pi)\ge\sum_\omega\big(\sqrt{\pi'(\omega)}-\sqrt{\pi(\omega)}\big)^2$.
\end{fact}
\begin{proof}
If $\pi(\omega)=0<\pi'(\omega)$ for some $\omega$, the divergence is infinite. Otherwise, let $T$ be the set of categories with $\pi'(\omega)>0$. Then
\begin{align*}
\KL(\pi'\|\pi)&=2\sum_{\omega\in T}\pi'(\omega)\Big(-\ln\sqrt{\pi(\omega)/\pi'(\omega)}\Big)\\
&\ge2\sum_{\omega\in T}\pi'(\omega)\Big(1-\sqrt{\pi(\omega)/\pi'(\omega)}\Big) &&\text{(since $-\ln x\ge1-x$ for $x>0$)}\\
&=2-2\sum_\omega\sqrt{\pi'(\omega)\pi(\omega)} &&\text{(since $\textstyle\sum_{\omega\in T}\pi'(\omega)=1$)}\\
&=\sum_\omega\big(\sqrt{\pi'(\omega)}-\sqrt{\pi(\omega)}\big)^2 &&\text{(since $\textstyle\sum_\omega\pi'(\omega)=\sum_\omega\pi(\omega)=1$)}.
\end{align*}
This proves the fact.
\end{proof}

\begin{fact}[Chain rule]\label{fact:chain}
If a nonempty set $J$ of positions is partitioned into a family $\cl K$ of nonempty sets, then
\[
\sum_{K\in\cl K}|K|\cdot\KL(\pi_K\|\pi_J)=|J|\cdot\Ent(\pi_J)-\sum_{K\in\cl K}|K|\cdot\Ent(\pi_K).
\]
\end{fact}
\begin{proof}
Since $|J|\,\pi_J=\sum_{K\in\cl K}|K|\,\pi_K$, expanding the logarithm gives
\[
\sum_{K\in\cl K}|K|\sum_\omega\pi_K(\omega)\ln\frac{\pi_K(\omega)}{\pi_J(\omega)}=-\sum_{K\in\cl K}|K|\,\Ent(\pi_K)-\sum_\omega|J|\,\pi_J(\omega)\ln\pi_J(\omega),
\]
and the last sum is $-|J|\Ent(\pi_J)$.
\end{proof}

\paragraph{Density classes.} For $J\in\cl J$, we have $s^{-3}\le w_J/|J|\le b$ by~\eqref{eq:cellprops}. Let $r_J$ be the largest power of two that is at most $w_J/|J|$, so that
\begin{equation}\label{eq:class}
r_J\le\frac{w_J}{|J|}<2r_J\qquad\text{and}\qquad2^{-3\ell}\le r_J\le b.
\end{equation}
There are at most $3\ell+\log b+1\le4\ell$ possible values of $r_J$, for large $\ell$. For every such value $r$, let $\cl J_r=\{J\in\cl J:r_J=r\}$ be the \emph{class} of $r$. For the rest of this subsection, we fix a class $\cl J_r$ and bound its total weight.

\paragraph{The forest.} We arrange $\cl J_r$ in a forest. We list its elements by nonincreasing length, breaking ties arbitrarily, and we let the \emph{parent} of an element $K$ be the last element before $K$ in the list that contains $K$ as a set; if there is no such element, $K$ is a \emph{root}. Since dyadic intervals are disjoint or nested, an element $J$ is an ancestor of every later element that it contains, by induction on the position in the list. This has three consequences: the children of a node are pairwise disjoint subsets of it, the roots are pairwise disjoint, and two nodes that are not related by ancestry are disjoint. Moreover, a node and its child have different labels, since intervals with the same label are disjoint. For a node $J$, let $J^\circ$ be the set of positions of $J$ that lie in none of its children. The sets $J^\circ$ of all nodes are pairwise disjoint: if $J'$ is a descendant of $J$, then $J'$ lies in a child of $J$, which is disjoint from $J^\circ$.

\paragraph{Exceptional children.} Let $J$ be a node with label $(i,j)$. A child $K$ of $J$ with label $(i',j')$ is \emph{exceptional} if $i'<i$ or $j'>j$, that is, if one of the two categories of its own label is exterior for $(i,j)$.

\begin{lemma}[Few exceptional children]\label{lem:exceptional}
For every node $J$, the exceptional children $K$ of $J$ satisfy $\sum_K|K|\le|J|/4$.
\end{lemma}
\begin{proof}
Let $(i,j)$ be the label of $J$, and let $K$ be an exceptional child with label $(i',j')$. If $i'<i$, then $\sigma_{i'}$ is exterior for $(i,j)$, and $c_{i'}(K)\ge w_K/b$ by~\eqref{eq:cellprops}. If $j'>j$, then $D_{j'}$ is exterior for $(i,j)$, and $d_{j'}(K)\ge w_K/(16b)$. In both cases, $\mathrm{ext}_{ij}(K)\ge w_K/(16b)$. The children of $J$ are pairwise disjoint subsets of $J$, so
\[
\sum_{K\text{ exceptional}}\frac{w_K}{16b}\le\sum_{K\text{ exceptional}}\mathrm{ext}_{ij}(K)\le\mathrm{ext}_{ij}(J)\le\eps w_J.
\]
Therefore
\begin{align*}
\sum_{K\text{ exceptional}}|K|&\le\sum_{K\text{ exceptional}}\frac{w_K}r &&\text{(by~\eqref{eq:class}, since $K\in\cl J_r$)}\\
&\le\frac{16b\eps w_J}r<32b\eps|J| &&\text{(by~\eqref{eq:class}, $w_J<2r|J|$)}\\
&\le\frac{|J|}4 &&\text{(by~\eqref{eq:beps})}.
\end{align*}
This proves the lemma.
\end{proof}

\begin{lemma}[Other children are far]\label{lem:far}
For every node $J$ and every non-exceptional child $K$ of $J$, $\KL(\pi_K\|\pi_J)\ge r/(64b)$.
\end{lemma}
\begin{proof}
Let $(i,j)$ and $(i',j')$ be the labels of $J$ and $K$. Since $K$ is not exceptional and the labels are different, $i'\ge i$, $j'\le j$, and $i'>i$ or $j'<j$. Let $\omega=\sigma_i$ if $i'>i$, and $\omega=D_j$ otherwise. In both cases, $\omega$ is a category of the label of $J$, and it is exterior for the label of $K$ (see \cref{fig:profile}). Hence
\begin{align*}
\pi_J(\omega)&\ge\frac{\min\{c_i(J),d_j(J)\}}{|J|}\ge\frac{w_J}{16b|J|}\ge\frac r{16b} &&\text{(by~\eqref{eq:cellprops} and~\eqref{eq:class})},\\
\pi_K(\omega)&\le\frac{\mathrm{ext}_{i'j'}(K)}{|K|}\le\frac{\eps w_K}{|K|}<2\eps r\le\frac r{64b}\le\frac{\pi_J(\omega)}4 &&\text{(by~\eqref{eq:cellprops}, \eqref{eq:class}, and~\eqref{eq:beps})}.
\end{align*}
By \cref{fact:hellinger}, keeping only the term of $\omega$,
\[
\KL(\pi_K\|\pi_J)\ge\Big(\sqrt{\pi_J(\omega)}-\sqrt{\pi_K(\omega)}\Big)^2\ge\Big(\sqrt{\pi_J(\omega)}-\tfrac12\sqrt{\pi_J(\omega)}\Big)^2=\frac{\pi_J(\omega)}4,
\]
which is at least $r/(64b)$, as claimed.
\end{proof}

\begin{lemma}[Entropy budget]\label{lem:budget}
$\displaystyle\sum_{J}\sum_{K\text{ child of }J}|K|\cdot\KL(\pi_K\|\pi_J)\le|\overline W|\ln(m+\nu)$, where $J$ ranges over all nodes of the forest of $\cl J_r$.
\end{lemma}
\begin{proof}
For a node $J$, its children and $J^\circ$ (if nonempty) partition $J$. By \cref{fact:chain}, and since $|J^\circ|\cdot\KL(\pi_{J^\circ}\|\pi_J)\ge0$ and $\Ent(\pi_{J^\circ})\ge0$,
\[
\sum_{K\text{ child of }J}|K|\cdot\KL(\pi_K\|\pi_J)\le|J|\Ent(\pi_J)-\sum_{K\text{ child of }J}|K|\Ent(\pi_K).
\]
When we sum over all nodes $J$, every node that is not a root appears once with a plus sign, as $J$, and once with a minus sign, as a child of its parent. Hence the sum is at most $\sum_{J\text{ root}}|J|\Ent(\pi_J)\le\ln(m+\nu)\sum_{J\text{ root}}|J|\le|\overline W|\ln(m+\nu)$, since the roots are pairwise disjoint.
\end{proof}

\begin{lemma}[Weight of a class]\label{lem:class}
$\displaystyle\sum_{J\in\cl J_r}w_J\le4b\,|\overline W|\,\big(1+64\ln(m+\nu)\big)$.
\end{lemma}
\begin{proof}
Fix a node $J$. Its children and $J^\circ$ partition $J$, so by \cref{lem:exceptional},
\[
|J|=|J^\circ|+\sum_{K\text{ child of }J}|K|\le|J^\circ|+\sum_{K\text{ non-exceptional}}|K|+\frac{|J|}4,
\]
and hence $|J|\le\frac43\big(|J^\circ|+\sum_{K\text{ non-exceptional}}|K|\big)$. By~\eqref{eq:class}, $w_J<2r|J|$, so
\[
w_J\le4r\Big(|J^\circ|+\sum_{K\text{ non-exceptional child of }J}|K|\Big).
\]
Summing over all nodes,
\begin{align*}
\sum_{J\in\cl J_r}w_J&\le4r\sum_J|J^\circ|+4r\sum_J\sum_{K\text{ non-exceptional}}|K|\\
&\le4r|\overline W|+4r\cdot\frac{64b}r\sum_J\sum_{K\text{ child of }J}|K|\cdot\KL(\pi_K\|\pi_J) &&\text{(the $J^\circ$ are disjoint; \cref{lem:far})}\\
&\le4r|\overline W|+256b\,|\overline W|\ln(m+\nu) &&\text{(by \cref{lem:budget})}\\
&\le4b\,|\overline W|\,\big(1+64\ln(m+\nu)\big) &&\text{(since $r\le b$)}.
\end{align*}
This proves the lemma.
\end{proof}

\begin{proof}[of \cref{claim:homogeneous}]
Recall that we assumed $\bar\chi_1=1$ for contradiction. For large $\ell$, we have $1\le\ln(m+\nu)\le\ln(2m)=\ln(2^{\ell+1}\ell^{10})\le\ell$. Therefore
\begin{align*}
\sum_{J\in\cl J}w_J&\le4\ell\cdot4b\,|\overline W|\,\big(1+64\ln(m+\nu)\big) &&\text{(\cref{lem:class}, summed over at most $4\ell$ classes)}\\
&\le4\ell\cdot4b\,|\overline W|\cdot65\ln(m+\nu) &&\text{(since $\ln(m+\nu)\ge1$)}\\
&<4\ell\cdot8\ell^2\cdot2mf\cdot65\ell=4160\,\ell^4mf &&\text{(since $b<2\ell^2$, $|\overline W|=2mf$, $\ln(m+\nu)\le\ell$)}.
\end{align*}
On the other hand, by~\eqref{eq:weightlower} and $m=s\nu$, $\nu=\ell^{10}$,
\[
\sum_{J\in\cl J}w_J>\frac{s\nu^2f}{32}=\frac{\ell^{10}mf}{32}.
\]
Hence $\ell^6<32\cdot4160$, which is false for $\ell\ge8$. This contradiction shows that $\bar\chi_1=0$, and by the symmetry discussed in \cref{sec:ramsey}, also $\bar\chi_2=0$.
\end{proof}

%% file: src/compression.tex
\section{Why Compression Keeps the Witness}\label{sec:compression}

In this section, we show that the compression of Step~4b keeps a large part of the witness, for every set of active symbols that the algorithm may choose. Throughout the section, we fix the references $R=R^-\cup R^+$ and the candidates $C$ of \cref{lem:interference}, the reference measure $\mu=\mu_R$, and the natural scales $w_\sigma=w_\sigma(R)$ of the candidates. The argument has four steps. Every candidate \emph{claims} reference mass $\theta f/4$ (\cref{lem:density}). The mass that a symbol claims outside its own heavy intervals is paid for by its surviving occurrences (\cref{lem:capped}). Since heavy intervals overlap little, mass claimed by more than $q+1$ symbols is paid for by surviving occurrences as well (\cref{lem:depth}). Finally, for every set of $a$ symbols from a suitable set of candidates, much mass is claimed by more than $q+1$ symbols (\cref{lem:excess}).

\subsection{Claims}

\begin{lemma}[Claims]\label{lem:density}
For every candidate $\sigma$, there is a function $v_\sigma$ from the positions of $W$ to $[0,1]$ such that
\begin{enumerate}[label=(\roman*)]
\item $\sum_xv_\sigma(x)\mu(x)\ge\theta f/4$, and
\item if $w_\sigma\le f/8$, then $v_\sigma$ vanishes outside the spans of the non-dense $2w_\sigma$-groups of $\sigma$, and $\sum_{x\in I}v_\sigma(x)\mu(x)=2\theta w_\sigma$ for the span $I$ of every such group.
\end{enumerate}
\end{lemma}
\begin{proof}
If $w_\sigma>f/8$, we let $v_\sigma(x)=\theta/4$ for all $x$. Then $\sum_xv_\sigma(x)\mu(x)=\theta f/4$, since $\mu$ has total mass $f$.

Now suppose that $w_\sigma\le f/8$. Then $2w_\sigma\le f/4$ is a power of two at most $f$, so by the maximality of $w_\sigma$, the dense $2w_\sigma$-groups contain fewer than $f/2$ occurrences of $\sigma$. The $2w_\sigma$-groups contain all occurrences except fewer than $2w_\sigma\le f/4$, namely those after the last full group. Hence the non-dense $2w_\sigma$-groups contain more than $f-f/2-f/4=f/4$ occurrences. For every non-dense $2w_\sigma$-group with span $I$, we have $\mu(I)>2\theta w_\sigma$ by definition, and we let $v_\sigma(x)=2\theta w_\sigma/\mu(I)<1$ for every $x\in I$. We let $v_\sigma(x)=0$ for all positions $x$ outside these spans, which is consistent since the spans are pairwise disjoint (\cref{obs:clumps}). Then every non-dense group contributes exactly $2\theta w_\sigma$, which is $\theta$ per occurrence, so
\[
\sum_xv_\sigma(x)\mu(x)=\theta\cdot\#\{\text{occurrences of $\sigma$ in non-dense $2w_\sigma$-groups}\}>\frac{\theta f}4,
\]
which proves part~(i).
\end{proof}

We think of $v_\sigma(x)$ as the extent to which $\sigma$ \emph{claims} the reference position $x$. Positions with $\mu(x)=0$ play no role.

\subsection{Claims Outside the Heavy Intervals Are Paid For}

\begin{definition}[Capped counts]\label{def:capped}
Let $\cl I$ be a family of pairwise disjoint intervals of $Y$, and let $\sigma$ be a candidate. For $I\in\cl I$, let $n_\sigma(I)$ be the number of occurrences of $\sigma$ in $W$ whose images under $\iota_Y$ lie in $I$. The \emph{capped count} of $\sigma$, which counts how many occurrences compression keeps, is
\[
\kept_\sigma(\cl I)=\Big(f-\sum_{I\in\cl I}n_\sigma(I)\Big)+\sum_{I\in\cl I}\min\{16w_\sigma,n_\sigma(I)\},
\]
and the set of positions of $W$ \emph{covered} by $\cl I$ is $U(\cl I)=\{x:\iota_Y(x)\in\bigcup\cl I\}$.
\end{definition}

In words, the capped count keeps all occurrences of $\sigma$ outside the intervals, and at most $16w_\sigma$ of the occurrences inside every interval. If $\cl I$ is the family of heavy intervals of $\sigma$, these counts can be realized across the compressed strings by \cref{lem:compress}(v); the realized occurrences need not be the original ones.

\begin{lemma}[Uncovered claims are paid for]\label{lem:capped}
For every candidate $\sigma$ and every family $\cl I$ of pairwise disjoint intervals of $Y$,
\[
\sum_{x\notin U(\cl I)}v_\sigma(x)\mu(x)\le\theta\,\kept_\sigma(\cl I).
\]
\end{lemma}
\begin{proof}
If $w_\sigma>f/8$, then $16w_\sigma>2f\ge n_\sigma(I)$ for every $I$, so $\kept_\sigma(\cl I)=f$, and the left-hand side is at most $\sum_xv_\sigma(x)\mu(x)=\theta f/4\le\theta f$.

Now suppose that $w_\sigma\le f/8$. For a non-dense $2w_\sigma$-group $G$ of $\sigma$ with span $[x_1,x_2]$, let $\widehat G=[\iota_Y(x_1),\iota_Y(x_2)]$ be the corresponding interval of $Y$. Since $\iota_Y$ is increasing, $\iota_Y(x)\in\widehat G$ for every $x\in[x_1,x_2]$, and the intervals $\widehat G$ of different groups are pairwise disjoint. If $\widehat G\subseteq I$ for some $I\in\cl I$, then the whole span of $G$ is covered, and by \cref{lem:density}(ii), $G$ contributes nothing to the left-hand side. We call the other non-dense groups \emph{exposed}. By \cref{lem:density}(ii), every group contributes at most $2\theta w_\sigma$, which is $\theta$ per occurrence, so
\[
\sum_{x\notin U(\cl I)}v_\sigma(x)\mu(x)\le\theta\cdot\#\{\text{occurrences of $\sigma$ in exposed groups}\}.
\]
We count these occurrences according to the location of their images. At most $f-\sum_{I\in\cl I}n_\sigma(I)$ occurrences of $\sigma$ have images outside all intervals of $\cl I$. Now fix $I\in\cl I$. If an exposed group $G$ has an occurrence with image in $I$, then $\widehat G$ meets $I$ but is not contained in it, so $\widehat G$ contains an endpoint of $I$ together with the adjacent position outside $I$. The intervals $\widehat G$ are pairwise disjoint, so at most two exposed groups have occurrences with images in $I$, one at each end of $I$. These two groups contain at most $4w_\sigma$ occurrences, and of course at most $n_\sigma(I)$ of them have images in $I$. Therefore
\[
\sum_{x\notin U(\cl I)}v_\sigma(x)\mu(x)\le\theta\Big(\Big(f-\sum_{I\in\cl I}n_\sigma(I)\Big)+\sum_{I\in\cl I}\min\{4w_\sigma,n_\sigma(I)\}\Big),
\]
which is at most $\theta\,\kept_\sigma(\cl I)$, since $4w_\sigma\le16w_\sigma$.
\end{proof}

\subsection{Excess Claims Are Paid For}

\begin{definition}[Excess]\label{def:excess}
Let $A$ be a set of candidates, and let $(B_\sigma(x))_{\sigma\in A,x}$ be independent Bernoulli random variables with $\E[B_\sigma(x)]=v_\sigma(x)$; we say that $\sigma$ \emph{claims} $x$ if $B_\sigma(x)=1$. Let $N_A(x)=\sum_{\sigma\in A}B_\sigma(x)$ be the number of symbols that claim $x$. The \emph{excess} of $A$ is
\[
\ex(A)=\sum_x\mu(x)\cdot\E\big[(N_A(x)-q-1)^+\big].
\]
\end{definition}

The random claims are only a device of the analysis. The excess counts the claims at a position beyond the first $q+1$, weighted by the reference mass of the position. In particular, it is zero if no position is claimed by more than $q+1$ symbols.

\begin{lemma}[Bounded overlap]\label{lem:depth}
Let $A$ be a set of candidates, and for every $\sigma\in A$, let $\cl I_\sigma$ be a family of pairwise disjoint intervals of $Y$. Suppose that every position of $Y$ lies in at most $q+1$ intervals of the families $\cl I_\sigma$, $\sigma\in A$, counted with multiplicity. Then
\[
\ex(A)\le\theta\sum_{\sigma\in A}\kept_\sigma(\cl I_\sigma).
\]
\end{lemma}
\begin{proof}
Fix a position $x$ of $W$, and let $T(x)=\{\sigma\in A:x\in U(\cl I_\sigma)\}$ be the set of symbols that have an interval containing $\iota_Y(x)$. By assumption, $|T(x)|\le q+1$. Hence, for every outcome of the claims,
\[
N_A(x)=\sum_{\sigma\in T(x)}B_\sigma(x)+\sum_{\sigma\in A\setminus T(x)}B_\sigma(x)\le q+1+\sum_{\sigma\in A\setminus T(x)}B_\sigma(x),
\]
and therefore $(N_A(x)-q-1)^+\le\sum_{\sigma\in A\setminus T(x)}B_\sigma(x)$, since the right-hand side is nonnegative. Taking expectations,
\[
\E\big[(N_A(x)-q-1)^+\big]\le\sum_{\sigma\in A:\,x\notin U(\cl I_\sigma)}v_\sigma(x).
\]
We multiply by $\mu(x)$ and sum over $x$. Exchanging the order of summation,
\[
\ex(A)\le\sum_{\sigma\in A}\ \sum_{x\notin U(\cl I_\sigma)}v_\sigma(x)\mu(x)\le\theta\sum_{\sigma\in A}\kept_\sigma(\cl I_\sigma),
\]
where the last inequality is \cref{lem:capped}.
\end{proof}

\subsection{Every Active Set Has Large Excess}

We now show that the excess is large for every set of $a$ symbols from a suitable set of $2s$ candidates. Recall that $p=q+2$ and $\eta=\frac12\binom ap(\theta/4)^p(1-\theta/4)^{a-p}$. We use the following property of the binomial distribution.

\begin{fact}\label{fact:convex}
For all integers $a\ge1$ and $q\ge0$, the function $\psi(u)=\E[(\Bin(a,u)-q-1)^+]$ is nondecreasing and convex on $[0,1]$.
\end{fact}
\begin{proof}
Let $\phi(j)=(j-q-1)^+$. Coupling $\Bin(a,u)$ and $\Bin(a,u')$ for $u\le u'$ through the same uniform random variables shows that $\psi$ is nondecreasing, since $\phi$ is. The function $\psi$ is a polynomial in $u$. Differentiating $\sum_j\phi(j)\binom aju^j(1-u)^{a-j}$ twice gives the standard identity
\[
\psi''(u)=a(a-1)\cdot\E\big[\phi(J+2)-2\phi(J+1)+\phi(J)\big],\qquad J\sim\Bin(a-2,u),
\]
for $a\ge2$, and $\psi''=0$ for $a=1$. Since $\phi$ is convex, its second differences are nonnegative, and therefore $\psi''\ge0$.
\end{proof}

\begin{lemma}[Large excess]\label{lem:excess}
Let $m_0=\max\{a,\lceil2a\binom a2/\eta\rceil\}$, and let $C_0\subseteq C$ be a set of candidates with $|C_0|\ge\ram_a(\max\{m_0,2s\};2)$. Then there is a set $C'\subseteq C_0$ of $2s$ candidates such that $\ex(A)\ge\eta f$ for every $A\subseteq C'$ with $|A|=a$.
\end{lemma}
\begin{proof}
\emph{Step 1: every $m_0$-subset of $C_0$ contains an $a$-subset with large excess.} Let $M\subseteq C_0$ be a set of $m_0$ candidates. We draw $a$ symbols $\sigma_1,\ldots,\sigma_a$ from $M$ independently and uniformly at random, with replacement. Given the draws, we let $B_r(x)$, for $r\in[a]$ and every position $x$, be independent Bernoulli random variables with $\E[B_r(x)]=v_{\sigma_r}(x)$, and we let $N(x)=\sum_rB_r(x)$. Fix a position $x$. The pairs $(\sigma_r,B_r(x))$, for $r\in[a]$, are independent, and $\Pr[B_r(x)=1]=\rho_x$, where $\rho_x=\frac1{m_0}\sum_{\sigma\in M}v_\sigma(x)$. Hence $N(x)$ has the binomial distribution $\Bin(a,\rho_x)$. Moreover, by \cref{lem:density}(i),
\[
\frac1f\sum_x\mu(x)\rho_x=\frac1{m_0}\sum_{\sigma\in M}\frac1f\sum_x\mu(x)v_\sigma(x)\ge\frac\theta4.
\]
Since $\mu/f$ is a probability distribution, we obtain
\begin{align*}
\E\Big[\sum_x\mu(x)(N(x)-q-1)^+\Big]&=\sum_x\mu(x)\,\psi(\rho_x)\\
&\ge f\,\psi\Big(\frac1f\sum_x\mu(x)\rho_x\Big) &&\text{(Jensen; $\psi$ is convex)}\\
&\ge f\,\psi(\theta/4) &&\text{($\psi$ is nondecreasing)}\\
&\ge f\cdot\Pr\big[\Bin(a,\theta/4)=p\big]\cdot(p-q-1) &&\text{(only the outcome $p$)}\\
&=f\binom ap\Big(\frac\theta4\Big)^p\Big(1-\frac\theta4\Big)^{a-p}=2\eta f &&\text{(since $p=q+2$)},
\end{align*}
where $\psi$ is the function of \cref{fact:convex}.
Let $E$ be the event that $\sigma_1,\ldots,\sigma_a$ are distinct. By the union bound over pairs, $\Pr[\neg E]\le\binom a2/m_0\le\eta/(2a)$. Since $N(x)\le a$ always, $\sum_x\mu(x)(N(x)-q-1)^+\le af$, so the event $\neg E$ contributes at most $af\cdot\eta/(2a)=\eta f/2$ to the expectation above. Hence
\[
\E\Big[\one_E\cdot\sum_x\mu(x)(N(x)-q-1)^+\Big]\ge2\eta f-\frac{\eta f}2=\frac{3\eta f}2.
\]
Conditioned on the draws, if they are distinct and form the set $A$, the random variables $B_r(x)$ have the same joint distribution as the claims $B_\sigma(x)$ of \cref{def:excess}, so the conditional expectation of $\sum_x\mu(x)(N(x)-q-1)^+$ is $\ex(A)$. Moreover, conditioned on $E$, the set $\{\sigma_1,\ldots,\sigma_a\}$ is a uniformly random $a$-subset of $M$. Hence the average of $\ex(A)$ over all $a$-subsets $A\subseteq M$ is at least $\frac{3\eta f}{2\Pr[E]}\ge\frac{3\eta f}2$, and some $a$-subset of $M$ has excess at least $\eta f$.

\emph{Step 2: Ramsey's theorem.} We color every $a$-subset $A$ of $C_0$ \emph{good} if $\ex(A)\ge\eta f$, and \emph{bad} otherwise. By \cref{thm:ramsey}, there is a set $H'\subseteq C_0$ of size $\max\{m_0,2s\}$ all of whose $a$-subsets have the same color. If this color were bad, then any $m_0$ elements of $H'$ would contradict Step~1. Hence all $a$-subsets of $H'$ are good, and we let $C'$ consist of any $2s$ elements of $H'$.
\end{proof}

Finally, we bound $\eta$ from below. Here we use that the number $a$ of active symbols is proportional to $s$, while the threshold $\theta$ is proportional to $1/s$, so that their product depends only on $\ell$ and $g$.

\begin{lemma}\label{lem:eta}
For large $\ell$, $\eta\ge c_g\,\ell^{-20p}$, where $c_g=\frac14(4096gp)^{-p}$ depends only on $g$.
\end{lemma}
\begin{proof}
For large $\ell$, we have $a\ge p$ and $a\ge s/(1024g)$, and therefore $a\theta\ge1/(1024g\ell^{20})$. Moreover, $a\theta\le1$ (\cref{sec:parameters}). Hence
\begin{align*}
\eta&=\frac12\binom ap\Big(\frac\theta4\Big)^p\Big(1-\frac\theta4\Big)^{a-p}\\
&\ge\frac12\Big(\frac ap\Big)^p\Big(\frac\theta4\Big)^p\cdot\Big(1-\frac{a\theta}4\Big) &&\text{(since $\textstyle\binom ap\ge(a/p)^p$, and Bernoulli's inequality)}\\
&\ge\frac14\Big(\frac{a\theta}{4p}\Big)^p\ge\frac14\Big(\frac1{4096\,g\,p\,\ell^{20}}\Big)^p &&\text{(since $a\theta\le1$ and $a\theta\ge1/(1024g\ell^{20})$)},
\end{align*}
which is $c_g\,\ell^{-20p}$.
\end{proof}

%% file: src/proof.tex
\section{Proof of the Main Theorem}\label{sec:proof}

In this section, we prove \cref{thm:gain}, which implies \cref{thm:main} (\cref{sec:main-result}).

\gainthm*

By \cref{lem:runtime}, $\Solve$ runs in time $n^{39/20+o(1)}$, and with high probability, all calls of $\Dense$ return values in the intervals of \cref{thm:dense}, and the output lies in $[\opt_1,\opt]$. We assume this event for the rest of the proof. It remains to show that, for every positive integer $g$, the output is at least $g\cdot\opt/k$ whenever $\log^*k\ge2^{c_2g\log(2g)}$, for an absolute constant $c_2$ that we fix in \cref{sec:quantitative}.

\paragraph{Choosing the parameters.} Fix $g$, and let $\ell$ be the smallest integer such that every inequality that we use ``for large $\ell$'' in \cref{sec:witness,sec:interference,sec:compression} and in this section holds, together with the final inequality~\eqref{eq:final} below and the inequality $1/\eta\le2^\ell$. This determines all parameters of \cref{tab:parameters}. Let
\begin{align*}
m_0&=\max\Big\{a,\Big\lceil\frac{2a}\eta\binom a2\Big\rceil\Big\},\\
t_0&=2s+\ram_a(\max\{m_0,2s\};2),\qquad\text{and}\\
\lambda^\ast&=\ram_{2m+s+1}(\max\{4m,2m+t_0\};4).
\end{align*}
These numbers depend only on $g$. Recall that $\beta=\max\{2,\lfloor\sqrt{\log(n+2)}\rfloor\}$. We assume that
\begin{equation}\label{eq:kg}
\frac{\min\{k,\beta\}}{4g}\ge\lambda^\ast\qquad\text{and}\qquad\beta\ge\max\{a,b,q\}.
\end{equation}
By \cref{lem:kg} in \cref{sec:quantitative}, this holds whenever $\log^*k\ge2^{c_2g\log(2g)}$. If $\opt=0$ or $\opt_1\ge g\cdot\opt/k$, then the output is at least $\opt_1\ge g\cdot\opt/k$, and we are done. So we assume that $\opt>0$ and $\opt_1<g\cdot\opt/k$, and we let $f$, $O$, and the balanced symbols be as in \cref{lem:witness}.

\paragraph{A block with many balanced symbols.} By \cref{lem:witness}(iii), there are more than $k/(2g)$ balanced symbols, and they are partitioned among the $\lceil k/\beta\rceil$ blocks. Hence some block $\Gamma$ contains at least
\[
\frac{k}{2g\lceil k/\beta\rceil}\ \ge\ \frac{\min\{k,\beta\}}{4g}\ \ge\ \lambda^\ast
\]
balanced symbols, where the first inequality follows from $\lceil k/\beta\rceil\le2k/\beta$ if $k\ge\beta$, and from $\lceil k/\beta\rceil=1$ if $k<\beta$, and the second inequality is~\eqref{eq:kg}. Let $\Lambda$ be the set of balanced symbols in $\Gamma$, and let $W$ be the common subsequence of \cref{lem:witness}(iv) for $\Lambda$. Since all symbols of $W$ lie in $\Gamma$, the string $W$ is a common subsequence of $X_\Gamma=X|_\Gamma$ and $Y_\Gamma=Y|_\Gamma$. We apply \cref{sec:witness,sec:interference,sec:compression} to the strings $X_\Gamma$ and $Y_\Gamma$, the set $\Lambda$, and the witness $W$, with fixed embeddings $\iota_X$ and $\iota_Y$ into $X_\Gamma$ and $Y_\Gamma$.

\paragraph{Choosing the symbols.} Since $|\Lambda|\ge\lambda^\ast$, \cref{lem:interference} with $t=t_0$ gives references $R^-$ and $R^+$ and a set $C$ of $t_0$ candidates. Let $C_0$ be obtained from $C$ by removing its $s$ smallest and its $s$ largest symbols, so $|C_0|=t_0-2s=\ram_a(\max\{m_0,2s\};2)$. By \cref{lem:excess}, there is a set $C'\subseteq C_0$ of $2s$ candidates such that
\begin{equation}\label{eq:everyA}
\ex(A)\ge\eta f\qquad\text{for every }A\subseteq C'\text{ with }|A|=a.
\end{equation}
By \cref{lem:witness}(ii), every symbol $\sigma\in C'$ satisfies $\#_\sigma(X)<2gf$ or $\#_\sigma(Y)<2gf$. Hence at least $s$ symbols of $C'$ satisfy the same one of these two inequalities. Since the algorithm tries both orders of the two strings, and since the roles of $X$ and $Y$ in \cref{sec:witness,sec:interference,sec:compression} are symmetric up to exchanging $\iota_X$ and $\iota_Y$, we may assume that it is the first one. So let $S\subseteq C'$ be a set of $s$ symbols with
\begin{equation}\label{eq:scarce}
\#_\sigma(X_\Gamma)=\#_\sigma(X)<2gf\qquad\text{for every }\sigma\in S.
\end{equation}
The $s$ smallest and the $s$ largest symbols of $C$ precede and follow all symbols of $S$, respectively, so $S$ satisfies the assumption of \cref{lem:packing}.

\paragraph{The successful guess.} Consider the call of $\Core$ with the strings $(X_\Gamma,Y_\Gamma)$, the set $S$, the natural scales $w_\sigma=w_\sigma(R)$ for $\sigma\in S$, and the parameters $b$, $a$, and $q$ of \cref{tab:parameters}. This is one of the guesses of $\Solve$: every $w_\sigma$ is a power of two at most $f\le n$, $a\le s=|S|$, and $a,b,q\le\beta$ by~\eqref{eq:kg}. The procedure computes the same values $u_\sigma$ and $h_\sigma$ as \cref{def:pieces}. We show that this call returns a value of at least $2gf$, which is at least $g\cdot\opt/k$ by \cref{lem:witness}(i).

\emph{Step 1 finds many packets.} By \cref{lem:packing}, the witness contains packets of symbols of $S$ with pairwise disjoint spans and total size at least $3sf/32$. We map every such packet $\Pi$ of $\sigma$, with span $[x_1,x_2]$, to the packet $\Pi'$ of $\sigma$ in $X_\Gamma$ that consists of the $h_\sigma$ consecutive occurrences of $\sigma$ starting at $\iota_X(x_1)$. The interval $[\iota_X(x_1),\iota_X(x_2)]$ contains the images of the $h_\sigma$ occurrences of $\Pi$, so it contains the span of $\Pi'$. Since $\iota_X$ is increasing, these intervals are pairwise disjoint for different packets. Hence $X_\Gamma$ contains packets of symbols of $S$ with pairwise disjoint spans and total size at least $3sf/32$, and the family $\cl P$ found in Step~1 satisfies $\sum_{\sigma\in S}h_\sigma|\cl P_\sigma|\ge3sf/32$.

\emph{Every active symbol has many packets.} The packets of $\sigma$ in $\cl P$ are disjoint sets of occurrences of $\sigma$, so $h_\sigma|\cl P_\sigma|\le\#_\sigma(X_\Gamma)<2gf$ by~\eqref{eq:scarce}. Suppose that the $a$-th largest value of $h_\sigma|\cl P_\sigma|$ were less than $f/32$. Then
\[
\sum_{\sigma\in S}h_\sigma|\cl P_\sigma|<(a-1)\cdot2gf+s\cdot\frac f{32}<\frac{sf}{256}+\frac{sf}{32}<\frac{3sf}{32},
\]
since $2ga\le s/256$, a contradiction. Hence every active symbol satisfies
\begin{equation}\label{eq:activemass}
h_\sigma|\cl P_\sigma|\ge\frac f{32}\qquad\text{for every }\sigma\in A.
\end{equation}
Moreover, $Z=Y_\Gamma|_A$ is nonempty, since $W|_A$ is a subsequence of it, and the packet string satisfies $1\le|P|=\sum_{\sigma\in A}h_\sigma|\cl P_\sigma|<2gaf\le sf/256$, and $A$ is an $a$-subset of $S\subseteq C'$.

\emph{A long clock.} If $\tend\ge|P|$, then by \cref{lem:long} with $y=f/32$ and~\eqref{eq:activemass}, some shift gives a common subsequence of $P$ and $Y_\Gamma|_A$, and hence of $X$ and $Y$, of length at least $qf/64=2gf$.

\emph{A short clock.} Suppose that $\tend<|P|$, and let $Z=Y_\Gamma|_A$. Let $\cl I_\sigma$ be the family of heavy intervals of $\sigma\in A$ in $Z$. We \emph{lift} every interval of $Z$ to the interval of $Y_\Gamma$ between the positions of $Y_\Gamma$ that correspond to its endpoints, and we denote by $\cl I'_\sigma$ the family of lifted heavy intervals of $\sigma$. By \cref{lem:compress}(ii), the intervals of every $\cl I'_\sigma$ are pairwise disjoint. Moreover, every position $y$ of $Y_\Gamma$ lies in at most $q+1$ lifted intervals: if $y$ lies in some lifted interval, let $z$ be the last position of $Z$ that corresponds to a position at or before $y$; then every lifted interval that contains $y$ starts at or before $z$ and ends at or after $y$, so the original interval contains $z$, and there are at most $q+1$ such intervals by \cref{lem:compress}(ii). Hence
\begin{align*}
\sum_{\sigma\in A}\kept_\sigma(\cl I'_\sigma)&\ge\frac{\ex(A)}\theta &&\text{(by \cref{lem:depth})}\\
&\ge\frac{\eta f}\theta &&\text{(by~\eqref{eq:everyA}, since $A$ is an $a$-subset of $C'$)}.
\end{align*}
The string $W|_A$ is a common subsequence of $X_\Gamma|_A$ and $Z$, with the embedding into $Z$ induced by $\iota_Y$, and every symbol $\sigma\in A$ occurs in it $f$ times. An occurrence of $\sigma$ has its image in a lifted interval if and only if its image in $Z$ lies in the original interval. Hence the right-hand side of \cref{lem:compress}(v), applied to $X'=X_\Gamma|_A$ and $W'=W|_A$, equals $\sum_{\sigma\in A}\kept_\sigma(\cl I'_\sigma)$, and
\[
\sum_{\kappa=0}^{q+1}\lcs(X_\Gamma|_A,Y_\kappa)\ge\frac{\eta f}\theta.
\]
Therefore some compressed string $Y_{\kappa^\ast}$ satisfies
\begin{align*}
\lcs(X_\Gamma|_A,Y_{\kappa^\ast})&\ge\frac{\eta f}{(q+2)\theta}=\frac{\eta\,\ell^{20}sf}{q+2} &&\text{(since $\theta=1/(s\ell^{20})$)}\\
&\ge\frac{c_g}{q+2}\,\ell^{20-20p}\,sf=:d^\ast &&\text{(by \cref{lem:eta})}.
\end{align*}
We now bound the lengths of the two strings. First, $|X_\Gamma|_A|=\sum_{\sigma\in A}\#_\sigma(X_\Gamma)<2gaf\le sf/256$ by~\eqref{eq:scarce}. Second, $\hmax\le\max_\sigma w_\sigma\le f$, $\tend<|P|<sf/256$, and $w_\sigma\le2bh_\sigma$ by~\eqref{eq:scales}. Hence, using $s\ge256$ for large $\ell$,
\begin{align*}
|Y_{\kappa^\ast}|&\le(1+32b)\,|Y_0| &&\text{(by \cref{lem:compress}(iv))}\\
&<(1+32b)\cdot2(q+1)(\tend+\hmax) &&\text{(by \cref{lem:compress}(i))}\\
&\le65\ell^2\cdot2(q+1)\cdot\frac{sf}{128} &&\text{(since $b<2\ell^2$, $\tend+\hmax<\tfrac{sf}{256}+f\le\tfrac{sf}{128}$)}\\
&\le2(q+1)\,\ell^2sf=:m^\ast.
\end{align*}
By \cref{thm:dense}, the call $\Dense(X_\Gamma|_A,Y_{\kappa^\ast})$ returns at least
\[
c_0\cdot\frac{(d^\ast)^4}{(m^\ast)^3}=\frac{c_0\,c_g^4}{8(q+2)^4(q+1)^3}\cdot\ell^{74-80p}\cdot sf=c'_g\,\ell^{74-80p}\,2^\ell\cdot f,
\]
where $c'_g=c_0c_g^4/(8(q+2)^4(q+1)^3)$ depends only on $g$. We chose $\ell$ large enough that
\begin{equation}\label{eq:final}
c'_g\,\ell^{74-80p}\,2^\ell\ge2g,
\end{equation}
so this value is at least $2gf$.

In both cases, the call returns at least $2gf\ge g\cdot\opt/k$, and so does $\Solve$. Together with \cref{lem:kg} below, this completes the proof of \cref{thm:gain}, and hence of \cref{thm:main}.

\subsection{How Large Must the Alphabet Be?}\label{sec:quantitative}

We now bound the size of the alphabet that the proof needs, which determines our approximation factor. We first bound $\ell$.

\begin{lemma}\label{lem:ell}
There is an absolute constant $c_3$ such that the integer $\ell$ chosen above satisfies $\ell\le c_3\,g\log(2g)$.
\end{lemma}
\begin{proof}
Every condition on $\ell$ that we used (marked by the words ``for large $\ell$'', together with~\eqref{eq:final} and $1/\eta\le2^\ell$) has one of two forms. Either it is $\ell\ge c$ for an absolute constant $c$; examples are $\ell^6\ge32\cdot4160$ and $b/64\ge\ell^2/64>16\ell$. Or it is $2^\ell\ge r\,\ell^e$, where $\log r=O(g\log(2g))$ and $e=O(g)$; examples are $a\ge p$, which holds if $2^\ell\ge512g(p+1)$, and~\eqref{eq:final}, where
\begin{align*}
\log\frac{2g}{c'_g}&=4\log\frac1{c_g}+O(\log g) &&\text{(by the definition of $c'_g$)}\\
&=4p\log(4096gp)+O(\log g) &&\text{(by the definition of $c_g$ in \cref{lem:eta})}\\
&=O(g\log(2g)) &&\text{(since $p=q+2=O(g)$)},
\end{align*}
and $e=80p-74=O(g)$,
and $1/\eta\le2^\ell$, which holds if $c_g^{-1}\ell^{20p}\le2^\ell$ by \cref{lem:eta}. A condition of the second form holds if $\ell/2\ge\log r$ and $\ell/2\ge e\log\ell$, and both hold for $\ell\ge c_3g\log(2g)$ if $c_3$ is a large enough absolute constant.
\end{proof}

\begin{lemma}\label{lem:kg}
There is an absolute constant $c_2$ such that~\eqref{eq:kg} holds whenever $\log^*k\ge2^{c_2g\log(2g)}$ (and $n\ge k/2$, which always holds).
\end{lemma}
\begin{proof}
All parameters except $\lambda^\ast$ are small compared with $s=2^\ell$: for large $\ell$, we have $a,b,q,p\le s$, $m=s\ell^{10}\le s^2/4$, and $1/\eta\le s$ by the choice of $\ell$. Hence $\max\{m_0,2s\}\le2a^3/\eta+a+2s\le2^{4\ell+2}$. We now bound the two Ramsey numbers with~\eqref{eq:erdosrado}:
\begin{align*}
t_0&\le2s+\tow\big(2a,\,2\cdot2^{4\ell+2}\big) &&\text{(by~\eqref{eq:erdosrado} with $d=a$ and $c=2$)}\\
&=2s+\tow(2a+1,\,4\ell+3)\le\tow(2a+1,\,4\ell+4) &&\text{(since $2s\le\tow(2a+1,4\ell+3)$)},\\
\lambda^\ast&\le\tow\big(2d,\,4\max\{4m,2m+t_0\}\big) &&\text{(by~\eqref{eq:erdosrado} with $d=2m+s+1$ and $c=4$)}\\
&\le\tow(2d,\,2^{t_0})=\tow(2d+1,\,t_0) &&\text{(since $t_0\ge4m$, see below, and $8t_0\le2^{t_0}$)}\\
&\le\tow(2d+2a+2,\,4\ell+4) &&\text{(by the bound on $t_0$)}.
\end{align*}
Here we used $t_0\ge m_0\ge a^2(a-1)/\eta\ge a^2(a-1)\ge a^3/2\ge4m$. The last inequality follows from $a\ge s/(1024g)$ and $a\ge2$, and it holds as soon as $2^{2\ell}\ge8(1024g)^3\ell^{10}$, which is a condition of the second form in the proof of \cref{lem:ell}. Now suppose that $k\ge\tow(2,\lambda^\ast)$. Since $k\le2n$, we have $\log(n+2)\ge\log k-1\ge2^{\lambda^\ast}-1\ge(4g\lambda^\ast+2)^2$, where the last inequality holds since $\lambda^\ast\ge s\ge\max\{17,6g\}$ for large $\ell$. Hence $\beta\ge\lfloor\sqrt{\log(n+2)}\rfloor\ge4g\lambda^\ast$, and clearly $k\ge4g\lambda^\ast$, so the first part of~\eqref{eq:kg} holds. The second part holds since $\lambda^\ast\ge\max\{a,b,q\}$. Finally,
\begin{align*}
\tow(2,\lambda^\ast)&\le\tow(2d+2a+4,\,4\ell+4) &&\text{(by the bound on $\lambda^\ast$)}\\
&\le\tow\big(2d+2a+4+\log^*(4\ell+4),\,1\big) &&\text{(since $\tow(h,x)\le\tow(h+\log^*x,1)$)}\\
&\le\tow\big(2^{2\ell+1},\,1\big) &&\text{(the height is at most $s^2+5s\le2s^2$ for large $\ell$)}.
\end{align*}
If $\log^*k\ge2^{2\ell+1}+1$, then $k>\tow(2^{2\ell+1},1)\ge\tow(2,\lambda^\ast)$, and~\eqref{eq:kg} holds. By \cref{lem:ell}, $2^{2\ell+1}+1\le2^{c_2g\log(2g)}$ for $c_2=2c_3+2$.
\end{proof}

Inverting \cref{lem:kg}, as in the proof of \cref{thm:main}, shows that our algorithm improves the worst-case factor $k$ of the trivial algorithm by a factor of $\Omega(\log\log^*k/\log\log\log^*k)$. As explained in \cref{rem:tower}, the tower arises from applying general hypergraph Ramsey bounds at growing uniformity, to the large sets that the two Ramsey arguments color. Exploiting the structure of our colorings may give a stronger bound.

%% file: src/ai.tex
\section{Use of AI Tools}\label{sec:ai}

The results of this paper were obtained in collaboration with GPT Astra 6.3. Claude was also used to double-check the arguments and to write the paper.

%% file: draft.bib
@inproceedings{rubinstein2019approximation,
  title={Approximation Algorithms for {LCS} and {LIS} with Truly Improved Running Times},
  author={Rubinstein, Aviad and Seddighin, Saeed and Song, Zhao and Sun, Xiaorui},
  booktitle={Proceedings of the 60th IEEE Annual Symposium on Foundations of Computer Science (FOCS)},
  pages={1121--1145},
  year={2019},
  note={Full version: arXiv:2111.10538}
}

@inproceedings{rubinstein2020reducing,
  title={Reducing Approximate Longest Common Subsequence to Approximate Edit Distance},
  author={Rubinstein, Aviad and Song, Zhao},
  booktitle={Proceedings of the 31st Annual ACM-SIAM Symposium on Discrete Algorithms (SODA)},
  year={2020}
}

@inproceedings{akmal2021improved,
  title={Improved Approximation for Longest Common Subsequence over Small Alphabets},
  author={Akmal, Shyan and Vassilevska Williams, Virginia},
  booktitle={Proceedings of the 48th International Colloquium on Automata, Languages, and Programming (ICALP)},
  year={2021}
}

@inproceedings{he2023approximating,
  title={Approximating Binary Longest Common Subsequence in Almost-Linear Time},
  author={He, Xiaoyu and Li, Ray},
  booktitle={Proceedings of the 55th Annual ACM Symposium on Theory of Computing (STOC)},
  year={2023}
}

@inproceedings{hajiaghayi2019approximating,
  title={Approximating {LCS} in Linear Time: Beating the $\sqrt{n}$ Barrier},
  author={Hajiaghayi, MohammadTaghi and Seddighin, Masoud and Seddighin, Saeed and Sun, Xiaorui},
  booktitle={Proceedings of the 30th Annual ACM-SIAM Symposium on Discrete Algorithms (SODA)},
  year={2019}
}

@inproceedings{bringmann2021linear,
  title={A Linear-Time $n^{0.4}$-Approximation for Longest Common Subsequence},
  author={Bringmann, Karl and Das, Debarati},
  booktitle={Proceedings of the 48th International Colloquium on Automata, Languages, and Programming (ICALP)},
  year={2021}
}

@article{wagner1974string,
  title={The String-to-String Correction Problem},
  author={Wagner, Robert A. and Fischer, Michael J.},
  journal={Journal of the ACM},
  volume={21},
  number={1},
  pages={168--173},
  year={1974}
}

@article{hirschberg1975linear,
  title={A Linear Space Algorithm for Computing Maximal Common Subsequences},
  author={Hirschberg, Daniel S.},
  journal={Communications of the ACM},
  volume={18},
  number={6},
  pages={341--343},
  year={1975}
}

@article{hunt1977fast,
  title={A Fast Algorithm for Computing Longest Common Subsequences},
  author={Hunt, James W. and Szymanski, Thomas G.},
  journal={Communications of the ACM},
  volume={20},
  number={5},
  pages={350--353},
  year={1977}
}

@article{masek1980faster,
  title={A Faster Algorithm Computing String Edit Distances},
  author={Masek, William J. and Paterson, Michael S.},
  journal={Journal of Computer and System Sciences},
  volume={20},
  number={1},
  pages={18--31},
  year={1980}
}

@inproceedings{bergroth2000survey,
  title={A Survey of Longest Common Subsequence Algorithms},
  author={Bergroth, Lasse and Hakonen, Harri and Raita, Timo},
  booktitle={Proceedings of the 7th International Symposium on String Processing and Information Retrieval (SPIRE)},
  pages={39--48},
  year={2000}
}

@inproceedings{abboud2017towards,
  title={Towards Hardness of Approximation for Polynomial Time Problems},
  author={Abboud, Amir and Backurs, Arturs},
  booktitle={Proceedings of the 8th Innovations in Theoretical Computer Science Conference (ITCS)},
  year={2017}
}

@inproceedings{abboud2018fast,
  title={Fast and Deterministic Constant Factor Approximation Algorithms for {LCS} Imply New Circuit Lower Bounds},
  author={Abboud, Amir and Rubinstein, Aviad},
  booktitle={Proceedings of the 9th Innovations in Theoretical Computer Science Conference (ITCS)},
  year={2018}
}

@inproceedings{chakraborty2018approximating,
  title={Approximating Edit Distance within Constant Factor in Truly Sub-Quadratic Time},
  author={Chakraborty, Diptarka and Das, Debarati and Goldenberg, Elazar and Kouck{\'y}, Michal and Saks, Michael},
  booktitle={Proceedings of the 59th IEEE Annual Symposium on Foundations of Computer Science (FOCS)},
  pages={979--990},
  year={2018}
}

@inproceedings{boroujeni2018approximating,
  title={Approximating Edit Distance in Truly Subquadratic Time: Quantum and {MapReduce}},
  author={Boroujeni, Mahdi and Ehsani, Soheil and Ghodsi, Mohammad and HajiAghayi, MohammadTaghi and Seddighin, Saeed},
  booktitle={Proceedings of the 29th Annual ACM-SIAM Symposium on Discrete Algorithms (SODA)},
  pages={1170--1189},
  year={2018}
}

@article{ramsey1930problem,
  title={On a Problem of Formal Logic},
  author={Ramsey, Frank P.},
  journal={Proceedings of the London Mathematical Society},
  volume={s2-30},
  number={1},
  pages={264--286},
  year={1930}
}

@book{graham1990ramsey,
  title={Ramsey Theory},
  author={Graham, Ronald L. and Rothschild, Bruce L. and Spencer, Joel H.},
  edition={2nd},
  publisher={Wiley},
  year={1990}
}

@book{cover2006elements,
  title={Elements of Information Theory},
  author={Cover, Thomas M. and Thomas, Joy A.},
  edition={2nd},
  publisher={Wiley},
  year={2006}
}

@book{kleinberg2006algorithm,
  title={Algorithm Design},
  author={Kleinberg, Jon and Tardos, {\'E}va},
  publisher={Addison-Wesley},
  year={2006}
}

@book{cormen2009introduction,
  title={Introduction to Algorithms},
  author={Cormen, Thomas H. and Leiserson, Charles E. and Rivest, Ronald L. and Stein, Clifford},
  edition={3rd},
  publisher={MIT Press},
  year={2009}
}

@article{erdos1952combinatorial,
  title={Combinatorial Theorems on Classifications of Subsets of a Given Set},
  author={Erd{\H{o}}s, Paul and Rado, Richard},
  journal={Proceedings of the London Mathematical Society},
  volume={s3-2},
  number={1},
  pages={417--439},
  year={1952}
}

@misc{boneh2025deterministic,
  title={Deterministic Longest Common Subsequence Approximation in Near-Linear Time},
  author={Boneh, Itai and Golan, Shay and Kraus, Matan},
  year={2025},
  note={arXiv:2507.22486}
}

@misc{abboud2016talk,
  title={Recent Developments in Hardness in {P}},
  author={Abboud, Amir},
  howpublished={Talk at the Simons Institute for the Theory of Computing},
  year={2016},
  url={https://simons.berkeley.edu/sites/default/files/docs/6079/recenthardp.pdf}
}
